\let\StandardLabel\label
\documentclass[aps,prl,reprint,superscriptaddress,nofootinbib,nobibnotes,longbibliography]{revtex4-2}

\let\label\StandardLabel
\usepackage[T1]{fontenc}
\usepackage{amsmath,amssymb,amsthm,mathtools,mathrsfs}
\usepackage{graphicx,tikz,needspace}
\usetikzlibrary{arrows.meta,calc}
\usepackage[colorlinks=true,citecolor=blue,linkcolor=blue,urlcolor=blue]{hyperref}

\hypersetup{pdfauthor={Caisheng Cheng and Chenxu Li},pdftitle={Fundamental Limits on Quantum Information Storage in Two-Dimensional Gapped Systems}}
\usepackage{microtype}
\AddToHook{env/thebibliography/begin}{\interlinepenalty=10000\relax}
\newtheorem{theorem}{Theorem}
\newtheorem{corollary}{Corollary}
\AddToHook{env/corollary/begin}{\interlinepenalty=10000\relax}
\AddToHook{env/theorem/begin}{\interlinepenalty=10000\relax}
\definecolor{studyRed}{HTML}{D00000}
\definecolor{studyAccent}{HTML}{FF9D30}
\colorlet{gapFill}{studyAccent!20}
\colorlet{thresholdInk}{studyRed}
\definecolor{groundColor}{HTML}{C16406}
\colorlet{gridFill}{studyAccent!75}
\colorlet{endFill}{studyAccent!27}
\colorlet{stripColor}{studyRed}
\colorlet{contextFill}{studyAccent!23}
\colorlet{targetColor}{studyRed}
\colorlet{targetText}{white}
\colorlet{cornerA}{studyRed}
\definecolor{cornerB}{HTML}{F58A14}
\colorlet{overlapFill}{studyAccent!23}
\colorlet{fringe}{studyAccent!61}
\colorlet{newSites}{studyRed}
\colorlet{newText}{white}
\colorlet{focusInk}{black}
\colorlet{zeroFill}{studyAccent!23}
\colorlet{oneFill}{studyRed}
\colorlet{oneText}{white}
\colorlet{sideFill}{studyAccent!23}
\definecolor{leftX}{HTML}{AA5700}
\colorlet{moveColor}{studyRed}
\colorlet{supportColor}{stripColor}
\colorlet{leftXtext}{white}
\colorlet{oneGrid}{white}
\colorlet{siteGrid}{white!70!newSites}

\newcommand{\SpectrumDrawing}{\colorlet{gapshade}{gapFill}
\colorlet{threshold}{thresholdInk}
\colorlet{excited}{black}
\definecolor{baseline}{gray}{.44}
\definecolor{bonds}{gray}{.49}
\tikzset{
  axis/.style={draw=black,line width=.59pt,-{Stealth[length=3.9pt,width=3.6pt]}},
  size axis/.style={draw=black,line width=.53pt,-{Stealth[length=3.8pt,width=3.5pt]}},
  bound/.style={draw=threshold,line width=.54pt,dash pattern=on 2.7pt off 1.7pt},
  zero/.style={draw=baseline,line width=.4pt},
  ground/.style={draw=groundColor,line width=1.85pt},
  level/.style={draw=excited,line width=.52pt},
  measure/.style={draw=black,line width=.52pt,{Stealth[length=3.1pt,width=3pt]}-{Stealth[length=3.1pt,width=3pt]}}
}\resizebox{\columnwidth}{!}{\begin{tikzpicture}[x=1pt,y=1pt,font=\small,line cap=butt,inner sep=1.25pt]
  \path[use as bounding box] (-22,-21) rectangle (224,83);
  \def\boundheight{23}
  \def\spanwidth{210}
  \def\halfwidth{21}
  \fill[gapshade] (0,0) rectangle (\spanwidth,\boundheight);
  \draw[bound] (0,\boundheight) -- (\spanwidth,\boundheight);
  \draw[zero] (0,0) -- (\spanwidth,0);
  \draw[axis] (0,-2.5) -- (0,69) node[above=1pt] {$E-E_0$};
  \foreach \energy/\ticklabel in {0/0,\boundheight/\Delta}{
    \draw[line width=.52pt] (-1.9,\energy) -- (1.9,\energy);
    \node[anchor=east] at (-2.8,\energy) {$\ticklabel$};
  }

  \foreach \cx/\levels in {
    37/{35,42.5,47,54,58.5},
    105/{27,34,38.5,42,49,52,58},
    173/{31.5,36,39.5,44.5,47,49.5,53,57,59.5}}{
    \begin{scope}[shift={(\cx,0)}]
      \foreach \energy in \levels{
        \ifdim\energy pt<\boundheight pt
          \PackageError{Setup-B1}{Excitation below the common bound}{Check the energy list.}
        \fi
        \draw[level] (-\halfwidth,\energy) -- (\halfwidth,\energy);
      }
      \draw[ground] (-\halfwidth,0) -- (\halfwidth,0);
      \foreach \dotheight in {64,66.6,69.2}
        \fill[excited] (0,\dotheight) circle[radius=.51pt];
    \end{scope}
  }
  \draw[size axis] (0,-13) -- (\spanwidth,-13) node[right=1pt] {$L$};
  \foreach \cx in {37,105,173}
    \draw[line width=.46pt] (\cx,-14.65) -- (\cx,-11.35);
\end{tikzpicture}
}}
\newcommand{\StripDrawing}{\colorlet{pale}{endFill}
\definecolor{graphite}{gray}{.25}
\colorlet{ink}{black}
\definecolor{rulegray}{gray}{.49}
\definecolor{faint}{gray}{.74}
\tikzset{
  rim/.style={draw=ink,line width=.64pt},
  edge/.style={draw=ink,line width=.85pt},
  fine/.style={draw=graphite,line width=.43pt},
  light/.style={draw=rulegray,line width=.40pt},
  guide/.style={draw=rulegray,line width=.39pt},
  level/.style={draw=faint,line width=.35pt},
  old/.style={draw=graphite,line width=.5pt,dash pattern=on 2.4pt off 1.7pt},
  arrow/.style={draw=ink,line width=.52pt,-{Stealth[length=3.9pt,width=3.5pt]}},
  dim/.style={draw=ink,line width=.44pt,{Stealth[length=2.6pt,width=2.5pt]}-{Stealth[length=2.6pt,width=2.5pt]}},
  lab/.style={anchor=base,inner sep=0pt},
  endcap/.style={fill=pale,draw=rulegray,line width=.36pt},
}\resizebox{\textwidth}{!}{\begin{tikzpicture}[x=1pt,y=-1pt,font=\small,inner sep=1.35pt,line cap=butt,line join=miter]
\fill[even odd rule,gridFill] (-5,-5) rectangle (77,77)
  (5,5) rectangle (67,67);
\draw[old] (-5,-5) rectangle (77,77) (5,5) rectangle (67,67);
\draw[edge] (0,0) rectangle (72,72);
\foreach \inset in {15,25}
  \draw[level] (\inset,\inset) rectangle ({72-\inset},{72-\inset});
\draw[light] (-7,0) -- (-17,0) (-7,72) -- (-17,72);
\draw[dim] (-15,0) -- (-15,72) node[midway,left=1pt] {$r$};

\coordinate (zoomLeftTop) at (197,24);
\coordinate (zoomLeftBottom) at (197,48);
\begin{scope}[shift={(96,0)}]
  \pgfmathsetlengthmacro{\gridunit}{72pt/21}
  \begin{scope}[x=\gridunit,y=-\gridunit]
    \fill[gridFill] (0,0) rectangle (21,21);
    \fill[stripColor] (16,10) rectangle (20,11);
    \draw[guide] (20,10) -- (zoomLeftTop) (20,11) -- (zoomLeftBottom);
    \foreach \i in {1,6,11,16} \foreach \j in {1,6,11,16}
      \draw[fill=white,fine] (\i,\j) rectangle ++(4,4);
    \draw[fine] (0,0) rectangle (21,21);
  \end{scope}
\end{scope}

\begin{scope}[shift={(197,24)}]
  \fill[stripColor] (0,0) rectangle (96,24);
\end{scope}
\begin{scope}[shift={(306,24)}]
  \path[fill=pale] (0,7.2) rectangle (7.2,16.8);
  \path[fill=pale] (88.8,7.2) rectangle (96,16.8);
  \fill[stripColor] (0,0) rectangle (96,7.2);
  \fill[stripColor] (0,16.8) rectangle (96,24);
\end{scope}
\begin{scope}[shift={(415,24)}]
  \path[fill=pale] (0,7.2) rectangle (7.2,16.8);
  \path[fill=pale] (88.8,7.2) rectangle (96,16.8);
  \path[fill=pale] (0,2) rectangle (2,5.2);
  \path[fill=pale] (94,2) rectangle (96,5.2);
  \path[fill=pale] (0,18.8) rectangle (2,22);
  \path[fill=pale] (94,18.8) rectangle (96,22);
  \fill[stripColor] (0,0) rectangle (96,2);
  \fill[stripColor] (0,5.2) rectangle (96,7.2);
  \fill[stripColor] (0,16.8) rectangle (96,18.8);
  \fill[stripColor] (0,22) rectangle (96,24);
\end{scope}

\node[lab] at (36,91) {$O(r)$};
\node[lab] at (132,91) {$O(r\log^2 r)$};
\node[lab] at (245,74) {$\lambda$};
\node[lab] at (354,74) {$\simeq 2\lambda$};
\node[lab] at (463,74) {$\simeq 4\lambda$};
\end{tikzpicture}
}}
\DeclareMathSizes{9.2}{9.2}{6}{5}
\newcommand{\PlanarMemoryDrawing}{%
\begingroup%
\colorlet{memRed}{studyRed}%
\colorlet{memAccent}{studyAccent}%
\colorlet{arrayFill}{memAccent!23}%
\colorlet{arrayEdge}{black!86}%
\colorlet{patchFill}{memRed}%
\colorlet{patchEdge}{black!98}%
\colorlet{extraSiteInk}{memRed}%
\definecolor{retainedPatch}{HTML}{F58A14}%
\resizebox{\textwidth}{!}{\begin{tikzpicture}[x=1pt,y=-1pt,inner sep=0pt,outer sep=0pt,
  line join=miter,line cap=butt,font=\fontsize{9.2}{11}\selectfont,
  edge/.style={draw=black!80,line width=.48pt},
  tile/.style={draw=arrayEdge,fill=arrayFill,line width=.59pt},
  focus/.style={draw=patchEdge,fill=patchFill,line width=.85pt},
  zoom/.style={draw=black!61,line width=.42pt},
  frame/.style={draw=black!86,line width=.62pt},
  faint/.style={draw=black!61,line width=.39pt},
  dimension/.style={draw=black!90,line width=.47pt,
    {Stealth[length=3.3pt,width=3.1pt]}-{Stealth[length=3.3pt,width=3.1pt]}}]
\path[use as bounding box] (0,0) rectangle (510,147);
\draw[zoom] (101,26) -- (189.37,52.77);
\draw[zoom] (101,106) -- (189.37,79.23);
\begin{scope}[shift={(61,66)},x=16pt,y=-16pt]
  \fill[memAccent,fill opacity=.23] (-2.5,-2.5) rectangle (2.5,2.5);
  \foreach \i in {-2,...,2} \draw[edge] (\i,-2.5) -- (\i,2.5);
  \foreach \j in {-1.5,-.5,.5,1.5} \draw[edge] (-2,\j) -- (2,\j);
  \foreach \i in {-2,...,2} \foreach \j in {-2,...,2}
    \fill[memRed] (\i,\j) circle[radius=1.06pt];
  \foreach \i in {-1.5,-.5,.5,1.5} \foreach \j in {-1.5,-.5,.5,1.5}
    \fill[memRed] (\i,\j) circle[radius=1.06pt];
\end{scope}
\begin{scope}[shift={(232,66)},x=2.94pt,y=-2.94pt]
  \foreach \i in {-10,0,10} \foreach \j in {-10,0,10} {
    \ifnum\i=-10\relax
      \ifnum\j=0\relax \def\tileink{focus}\else\def\tileink{tile}\fi
    \else\def\tileink{tile}\fi
    \path[\tileink] ({\i-4.5},{\j-4.5}) rectangle ({\i+4.5},{\j+4.5});
  }
\end{scope}
\begin{scope}[shift={(422,66)},x=2.94pt,y=-2.94pt]
  \foreach \i in {-17,...,17} \foreach \j in {15,...,17} {
    \fill[extraSiteInk] (\i,\j) circle[radius=.442pt];
    \fill[extraSiteInk] (\i,-\j) circle[radius=.442pt];
  }
  \foreach \j in {-14,...,14} \foreach \i in {15,...,17} {
    \fill[extraSiteInk] (\i,\j) circle[radius=.442pt];
    \fill[extraSiteInk] (-\i,\j) circle[radius=.442pt];
  }
  \foreach \i in {-20,...,20} \foreach \j in {18,...,20} {
    \fill[extraSiteInk] (\i,\j) circle[radius=.442pt];
    \fill[extraSiteInk] (\i,-\j) circle[radius=.442pt];
  }
  \foreach \j in {-17,...,17} \foreach \i in {18,...,20} {
    \fill[extraSiteInk] (\i,\j) circle[radius=.442pt];
    \fill[extraSiteInk] (-\i,\j) circle[radius=.442pt];
  }
  \draw[draw=black!91,line width=.59pt,dash pattern=on 3.0625pt off 1.8375pt,dash phase=1.5312pt] (-17.5,-17.5) rectangle (17.5,17.5);
  \draw[frame] (-20.5,-20.5) rectangle (20.5,20.5);
\end{scope}
\begin{scope}[shift={(422,66)},x=2.94pt,y=-2.94pt]
  \colorlet{patchFill}{retainedPatch}
  \foreach \i in {-10,0,10} \foreach \j in {-10,0,10} {
    \ifnum\i=-10\relax
      \ifnum\j=0\relax \def\tileink{focus}\else\def\tileink{tile}\fi
    \else\def\tileink{tile}\fi
    \path[\tileink] ({\i-4.5},{\j-4.5}) rectangle ({\i+4.5},{\j+4.5});
  }
\end{scope}
\draw[faint] (21,15.9) -- (21,22.9);
\draw[faint] (101,15.9) -- (101,22.9);
\draw[dimension] (21.25,18.3) -- (100.75,18.3);
\node[anchor=base] at (61,14.1) {$\Theta(d)$};
\draw[faint] (189.37,13.27) -- (189.37,20.27);
\draw[faint] (274.63,13.27) -- (274.63,20.27);
\draw[dimension] (189.62,15.67) -- (274.38,15.67);
\node[anchor=base] at (232,11.47) {$\Theta(\sqrt{k}\,d)$};
\node[anchor=base] at (61,140) {$\Theta(d^2)$ sites};
\node[anchor=base] at (232,140) {$n=\Theta(kd^2)$};
\node[anchor=base] at (422,140) {More sites at fixed $k,d$};
\end{tikzpicture}}%
\endgroup}

\begin{document}
\microtypesetup{activate=false}
\title{Fundamental Limits on Quantum Information Storage\texorpdfstring{\\}{ }in Two-Dimensional Gapped Systems}

\makeatletter
\let\singleauthornote\frontmatter@footnote
\newcommand{\separateauthornotes}[1]{\begingroup
  \def\@join##1##2##3{\if\relax\detokenize{##2}\relax\else ##2\comma@space\fi
    \singleauthornote{##3}}#1\endgroup}
\AddToHook{cmd/doauthor/before}{\let\frontmatter@footnote\separateauthornotes}
\makeatother
\author{Caisheng Cheng}
\thanks{These authors contributed equally to this work.}
\email{ccs112202@mail.ustc.edu.cn}
\affiliation{Hefei National Laboratory for Physical Sciences at Microscale and Department of Modern Physics, University of Science and Technology of China, Hefei, Anhui, China}
\affiliation{Shanghai Branch, CAS Centre for Excellence and Synergetic Innovation Centre in Quantum Information and Quantum Physics, University of Science and Technology of China, Shanghai 201315, China}
\affiliation{Shanghai Research Center for Quantum Sciences, Shanghai 201315, China}

\author{Chenxu Li}
\thanks{These authors contributed equally to this work.}
\affiliation{Center for Quantum Information, Institute for Interdisciplinary Information Sciences (IIIS), Tsinghua University, Beijing 100084, China}

\begin{abstract}
Quantum error correction has been remarkably successful in protecting quantum information from noise.
Of particular interest are quantum low-density parity-check (qLDPC) codes, for which each check acts on a bounded number of qubits.
In asymptotically good qLDPC codes, both the number $k$ of logical qubits and the code distance $d$ grow linearly with the block length~$m$.
How much space would a two-dimensional quantum memory need to achieve the same capacity and code distance?
For codes defined by commuting local projectors, \mbox{Bravyi, Poulin, and Terhal}~\mbox{[Phys.\ Rev.\ Lett.\ \textbf{104}, 050503 (2010)]} showed that the average number of sites required per logical qubit grows at least quadratically with $d$.
In this work, we prove that $kd^2\leq Cn$ for the entire ground space of any uniformly gapped local Hamiltonian on a two-dimensional square lattice of $n$ sites.
Our result holds even for frustrated Hamiltonians with noncommuting interactions.
To match the capacity and distance of an asymptotically good qLDPC code of length $m$, we therefore need $\Omega(m^3)$ sites.
We also show that any local circuit encoding these logical qubits requires depth~$\Omega(m)$.
Both bounds can be attained \mbox{simultaneously up to constant factors.}\looseness=1
\end{abstract}
\maketitle
\microtypesetup{activate=true}
\raggedbottom

\emph{Introduction}---One of the remarkable achievements of quantum error correction~\cite{Knill1997,Terhal2015} is the substantial increase in the lifetime of quantum memories~\cite{Ofek2016,Hu2019,CampagneIbarcq2020,Gertler2021,Sivak2023,Brock2025}.
Moreover, experiments with repeated syndrome measurements~\cite{Cramer2016,RyanAnderson2021,Krinner2022} have shown that the logical error rate per cycle decreases with increasing code distance $d$~\cite{Google2023,Google2025,Lacroix2025,Eickbusch2025,Bluvstein2026}, in agreement with theoretical predictions below threshold~\cite{Dennis2002,Tuckett2018,Tuckett2020,BonillaAtaides2021}.
This improvement, however, comes at the expense of additional physical qubits.
Consider, for example, the standard rotated surface code.
A patch of distance $d$ requires $d^2$ data qubits and encodes only one logical qubit~\cite{Bravyi2024}.
Thus, to store $k$ logical qubits using $k$ independent patches, we need $kd^2$ data qubits in total~\cite{Breuckmann2016}.
It is desirable to reduce this overhead while retaining the same code distance.\looseness=-1

A natural way to reduce this overhead is to encode several logical qubits in a single block~\cite{Bluvstein2024,Hong2024a,Vezvaee2026,Wang2026}.
The savings can be substantial.
In fact, there exist quantum codes for which the number of physical qubits per logical qubit remains bounded even as the code distance grows~\cite{Calderbank1996,Breuckmann2017,Higgott2024,Bravyi2014}.
For fault-tolerant quantum computation~\cite{Gottesman2014,Fawzi2018a,Nguyen2025,Tamiya2026}, we would also like to keep the syndrome measurements simple.
This is one of the attractive features of quantum low-density parity-check (qLDPC) codes~\cite{MacKay2004,Breuckmann2021b,Tillich2014,Leverrier2015,Fawzi2018b,Panteleev2021,Hastings2021,Breuckmann2021a,Panteleev2022b}.
In these codes, each check acts on a bounded number of qubits, and each qubit participates in a bounded number of checks.
Remarkably, there exist asymptotically good qLDPC codes for which both $k$ and $d$ grow linearly with the block length $m$~\cite{Panteleev2022a,Leverrier2022,Dinur2023,Leverrier2025,Gu2023,Leverrier2023,Gu2024}.\looseness=-1

Suppose that we wish to realize such a code on a two-dimensional lattice.
In the surface code, each check acts on a few neighboring qubits.
For asymptotically good stabilizer codes, however, no such arrangement is possible~\cite{Baspin2022a,Baspin2022b,Baspin2025,Dai2025a,Dai2025b}.
Some checks necessarily involve qubits whose separation grows with the block length $m$.
This poses a considerable challenge for syndrome extraction using local gates~\cite{Tremblay2022,Xu2024,Pecorari2025,Strikis2023,Mathews2026,Choe2025,Hong2024b,Poole2025}.
Recall that a stabilizer code can be regarded as the ground space of a commuting Hamiltonian~\cite{Kitaev2003,Dennis2002}.
Assigning an energy penalty to each violated check simply turns a long-range check into a long-range interaction.
For the purpose of quantum information storage, however, we need not insist on the original encoding.
We are thus led to ask how many sites are needed to store $k$ logical qubits at distance $d$ using only local~interactions.\looseness=1

For codes defined by commuting local projectors, this question was answered by Bravyi, Poulin, and Terhal (BPT)~\cite{Bravyi2010a}.
They proved that $kd^2\leq Cn$, where $n$ is the number of sites of the two-dimensional lattice and $C$ is a constant independent of $n$.
Surprisingly, we cannot improve upon the scaling achieved by the independent surface code patches considered above.
Commutativity plays an important role in the proof.
It allows one to express the projector onto the code space as a product of local projectors.
BPT exploited this structure to relate the geometry of the interactions~\cite{Bravyi2009,Haah2012,Delfosse2013} to the size of the regions that can be erased without loss of quantum information~\cite{Kim2013,Haah2021,Flammia2017}.
Notice, however, that the Hamiltonian has a spectral gap of at least one if each violated constraint costs one unit of energy.
While the above factorization generally breaks down for noncommuting interactions, a uniform spectral gap can still exist.
Such a gap is of fundamental importance for the stability of topological order~\cite{Bravyi2010b,Bravyi2011b,Michalakis2013} and the decay of correlations mediated by excitations~\cite{Hastings2006,Nachtergaele2006,Nachtergaele2019}.
Is a uniform spectral gap sufficient to guarantee the same bound for general two-dimensional local Hamiltonians?

In this work, we answer this question in the affirmative.
We prove that $kd^2\leq Cn$ for the entire ground space of any uniformly gapped local Hamiltonian on a two-dimensional square lattice.
Our result holds even for frustrated Hamiltonians with noncommuting interactions.
Thus, the average number of sites required per logical qubit must grow at least quadratically with the code distance.
In particular, to match the capacity and distance of an asymptotically good qLDPC code of length $m$, we need $\Omega(m^3)$ sites, even if we redesign the Hamiltonian altogether.
The same geometry that limits how much quantum information we can store also limits how fast we can write it into the memory.
We also derive lower bounds on the depth of local circuits for encoding quantum information~\cite{Konig2014,Higgott2021} and for preparing ground states~\cite{Yi2024}.
Remarkably, independent surface code patches are asymptotically optimal in both space and~encoding~time.

\par\Needspace{6\baselineskip}
\begin{figure}[tp]
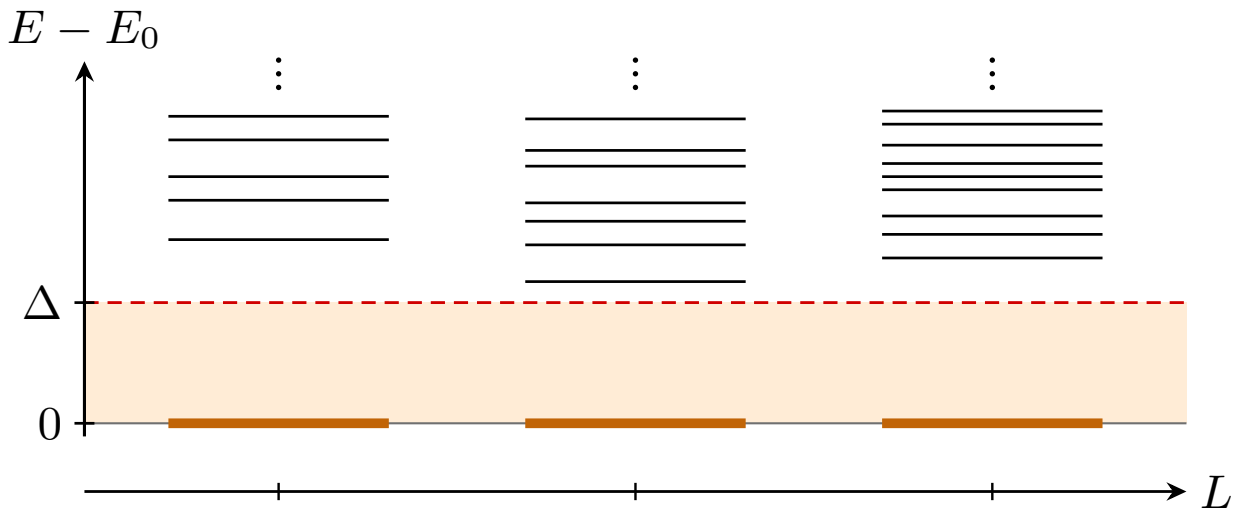

\centering
\SpectrumDrawing
\caption{\textbf{A uniform spectral gap.}
The thick orange line at zero represents the entire ground space.
For every $L$, the lowest excitation lies at or above $\Delta$ (red dashed line), leaving the shaded interval empty.}
\label{fig:setup-gap}
\end{figure}

\emph{Setup}---The surface code patches considered above store the logical qubits independently.
More generally, we may encode all the logical qubits jointly over the entire lattice.
Consider an $L\times L$ square lattice $\Lambda$ with open or periodic boundary conditions.
Each site carries a $q$-dimensional quantum system, with $q\geq2$.
We count all $n=L^2$ sites, including auxiliary sites.

We take the entire ground space of a local Hamiltonian $H$ as our code space.
Let $E_0$ be the ground-state energy and $P$ the projector onto the code space.
We assume that
\begin{equation}
 H=\sum_Z h_Z,\qquad H-E_0 I\geq\Delta(I-P).
 \label{eq:gap}
\end{equation}
Here the sum runs over distinct nonempty subsets $Z\subseteq\Lambda$ of diameter at most $\rho$ in the lattice graph.
Each $h_Z$ is Hermitian, acts only on $Z$, and satisfies $\|h_Z\|\leq J$.
We keep $q,\rho,J$, and $\Delta>0$ fixed as $L$ increases.

The thick line in Fig.~\ref{fig:setup-gap} represents the entire code space.
Its dimension may grow with $L$ while the spectral gap remains bounded below by $\Delta$.
The code can therefore store $k=\log_2\operatorname{rank}P$ qubits of quantum information.
To quantify how well this information is protected, consider a measurement on a subset $X$ of the lattice.
No measurement on $X$ can reveal any information about the encoded state if and only if $PO_XP$ is proportional to $P$ for every operator $O_X$ supported on $X$.
For $\operatorname{rank}P\geq2$, the code distance is thus
\begin{equation}
 d=\min_{X\subseteq\Lambda}\big\{|X|:\ PO_XP\notin\mathbb C P
 \text{ for some } O_X\big\}.
 \label{eq:distance}
\end{equation}
The set $X$ need not be connected.
By the Knill--Laflamme conditions~\cite{Knill1997}, any known set of fewer than $d$ sites can be erased without loss of quantum information.

\emph{The storage bound}---Our main result is the following.

\begin{theorem}\label{thm:storage}
For any Hamiltonian satisfying the above assumptions with $\operatorname{rank}P\geq2$, we have
\begin{equation}
 kd^2\leq Cn,
 \label{eq:storage}
\end{equation}
where $C$ depends only on $q,\rho,J$, and $\Delta$.
\end{theorem}

\begin{figure*}[t]
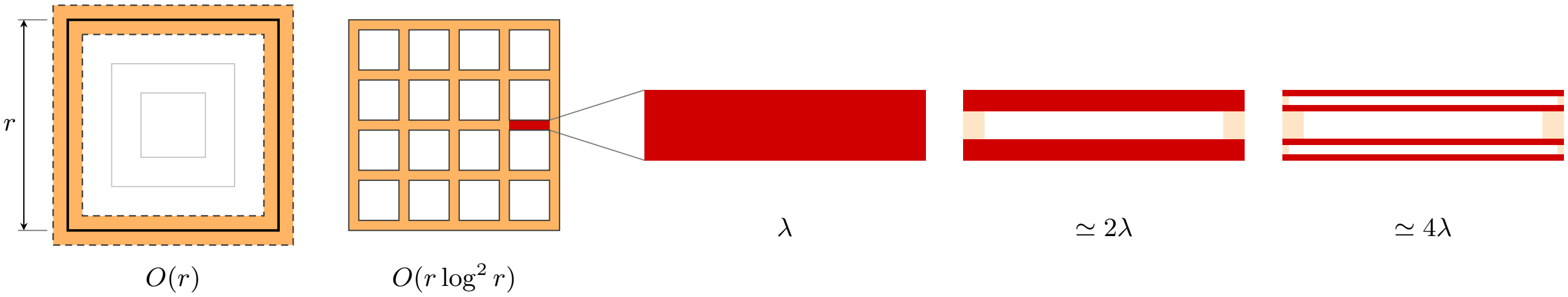

\centering
\StripDrawing
\caption{\textbf{The cost of retaining both long edges.}
For commuting projectors, a boundary layer of fixed width suffices (left).
The orange grid straddles the tile boundaries and covers the margins left by local recovery.
The red strip of length $\lambda$ is enlarged at right.
Keeping both long edges nearly doubles the total length at each step, excluding the pale orange ends.
Different terms in Eq.~\eqref{eq:weight} can retain different parts of the second edge.}
\label{fig:long-edges}
\end{figure*}

Where does the factor $d^2$ in Eq.~\eqref{eq:storage} come from?
Consider a square of side $r$.
By the definition of the code distance, we can correct its erasure whenever $r^2<d$.
On the other hand, only $O(r)$ sites lie within a fixed distance of the boundary.
If we could apply the distance condition to these sites alone, we could hope to correct the erasure of a much larger square, with side proportional to $d$.
A partition of the lattice into such cells would leave us with only $O(n/d^2)$ cells.\looseness=-1

For commuting projectors, BPT~\cite{Bravyi2010a} showed how to do precisely this.
Suppose we wish to enlarge a correctable square by one layer.
The decoder may need precisely the sites we are about to erase.
Consider a strip of fixed width straddling the boundary of the square and containing the supports of all projectors crossing it [Fig.~\ref{fig:long-edges}, left].
Using commutativity, BPT showed that if the strip is correctable, its erasure leaves the remaining interior in a fixed state uncorrelated with the exterior.
We can therefore prepare this state ourselves and then correct the erasure of the strip.
Since the strip contains only $O(r)$ sites, the square can grow until its side is proportional to $d$.

For noncommuting interactions, the ground space projector generally no longer admits the factorization used in this argument.
A natural idea is to exploit the spectral gap to obtain an approximate separation of the interior from the exterior.
The difficulty is that the gap separates the ground space from excitations, whereas all logical states have the same energy [Fig.~\ref{fig:setup-gap}].
Here the correctability of smaller squares plays an important role.
If~a~square~can~be~erased, the logical information can still be recovered from its exterior.
We therefore divide a square $Q$ of side $r$ into a fixed number of tiles, each well inside a smaller square already known to be correctable.
For a given encoded state, we use the gap and this correctability to reconstruct each tile's interior from its margins with small error, even when the state is entangled with a reference system.

What have we gained by recovering the interiors of the tiles?
Recall that the distance condition in Eq.~\eqref{eq:distance} concerns operators.
Consider an observable $O_Q$ on the entire square.
In the Heisenberg picture, the adjoint of the recovery channel maps $O_Q$ to an observable supported entirely on the margins of the tiles.
Although the recovery of the state is approximate, this reduction of the support is exact.
The margins lie within the orange grid in Fig.~\ref{fig:long-edges}.
Like the boundary of the square in the commuting case, the grid has total length $O(r)$.
Its width, however, grows with $r$, leaving us with too many sites to apply Eq.~\eqref{eq:distance} when $r$ is proportional to $d$.

A natural idea is to repeat the procedure on the grid itself.
Let us follow the red strip of length $\lambda$ in Fig.~\ref{fig:long-edges}.
Recovering its interior leaves two thinner strips, each nearly as long as the original.
The next step leaves four.
A factor of two would be harmless if we had to pay it only once.
Repeating the procedure, however, nearly doubles the total length at each step.
Simply discarding one of the two edges could destroy correlations needed for recovery.

The difficulty with this argument is that we have been counting the support of the entire observable.
But do we really have to count all these sites together?
By Eq.~\eqref{eq:distance}, $PO_XP$ is proportional to $P$ whenever $|X|<d$.
By linearity, the same holds for a sum of such operators, however large the union of their supports may be.
For instance, each term could act along the entire lower edge and on a short segment of the upper one.
Different terms could retain different segments and together cover both edges in full.
We therefore seek a transformation taking every $O_Q$ to a sum
\begin{equation}
 \widetilde O_Q=\sum_j O_{X_j},\qquad |X_j|=O(r)\quad\text{for every }j .
 \label{eq:weight}
\end{equation}

To obtain such an expansion, we divide the strip into short rectangles.
We choose the position of the strip and the cuts by an averaging argument.
In most rectangles, the region to be recovered then shares little information with the exterior given the lower edge and the two ends.
These three sides then suffice for approximate recovery.
Even small recovery errors, however, can accumulate along a long strip.
We therefore perform the recoveries jointly.
In the resulting expansion, each term retains portions of the upper edge on only a small fraction of the rectangles.
Which rectangles these are can vary from term to term.

We can now afford the first doubling in Fig.~\ref{fig:long-edges}.
Along each grid segment of length $\lambda$, we retain both strips.
At finer scales, the extra lengths contributed by the second edges are summable.
Each term therefore occupies only $O(\lambda)$ sites along this segment.
Including the ends and intersections of the grid, we obtain Eq.~\eqref{eq:weight}.

Let us now return to the erasure of the square $Q$.
Choose $r$ to be a sufficiently small fraction of $d$, so that every term in Eq.~\eqref{eq:weight} has weight less than $d$.
For a fixed logical input, we have constructed a single transformation that works for every observable on $Q$.
Suppose we include this transformation as part of the encoding.
By Eq.~\eqref{eq:distance}, no measurement on $Q$ can distinguish any two states of this auxiliary code.
We can therefore correct the erasure of $Q$ exactly.

For the chosen input, the transformation hardly changes the encoded state or its correlations with the reference.
The receiver can thus supply fresh ancillas and use the auxiliary decoder to recover this input with small error.
So far, we have found a good decoder for each input.
What we need is one decoder for every input.
A minimax argument gives precisely this result.

\begin{figure*}[t]
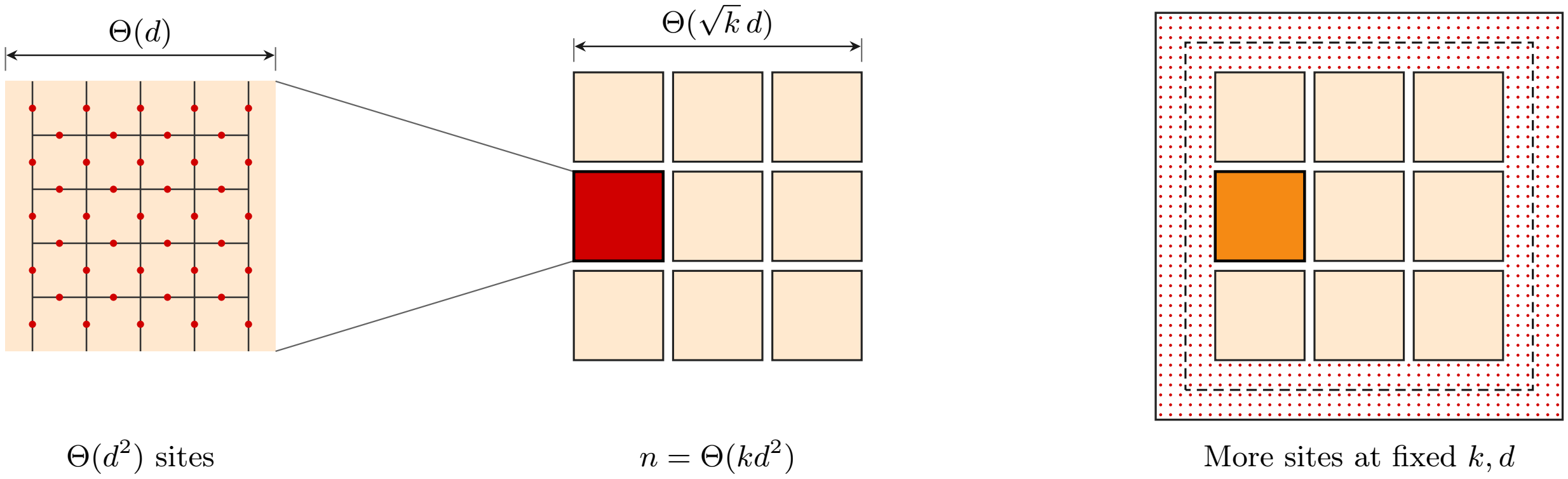

\centering
\PlanarMemoryDrawing
\caption{\textbf{Space and circuit depth for a planar quantum memory.}
The red patch in the central array is enlarged at left.
The red dots mark the 41 data qubits of an unrotated surface code with $d=5$.
An array of $k$ patches of distance $d$ occupies $\Theta(kd^2)$ sites and attains the cubic bound of Corollary~\ref{cor:cubic} when $k$ and $d$ both grow linearly with $m$.
At right, the same patch appears in orange.
The dashed and solid outlines show two larger devices at fixed $k$ and $d$.
Even with the extra sites marked in red, encoding and ground state preparation require depth $\Omega(d)$ under the assumptions of Corollaries~\ref{cor:write} and~\ref{cor:prepare}, respectively.}
\label{fig:planar-memory}
\end{figure*}

We have thus shown that a square of side proportional to $d$ is approximately correctable.
The decoder for one square, however, may need access to the very sites we wish to erase next.
To bound the information contained in many such regions, we return to the checkerboard partition of BPT.

\Needspace{5\baselineskip}
We divide the lattice into black and white cells of linear size proportional to $d$.
In the commuting case, BPT removed small regions around the corners to separate cells of the same color.
Here we keep the corners.
Let $B$ and $W$ denote the two colors and let $F$ purify the maximally mixed code state.
Since $BWF$ is pure, the mutual informations of the two colors with $F$ add up to twice the entropy of $F$.

Consider adding the black cells one at a time.
How much additional information about $F$ can we gain from each new cell?
Neighboring black cells meet only at corners.
As we move away from a corner, their separation grows.
We exploit this geometry by cutting off the corners of the cell being added and restoring them in stages.
Far from the corners, the decay of correlations limits the information gained.
Near the corners, the small number of sites does so.
We show that each cell contributes at most a constant amount of additional information.
The same holds for the white cells.
Recalling that there are only $O(n/d^2)$ cells, we obtain by the chain rule
\begin{equation}
 2k\log 2=I(B:F)+I(W:F)=O(n/d^2).
 \label{eq:colors}
\end{equation}
The full proof of Theorem~\ref{thm:storage} appears in Secs.~S1--S4 of the Supplemental Material~\cite{SupplementalMaterial}.

\emph{Space and time requirements for quantum memories}---The proof of Theorem~\ref{thm:storage} gives a simple interpretation of the factor $d^2$ in Eq.~\eqref{eq:colors}.
A square of side proportional to $d$ is approximately correctable.
Its area sets the scale for the minimum number of sites required per logical qubit.

{\widowpenalty=10000\relax
Let us return to the problem of realizing good qLDPC codes in two dimensions.
Consider, for example, the codes of Panteleev and Kalachev~\cite{Panteleev2022a} or the quantum Tanner codes of Leverrier and Z\'emor~\cite{Leverrier2022}.
A block of $m$ physical qubits stores $\Theta(m)$ logical qubits at distance $\Theta(m)$.
We would like to retain both scalings.
We are free to introduce auxiliary qubits, change the encoding, and redesign the Hamiltonian altogether.\par}

For a protected subsystem, the wire codes of Baspin and Williamson~\cite{Baspin2026wirecodes} achieve both scalings on $O(m^2)$ sites.
Can the same space suffice if the entire ground space is to enjoy this protection?

\begin{corollary}[Cubic space requirement]\label{cor:cubic}
If the entire ground space stores $k=\Omega(m)$ logical qubits at distance $d=\Omega(m)$, a uniform spectral gap requires
\begin{equation}
 n=\Omega(m^3).
 \label{eq:cubic}
\end{equation}
\end{corollary}

A simple way to attain this bound is to store each logical qubit in a separate surface code patch.
Each patch occupies $\Theta(d^2)$ sites [Fig.~\ref{fig:planar-memory}, left], giving a total of $\Theta(kd^2)$ sites for the array in Fig.~\ref{fig:planar-memory}.
Although the linear size of the array grows with $k$, the encoding time need not.
By running the local encoder of Higgott \emph{et al.}~\cite{Higgott2021} on all patches in parallel, we can write an arbitrary state of the $k$ logical qubits in $O(d)$ layers.

Can we trade space for time?
Suppose we enlarge the device while keeping $k$ and $d$ fixed, as shown on the right of Fig.~\ref{fig:planar-memory}.
We may use the additional sites in any way we wish and even redesign the memory altogether.

Recall the correctable square in the proof of Theorem~\ref{thm:storage}.
Its area limits how much information we can store.
Its side length also limits how fast we can write.
Indeed, consider such a square centered at the initial position of one input qubit.
Even if we erase the square after encoding, we must still be able to recover the qubit.
Information about it must therefore have traveled beyond the square~\cite{Konig2014}.
Adding more sites does not shorten this distance.

We measure time in layers of local quantum channels of bounded range.
Each input qubit starts at one site, ancillas start in a product state, and measurement records propagate locally.

\Needspace{8\baselineskip}
\begingroup
\setlength{\abovedisplayskip}{4pt}\setlength{\belowdisplayskip}{4pt}\setlength{\belowdisplayshortskip}{4pt}
\begin{corollary}[Optimal space and encoding depth]\label{cor:write}
Suppose a local circuit implements an isometric encoding of $k$ qubits onto the ground space with sufficiently small fixed error in trace distance for every input.
Then
\begin{equation}
 n=\Omega(kd^2),\qquad T_{\rm enc}=\Omega(d).
 \label{eq:resources}
\end{equation}
Planar surface codes attain both bounds simultaneously.
\end{corollary}

\Needspace{12\baselineskip}
One might expect initialization to be considerably faster.
After all, there is no unknown quantum state to transmit.
We may even let the circuit choose whichever ground state is easiest to prepare, or allow it to prepare a mixture of ground states.
Surprisingly, the linear lower bound persists.

\begin{corollary}[Ground state preparation]\label{cor:prepare}
Let $\operatorname{rank}P\geq\nobreak 2$ and $d/\log n\to\infty$.
Starting from a product state, a local circuit that reaches the ground space with sufficiently high constant probability requires depth
\begin{equation}
 T_{\rm prep}=\Omega(d).
 \label{eq:prep}
\end{equation}
\end{corollary}

\endgroup
Consider again the task of matching the capacity and distance of an asymptotically good qLDPC code.
At the optimal space scaling $n=\Theta(m^3)$, even initializing the memory requires $\Omega(m)$ layers.
In $O(m)$ layers, the surface code array in Fig.~\ref{fig:planar-memory} can already store an arbitrary state of all $k$ logical qubits.

The proofs of Corollaries~\ref{cor:cubic}--\ref{cor:prepare} appear in Sec.~S5 of the Supplemental Material~\cite{SupplementalMaterial}.

\Needspace{5\baselineskip}
\emph{Discussion}---We have seen that using more space cannot improve the scaling of the encoding time.
Can we trade time for space instead?
The bound $kd^2\leq Cn$ is a property of the ground space itself.
It holds no matter how long we take to encode the information.
Consider, for example, a device with just enough room for one of the surface code patches in Fig.~\ref{fig:planar-memory}.
Suppose we wish to store all $k=\Theta(m)$ logical qubits on this device while retaining the distance $d=\Theta(m)$.
Even if we redesign the Hamiltonian altogether, the spectral gap must close.
More generally, what is the tradeoff between storage capacity, code distance, and the spectral gap?
We find this question particularly interesting and plan to pursue it in our future work.

\emph{Acknowledgments}---The human authors worked out and presented the proofs in this work.
We are especially grateful to Astra for discussing with us how to proceed from the approximate correctability of a single square and for suggesting that we use a checkerboard partition of the lattice.
We verified the argument and adopted this suggestion.
We also thank Astra for assistance with the literature search and for helping us correct errors and revise the manuscript.

C.\ C.\ is supported by the National Natural Science Foundation of China (Grant No.~124B1017).
C.\ L.\ is supported by the National Natural Science Foundation of China (Grant No.~12575023) and the Innovation Program for Quantum Science and Technology (Grant Nos.~2021ZD0300804 and 2021ZD0300702).

\nocite{Knill1997,Panteleev2022a,Bravyi2010a,Flammia2017,Nachtergaele2006,Nachtergaele2019,Konig2014,Higgott2021,Yi2024,Baspin2026wirecodes,Kuwahara,Schumacher,Sion,Watrous,Fuchs,FR,Winter,enumerate,CSW,CKR,Harrow,SBT,CV,Storage2026}

\emph{Code}---To help readers verify our proofs, we have made the Lean code for all of them available on GitHub~\cite{LeanCode}.

\emph{Related work}---Since the work of BPT~\cite{Bravyi2010a}, considerable effort has been devoted to understanding whether the assumption of commutativity can be removed~\mbox{\cite{Haah2012,Kim2013,Haah2021,Flammia2017}}.
Despite these efforts, the quadratic bound remained open for general two-dimensional gapped Hamiltonians.

An AI-assisted study by D.~Goel~\cite{Storage2026}, posted on Hexagon, also attempted to resolve this problem.
Although this attempt also failed, we found its use of several standard techniques in quantum many-body physics particularly insightful.
We adapted some of these techniques in our proof.

We spent a great deal of time thinking about earlier attempts to remove the commutativity assumption~\mbox{\cite{Haah2012,Kim2013,Haah2021,Flammia2017}}.
We eventually approached the central difficulty from an entirely new direction and proved $kd^2\leq Cn$.
We believe that we are the first to establish the BPT bound in this generality.
We expect this result to have far-reaching implications for both quantum error correction and quantum many-body physics.

\bibliographystyle{apsrev4-2-compact}
\bibliography{references}
\end{document}


\raggedbottom
\clubpenalty=10000
\widowpenalty=10000
\displaywidowpenalty=10000

\title{\texorpdfstring{Supplemental Material for\\``Fundamental Limits on Quantum Information Storage\\in Two-Dimensional Gapped Systems''}{Supplemental Material for Fundamental Limits on Quantum Information Storage in Two-Dimensional Gapped Systems}}
\makeatletter
\let\singleauthornote\frontmatter@footnote
\newcommand{\separateauthornotes}[1]{\begingroup
  \def\@join##1##2##3{\if\relax\detokenize{##2}\relax\else ##2\comma@space\fi
    \singleauthornote{##3}}#1\endgroup}
\AddToHook{cmd/doauthor/before}{\let\frontmatter@footnote\separateauthornotes}
\makeatother
\author{Caisheng Cheng}
\thanks{These authors contributed equally to this work.}
\email{ccs112202@mail.ustc.edu.cn}
\affiliation{Hefei National Laboratory for Physical Sciences at Microscale and Department of Modern Physics, University of Science and Technology of China, Hefei, Anhui, China}
\affiliation{Shanghai Branch, CAS Centre for Excellence and Synergetic Innovation Centre in Quantum Information and Quantum Physics, University of Science and Technology of China, Shanghai 201315, China}
\affiliation{Shanghai Research Center for Quantum Sciences, Shanghai 201315, China}

\author{Chenxu Li}
\thanks{These authors contributed equally to this work.}
\affiliation{Center for Quantum Information, Institute for Interdisciplinary Information Sciences (IIIS), Tsinghua University, Beijing 100084, China}

\maketitle

Sections~\ref{sec:erasure}--\ref{sec:cellproof} are devoted to proving
the storage bound $kd^2\le Cn$ for the ground space of a uniformly
gapped two-dimensional local Hamiltonian whose terms need not commute.
In Sec.~\ref{sec:erasure} we show how transforming observables on an
erased region into sums of low-weight terms allows a single decoder to
recover all logical states.
For suitably chosen strips, Sec.~\ref{sec:strips} gives such an expansion
with the weight of each term bounded by a constant times the strip length.
Using these strips, we show in Sec.~\ref{sec:storage} that squares of
side proportional to the code distance $d$ are approximately correctable
and derive the storage bound by controlling correlations at their corners.
Section~\ref{sec:cellproof} completes the proof by establishing Eq.~\eqref{eq:cell},
the bound on conditional mutual information used where rectangles are
joined in Sec.~\ref{sec:strips} and where squares meet at a corner in
Sec.~\ref{sec:storage}.
Finally, Sec.~\ref{sec:memory-resources} relates the area of a correctable
square to the space required per logical qubit and its side length to
the minimum depth of local circuits for encoding and ground state preparation.

\setcounter{tocdepth}{2}
\begingroup
\hypersetup{linkcolor=blue}
\tableofcontents
\endgroup
\newpage

\section{Ground spaces and erasure correction}
\label{sec:erasure}

How large a square can we erase from a two-dimensional quantum memory
and still recover the encoded state from the remaining sites?
For a code of distance $d$, a square of side $r$ is exactly correctable
if $r^2<d$. To reach $r$ proportional to $d$ with a small recovery error,
we apply the distance condition term by term. An observable on the
entire square may admit an expansion in which each term acts on fewer
than $d$ sites.

\begin{figure}[!htbp]
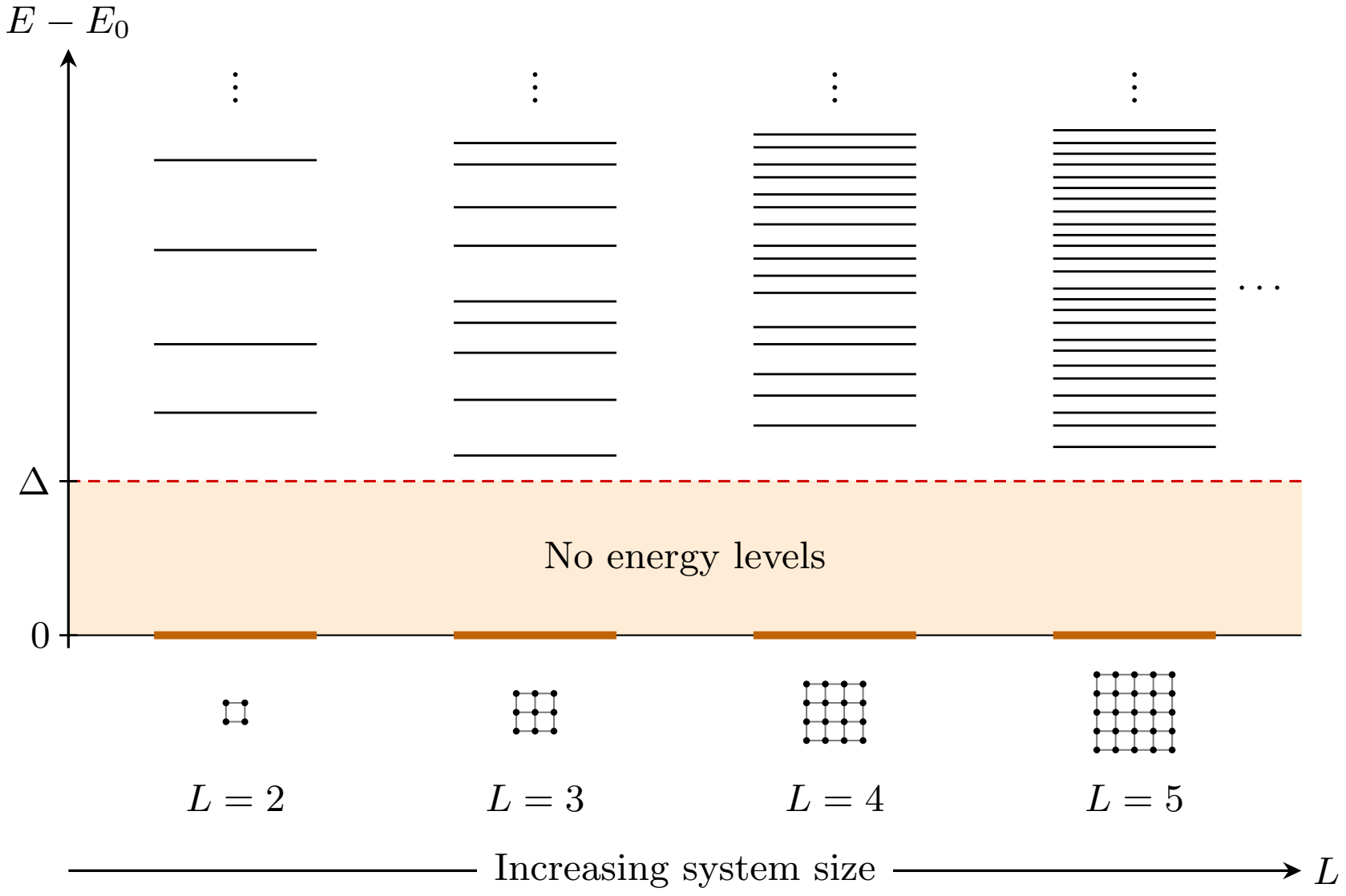

\centering
\SMDrawingGap
\caption{\textbf{A uniform lower bound on the spectral gap.}
Each column shows part of the spectrum of the lattice below it, measured from the ground energy $E_0$.
The thick orange line at zero represents the ground space of $H$, with projector $P$.
The red dashed line marks the common lower bound $\Delta$ in Eq.~\eqref{eq:gap}.
As $L$ varies, the lowest excitation energy may change, but the shaded interval $(0,\Delta)$ remains empty.}
\label{fig:uniform-gap}
\end{figure}

Let $\Lambda$ be an $L\times L$ square lattice with open or periodic
boundary conditions and a $q$-dimensional Hilbert space at each of its
$n=L^2$ sites ($q\geq2$). For $X\subseteq\Lambda$ we write
$\HH_X=\bigotimes_{x\in X}\mathbb C^q$ and $\bar X=\Lambda\setminus X$.
We identify tensor factors by their labels. Let $P$ project onto the
entire ground space of a Hamiltonian $H$ with ground energy $E_0$,
\begin{align}
 H=\sum_Z h_Z,\qquad
 h_Z=h_Z^\dagger,\qquad
 \operatorname{diam}(Z)\leq\rho,\qquad \norm{h_Z}_\infty\leq J,\qquad
 H-E_0 I_\Lambda\geq\Delta(I_\Lambda-P).
 \label{eq:gap}
\end{align}
Each $h_Z$ acts on a distinct nonempty set $Z$ with diameter measured in
the lattice graph. We allow noncommuting terms and keep $q,\rho,J$ and
the gap lower bound $\Delta>0$ fixed as $L$ varies (Fig.~\ref{fig:uniform-gap}).

Let $V\colon\HH_{\LogS}\to\HH_\Lambda$ be an encoding isometry with
$VV^\dagger=P$. We measure storage in qubits by $k=\log_2 D$, where
$D=\operatorname{rank}P$. We take $D\geq2$ since otherwise $k=0$.
The expectation of an observable on $X$ depends on the logical state
precisely when its compression to the code is nonscalar. The code distance is
\begin{align}
 d=\min\big\{|X|:\ X\subseteq\Lambda,\quad
 V^\dagger(O_X\otimes I_{\bar X})V\notin\mathbb C I_{\LogS}
 \ \text{for some }O_X\in\B(\HH_X)\big\}.
 \label{eq:distance}
\end{align}
The set $X$ may be disconnected. Our goal is to prove $kd^2\leq Cn$ with
$C$ depending only on $q,\rho,J,\Delta$. Since $k\leq n\log_2q$, it suffices
to consider $d$ larger than a constant depending on these parameters.

Erasing $X$ leaves the channel $\N_X(\sigma)=\Tr_X(V\sigma V^\dagger)$
from the logical system to $\bar X$. We call $X$ exactly correctable if a
decoding channel $\D_X\colon\bar X\to\LogS$ satisfies
$\D_X\circ\N_X=\id_{\LogS}$. The Kraus operators
$E_a=\bra a_X\otimes I_{\bar X}$ of the partial trace obey
$E_a^\dagger E_b=\ket a\!\bra b_X\otimes I_{\bar X}$.
By the Knill--Laflamme conditions~\cite{KL}, $X$ is thus correctable
if and only if every operator on $X$ has scalar compression. In this case,
choosing an eigenbasis of $\tau_X=\Tr_{\bar X}(P/D)=\sum_a p_a\ket a\!\bra a_X$
gives
\begin{align}
 \big[(\bra a_X\otimes I_{\bar X})V\big]^\dagger
 \big[(\bra b_X\otimes I_{\bar X})V\big]
 &=V^\dagger(\ket a\!\bra b_X\otimes I_{\bar X})V
 =\Tr(\tau_X\ket a\!\bra b_X)I_{\LogS}=p_a\delta_{ab} I_{\LogS}.
 \label{eq:erasure-matrix}
\end{align}
The components with $p_a=0$ vanish. Setting
$T_a=p_a^{-1/2}(\bra a_X\otimes I_{\bar X})V$ for $p_a>0$, we obtain
\begin{align}
 V=\sum_{a:p_a>0}\sqrt{p_a}\,\ket a_X\otimes T_a,\qquad
 T_a^\dagger T_b=\delta_{ab}I_{\LogS},\qquad
 \N_X(\sigma)=\sum_{a:p_a>0}p_a T_a\sigma T_a^\dagger .
 \label{eq:schmidt}
\end{align}
All encoded pure states share the same Schmidt coefficients and a
common Schmidt basis on $X$. On $\bar X$ the decoder distinguishes
the orthogonal ranges of the $T_a$ and applies the corresponding
$T_a^\dagger$. A fixed output on the orthogonal complement completes
the channel.

The side length of a correctable square enters geometric bounds on
quantum storage~\cite{BPT,FHKK}. To go beyond $r^2<d$, we use linearity
of compression. The weight of an operator is the number
of sites on which it acts nontrivially. Let
$\W_{\leq w}=\operatorname{span}\{O_Y\otimes I_{\bar Y}: |Y|\leq w,\ O_Y\in\B(\HH_Y)\}$~\cite{Kuwahara}.
Since $\operatorname{supp}(O_Y O_Z)\subseteq Y\cup Z$ and
Eq.~\eqref{eq:distance} applies term by term,
\begin{align}
 \W_{\leq a}\W_{\leq b}\subseteq\W_{\leq a+b},\qquad
 V^\dagger O V=\frac{\Tr(PO)}{D}\,I_{\LogS}
 \quad\text{for all }O\in\W_{\leq d-1}.
 \label{eq:weight}
\end{align}
The transformation that brings observables on $X$ into $\W_{\leq d-1}$
may depend on the encoded state. A single decoder must preserve every
logical state $\sigma$ and its entanglement with a reference $F$.
Let $\ket{\xi_\sigma}$ purify $\sigma$ with $\dim\HH_F=D$, and write
$\Pi_\sigma=\ket{\xi_\sigma}\!\bra{\xi_\sigma}$ and
$\ket{g_\sigma}=(V\otimes I_F)\ket{\xi_\sigma}$.
After applying a channel $\mathcal M$ with Kraus operators $M_j$ to the
logical system, we project the joint output onto $\ket{\xi_\sigma}$.
The success probability is the entanglement fidelity~\cite{Schumacher},
\begin{align}
 \Fe(\sigma,\mathcal M)
 &=\Tr\!\left[\Pi_\sigma(\mathcal M\otimes\id_F)(\Pi_\sigma)\right]
   =\sum_j\left|\bra{\xi_\sigma}(M_j\otimes I_F)\ket{\xi_\sigma}\right|^2
   =\sum_j|\Tr(\sigma M_j)|^2 .
 \label{eq:fidelity}
\end{align}

\begin{lemma}\label{lem:recovery}
Fix $X\subseteq\Lambda$ and $\eta\geq0$. Suppose that for every logical
density operator $\sigma$ one can choose an ancilla $A$ in a pure
state $\ket0_A$ and a unitary $U_\sigma$ on $\Lambda A$ such that
\begin{align}
 &\norm{\big[(U_\sigma-I_{\Lambda A})\otimes I_F\big]
             \ket{g_\sigma}\ket0_A}\leq\eta,\qquad
 {}_A\!\bra0 U_\sigma^\dagger(O_X\otimes I_{\bar X A})U_\sigma\ket0_A
       \in\W_{\leq d-1}\quad\text{for every }O_X\in\B(\HH_X).
 \label{eq:pullback}
\end{align}
Then a single decoding channel $\D_X$ acting on $\bar X$ satisfies
\begin{align}
 \min_\sigma\Fe(\sigma,\D_X\circ\N_X)\geq1-\eta^2,\qquad
 \norm{\D_X\circ\N_X-\id_{\LogS}}_\diamond\leq2\eta .
 \label{eq:decoder}
\end{align}
\end{lemma}

\begin{proof}
Fix $\sigma$ and compare $V_0=V\otimes\ket0_A$ with the auxiliary
encoding $\widetilde V_\sigma=U_\sigma V_0$. Since the same $U_\sigma$
satisfies Eq.~\eqref{eq:pullback} for all $O_X$, Eq.~\eqref{eq:weight} gives
\begin{align}
 \widetilde V_\sigma^\dagger(O_X\otimes I_{\bar X A})\widetilde V_\sigma
 &=V^\dagger\!\left[{}_A\!\bra0 U_\sigma^\dagger
     (O_X\otimes I_{\bar X A})U_\sigma\ket0_A\right]V
 =\Tr(\widetilde\tau_X O_X) I_{\LogS},
 \label{eq:auxiliary}
\end{align}
where $\widetilde\tau_X=\Tr_{\bar X A}(\widetilde V_\sigma\widetilde V_\sigma^\dagger/D)$.
The reduced state on $X$ is independent of the logical input to
$\widetilde V_\sigma$, so Eq.~\eqref{eq:schmidt} gives an exact
decoder $\R_\sigma$ on $\bar X A$.

For the original code, appending $\ket0_A$ commutes with tracing out $X$.
The receiver can therefore prepare $A$ after the erasure and use the
decoder $\D_\sigma(Y)=\R_\sigma(Y\otimes\ket0\!\bra0_A)$ on $\bar X$.
Taking the same Kraus representation $\{K_j\}$ of $\R_\sigma\circ\Tr_X$
for both encodings, we find for every logical state $\omega$
\begin{align*}
 \sum_j K_j\widetilde V_\sigma\omega\widetilde V_\sigma^\dagger K_j^\dagger
 &=\R_\sigma\!\left[\Tr_X(\widetilde V_\sigma\omega\widetilde V_\sigma^\dagger)\right]
 =\omega,\\
 \sum_j K_j V_0\omega V_0^\dagger K_j^\dagger
 &=\R_\sigma\!\left[\Tr_X(V\omega V^\dagger)\otimes\ket0\!\bra0_A\right]
 =(\D_\sigma\circ\N_X)(\omega).
\end{align*}
We compare the two encodings on $\ket{\xi_\sigma}$, for which
Eq.~\eqref{eq:pullback} bounds the distance between the encoded
purifications. By the first identity, the failure probability for the
auxiliary code is
\begin{align*}
 0=1-\Fe(\sigma,\id_{\LogS})
 =\sum_j\norm{(I-\Pi_\sigma)(K_j\widetilde V_\sigma\otimes I_F)\ket{\xi_\sigma}}^2 .
\end{align*}
Each projected vector thus vanishes separately. Subtracting it from
the corresponding vector for $V_0$ gives
\begin{align}
 1-\Fe(\sigma,\D_\sigma\circ\N_X)
 &=\Tr\!\left[(I-\Pi_\sigma)\big[(\D_\sigma\circ\N_X)\otimes\id_F\big](\Pi_\sigma)\right]
   =\sum_j\norm{(I-\Pi_\sigma)(K_j V_0\otimes I_F)\ket{\xi_\sigma}}^2
   \nonumber\\
 &=\sum_j\norm{(I-\Pi_\sigma)
           \big[K_j(V_0-\widetilde V_\sigma)\otimes I_F\big]\ket{\xi_\sigma}}^2
   \leq\sum_j\norm{\big[K_j(V_0-\widetilde V_\sigma)\otimes I_F\big]\ket{\xi_\sigma}}^2
   \nonumber\\
 &=\bra{\xi_\sigma}\left[(V_0-\widetilde V_\sigma)^\dagger
      \left(\sum_j K_j^\dagger K_j\right)(V_0-\widetilde V_\sigma)
                  \otimes I_F\right]\ket{\xi_\sigma}
   \nonumber\\
 &=\norm{\big[(V_0-\widetilde V_\sigma)\otimes I_F\big]\ket{\xi_\sigma}}^2
   =\norm{\big[(I_{\Lambda A}-U_\sigma)\otimes I_F\big]\ket{g_\sigma}\ket0_A}^2
   \leq\eta^2 ,
 \label{eq:failure}
\end{align}
where we used contractivity of the orthogonal projection and
$\sum_j K_j^\dagger K_j=I_{\Lambda A}$. The disturbance of the encoded
purification thus bounds the error independently of the coefficients
in the operator expansion.

Equation~\eqref{eq:failure} allows the decoder to depend on $\sigma$.
For each $\sigma$,
$\max_{\D}\Fe(\sigma,\D\circ\N_X)\geq\Fe(\sigma,\D_\sigma\circ\N_X)\geq1-\eta^2$,
where $\D$ ranges over all channels from $\bar X$ to the logical system.
In Eq.~\eqref{eq:fidelity} the projection probability is affine in $\D$
at fixed $\sigma$, while the sum of squared moduli is convex in $\sigma$
at fixed $\D$. The sets of logical states and decoding channels are
compact and convex. Continuity in each argument then allows us to
apply the minimax theorem~\cite{Sion},
\begin{align}
 1-\eta^2
 &\leq\min_\sigma\max_{\D:\bar X\to\LogS}\Fe(\sigma,\D\circ\N_X)
 =\max_{\D:\bar X\to\LogS}\min_\sigma\Fe(\sigma,\D\circ\N_X).
 \label{eq:minimax}
\end{align}
Choose $\D_X$ attaining the maximum on the right. For the difference of
two channels it suffices to maximize the output trace norm over pure inputs
with a reference of dimension $D$~\cite{Watrous}. Any two purifications
of $\sigma$ on this space differ by a unitary on $F$. Applying the
Fuchs--van de Graaf inequality~\cite{Fuchs} to the pure target $\Pi_\sigma$ gives
\begin{align}
 \norm{\D_X\circ\N_X-\id_{\LogS}}_\diamond
 &=\max_\sigma\norm{\big[(\D_X\circ\N_X)\otimes\id_F\big](\Pi_\sigma)
                     -\Pi_\sigma}_1
 \leq 2\sqrt{1-\min_\sigma\Fe(\sigma,\D_X\circ\N_X)}\leq2\eta .
 \tag*{\qedhere}
\end{align}
\end{proof}

For a square of side $r$, the weight condition in Eq.~\eqref{eq:pullback}
holds whenever each transformed observable admits an expansion into
terms of weight at most $cr$ with $cr<d$. In Sec.~\ref{sec:storage} we partition the
square into a fixed number of rectangular tiles and use recovery on
smaller squares to confine observables to strips along the grid lines.
The strips have total length $O(r)$, but their width $b$ grows with
$r$, so a direct count gives only $O(rb)$ sites. In Sec.~\ref{sec:strips} we show how
to choose the positions of the strips so that each strip of length
$\lambda$ contributes only $O(\lambda)$ sites to the support of each
term, uniformly over the allowed widths.

\allowdisplaybreaks[1]

\section{Recovery of observables on strips}
\label{sec:strips}

Consider a strip of length $\lambda$ and width $b$ along one of the grid
lines in Sec.~\ref{sec:erasure}. Recovering its interior from a narrow boundary layer
reduces the width, but leaves two strips of almost the original length.
Repeating the same operation would nearly double the total length at each
scale. We will use the freedom to place the strip on either side of the
grid line. For a suitable choice of its position, one narrower strip suffices
over most of the length. The portion of the opposite edge that must be
retained can vary from one term of the observable to another.

We work on a torus of side $N$. For periodic boundary conditions $N=L$.
For open boundary conditions we embed the lattice in a torus of side
$N=10L$ and add $\Delta(I-\ket0\!\bra0)$ at each unused site.
The strength bound becomes $\max\{J,\Delta\}$. The added sites are
in a fixed product state in the ground space, so the
degeneracy and the lower bound on the gap are unchanged. Taking a matrix
element in this product state cannot enlarge the support of an operator,
and every original operator is still available. Thus the distance in \eqref{eq:distance}
is unchanged. We use the periodic maximum norm distance for neighborhoods
$X^{+v}=\{x:\dist(x,X)\le v\}$ and keep the graph distance in \eqref{eq:gap}.
Intervals of sites are half open, and the row coordinate increases downwards.

Fix a logical state $\sigma$ and write $\ket g=\ket{g_\sigma}$ as in
Sec.~\ref{sec:erasure}. An operator on a set of sites is extended by the identity on
the remaining systems. In particular $\bar X$ denotes the complement
on the torus, and the full complement of $X$ in $\ket g$ is $\bar X F$.
The constants below may depend on $q,\rho,J,\Delta$. We take $d$
sufficiently large and use natural logarithms throughout this section.

\begin{lemma}\label{lem:strip}
Let $\inter$ be an interval of $\lambda\le\min(d,N)$ columns and let
$b$ be an integer with $1\le b\le(\log\lambda)^5$. For at least half the rows $y$
in any interval of $b^2$ consecutive rows, the strip $Y_y$ and the
surrounding region $\Omega_y$ given by
\begin{align}
 Y_y=\inter\times[y,y+b),\qquad
 \Omega_y=\inter\times[y-b^2,y+b^2)
 \label{eq:strips}
\end{align}
admit a unitary $U$ on $\Omega_y A$ with an ancilla in state $\ket0_A$
such that
\begin{align}
 \norm{(U-I)\ket g\ket0_A}&\le\lambda^{-30},\nonumber\\
 {}_A\!\bra0 U^\dagger(O_{Y_y E}\otimes I_A)U\ket0_A
 &\in\operatorname{span}\big\{O_{ZE}\otimes I_{\overline{Z\cup E}}:
      Z\subseteq\Omega_y,\ |Z|\le C\lambda,\ O_{ZE}\in\B(\HH_{Z E})\big\}
 \label{eq:stripbound}
\end{align}
for every $E\subseteq\overline{\Omega_y}$ and every $O_{Y_y E}$.
The same statement holds with rows and columns interchanged.
\end{lemma}

For fixed $g$ and $y$ the same operation works for all the observables
in Eq.~\eqref{eq:stripbound}. The region $E$ allows a term to meet
several strips. Pulling it back within one region leaves the support
outside that region contained in $E$. To see how a long edge can disappear,
we start with recovery on a single rectangle.

\subsection{Decoupling across a boundary}
\label{sec:boundary}

Suppose $X$ is the part of a rectangle to be removed from the support
of an observable and $C$ is the part to be retained. We allow a third
region $W$ in the rectangle on which the observable acts trivially.
Denote the rest of the system, including $F$, by $R$. The cost of
recovering $X$ from $C$ is governed by the conditional mutual information
$e=I_g(X:R\mid C)=S(XC)+S(CR)-S(C)-S(XCR)$.
Indeed, by the recovery theorem of Fawzi and Renner~\cite{FR}, there is a
channel $\R_{C\to XC}$ with
$\fid(g_{XCR},(\R\otimes\id_R)(g_{CR}))\ge\exp(-e/2)$,
where $\fid(\alpha,\beta)=\norm{\sqrt\alpha\sqrt\beta}_1$.

We first swap the input on $X$ into an ancillary register. A Stinespring
dilation of $\R$ then prepares $XC$ from $C$. Let $U_{\rm rec}$ implement
these operations unitarily, collect the ancillary registers in $A$,
and put $\ket\zeta=\ket g\ket0_A$. The original and
recovered states on $XCR$ now have purifications on the same system.
By Uhlmann's theorem (see Appendix~B of Ref.~\cite{FR}), a unitary $U_{\rm env}$ on $WA$
can align these purifications. Choosing its phase so that the overlap is
real and nonnegative and taking $U=U_{\rm env}^\dagger U_{\rm rec}$, we obtain
\begin{align}
 \norm{(U-I)\ket\zeta}^2
 &=2-2\operatorname{Re}\bra\zeta U_{\rm env}^\dagger U_{\rm rec}\ket\zeta
   =2-2\fid\big(g_{XCR},(\R\otimes\id_R)(g_{CR})\big)
   \le 2(1-\ee^{-e/2})\le e,\nonumber\\
 {}_A\!\bra0 U^\dagger O_{XCR}U\ket0_A
 &= {}_A\!\bra0 U_{\rm rec}^\dagger U_{\rm env}O_{XCR}
                    U_{\rm env}^\dagger U_{\rm rec}\ket0_A
  = {}_A\!\bra0 U_{\rm rec}^\dagger O_{XCR}U_{\rm rec}\ket0_A
   \nonumber\\
 &= I_{XW}\otimes(\R^\dagger\otimes\id_R)(O_{XCR}).
 \label{eq:localrec}
\end{align}
The swap in the first operation makes the last line independent of the
input on $X$. Thus even an approximate recovery of the state removes
$X$ exactly from the support of the observable.

When $C$ surrounds $X$ on all sides, we may take $W$ empty. Purity
then gives $I_g(X:R\mid C)=I_g(X:R)$. We will show that for a rectangle
$X$ in the central square of side $2m$ of a correctable square of side
$20m$, a boundary layer of width $v=O(\log^2 m)$ suffices to make
$I_g(X:\overline{X^{+v}}F)$ at most $m^{-100}$. Here
$m$ is large, $m\le d$, $20m<N-2$, and it suffices that the outer
square $Q$ have a decoder with
$\norm{\D_Q\circ\N_Q-\id_{\LogS}}_\diamond\le1/4$.
This last condition will let us apply the estimate at successively
larger scales in Sec.~\ref{sec:storage}.

The gap in \eqref{eq:gap} separates the whole code from its orthogonal complement.
To apply a spectral filter to one particular purification, we need to
separate $\ket g$ from the other vectors in the ground space as well.
We adapt the exterior perturbation and local swap from Ref.~\cite{Storage2026}. Shift $E_0$ to zero and write $P_F=P\otimes I_F$.
If $Q$ is exactly correctable, the isometries $T_a$ of \eqref{eq:schmidt} have mutually
orthogonal ranges in $\bar Q$. Hence the operator
$E=\sum_{a:p_a>0}(T_a\otimes I_F)\Pi_\sigma(T_a^\dagger\otimes I_F)$
is a projection on $\bar Q F$ and
\begin{align}
 (I_Q\otimes E)(V\otimes I_F)
 &=\sum_{a,b:p_a p_b>0}\sqrt{p_b}\,\ket b_Q\otimes
   (T_a\otimes I_F)\Pi_\sigma(T_a^\dagger T_b\otimes I_F)
   =(V\otimes I_F)\Pi_\sigma,\nonumber\\
 H\otimes I_F+\Delta(I-I_Q\otimes E)
 &\ge \Delta(I-P_F)+\Delta(P_F-\ket g\!\bra g)
  =\Delta(I-\ket g\!\bra g).
 \label{eq:exact}
\end{align}
The projection preserves the ground space and the added term annihilates
$\ket g$. Thus the modified Hamiltonian has a unique ground state with
gap at least $\Delta$ and agrees with $H$ inside $Q$.

For an approximate decoder the operator that selects $\ket g$ can couple
the code to excited states. To bound this coupling, let
$\mathcal M=\D_Q\circ\N_Q$ be the recovered logical channel.
By duality, $\op{(\mathcal M^\dagger\otimes\id_F)(O)-O}\le\op O/4$.
The Neumann series and the unitality of $\D_Q^\dagger$ give a Hermitian
operator $B$ on $\bar Q F$ with
\begin{align}
 B&=(\D_Q^\dagger\otimes\id_F)
     \big[(\mathcal M^\dagger\otimes\id_F)^{-1}(\Pi_\sigma)\big],
 &\op B&\le\sum_{j\ge0}4^{-j}=\tfrac43,\nonumber\\
 (V^\dagger\otimes I_F)B(V\otimes I_F)
 &=(\mathcal M^\dagger\otimes\id_F)
     \big[(\mathcal M^\dagger\otimes\id_F)^{-1}(\Pi_\sigma)\big]
    =\Pi_\sigma,
 &P_F B P_F&=\ket g\!\bra g .
 \label{eq:exterior}
\end{align}
Writing $G_s(t)=(2\pi s)^{-1/2}\exp[-t^2/(2s)]$, we average $B$ under
$\tau_t^H(B)=\ee^{\ii tH}B\ee^{-\ii tH}$. This leaves its compression
unchanged, while the gap suppresses the off-diagonal block,
\begin{align}
 B_m&=\int_{\mathbb R}G_m(t)\tau_t^H(B)\,dt,\qquad
 P_F B_m P_F=\ket g\!\bra g,\nonumber\\
 \op{(I-P_F)B_m P_F}
 &=\op{(I-P_F)\int_{\mathbb R}G_m(t)\ee^{\ii tH}\,dt\, B P_F}
  =\op{(I-P_F)\ee^{-mH^2/2}B P_F}\le\tfrac43\ee^{-m\Delta^2/2}.
 \label{eq:filter}
\end{align}

We now localize the perturbation outside the concentric square $\pp$
of side $16m$. The reference $F$ can have dimension as large as the
code, so we carry out the localization on physical sites alone.
Write $\E_Y$ for averaging over independent Haar unitaries on the
sites of $Y$. For a unitary $U_x$ at $x\notin Y$ the average
$\E_Y(\tau_t^H(U_x))$ acts trivially on $YF$. Telescoping the
averages one site at a time and applying the Lieb--Robinson
bound~\cite{NS,NSY} between physical sites gives
\begin{align}
 \op{[\tau_t^H(U_x),O_{YF}]}
 &=\op{[\tau_t^H(U_x)-\E_Y(\tau_t^H(U_x)),O_{YF}]}\nonumber\\
 &\le 2\op{O_{YF}}\op{\tau_t^H(U_x)-\E_Y(\tau_t^H(U_x))}
 \le 2\op{O_{YF}}\sum_{y\in Y}\sup_{U_y}\op{[\tau_t^H(U_x),U_y]}\nonumber\\
 &\le C\op{O_{YF}}\ee^{v_0|t|}
       \sum_{y\in Y}\ee^{-\mu_0\dist(x,y)}
 \le C'\op{O_{YF}}\ee^{v_0|t|-\mu\dist(x,Y)} .
 \label{eq:lr}
\end{align}
Here $0<\mu<\mu_0$ absorbs the polynomial growth of lattice balls.
The distinct interaction supports in \eqref{eq:gap} have bounded diameter,
so the total interaction strength at a site is bounded uniformly.
The same argument applies to two copies paired site by site, with
local dimension $q^2$. Applying Eq.~\eqref{eq:lr} to $B$ on $\bar Q F$,
we obtain
\begin{align}
 \op{B_m-\E_{\pp}(B_m)}
 &\le \sum_{x\in\pp}\int_{\mathbb R}G_m(t)
       \sup_{U_x}\op{[\tau_{-t}^H(U_x),B]}\,dt\nonumber\\
 &\le C m^2\left(\ee^{v_0 a m-\mu m}
                +\int_{|t|>am}G_m(t)\,dt\right)\le C\ee^{-cm},
 \label{eq:twirl}
\end{align}
where $a>0$ is chosen with $v_0 a<\mu/2$. For
$B_{\rm diag}=P_F B_m P_F+(I-P_F)B_m(I-P_F)$ the operator
$H\otimes I_F-(\Delta/4)B_{\rm diag}$ has energy $-\Delta/4$ on
$\ket g$, zero on the rest of $\operatorname{ran}P_F$, and energy at
least $\Delta-(\Delta/4)(4/3)=2\Delta/3$ on $\ker P_F$.
Replacing $B_{\rm diag}$ by $\E_{\pp}(B_m)$ changes this Hamiltonian
in operator norm by at most $\epsilon\le C\ee^{-cm}$ by
Eqs.~\eqref{eq:filter} and \eqref{eq:twirl}. The two lowest eigenvalues change by at most
$\epsilon$ each. Let $\ket\omega$ be the perturbed ground state.
On $\ket g^\perp$ the unperturbed operator is nonnegative, whereas
the perturbed ground energy is at most $-\Delta/4+\epsilon$.
Projecting the eigenvalue equation onto this complement yields
\begin{align}
 H_\omega&=H\otimes I_F-\tfrac{\Delta}{4}\E_{\pp}(B_m),\qquad
 \operatorname{gap}(H_\omega)\ge\tfrac{\Delta}{4}-2\epsilon\ge\tfrac{\Delta}{8},\nonumber\\
 \dt(\omega,g)&=\norm{(I-\ket g\!\bra g)\ket\omega}
 \le\frac{\norm{(\Delta/4)[B_{\rm diag}-\E_{\pp}(B_m)]\ket\omega}}
              {\Delta/4-\epsilon}
 \le\frac{\epsilon}{\Delta/4-\epsilon}\le C\ee^{-cm}.
 \label{eq:pinned}
\end{align}
We use $\dt(\alpha,\beta)=\tfrac12\norm{\alpha-\beta}_1$ and identify
a unit vector with its density operator in expressions involving states.

We next compare two regions before and after exchanging one of them
between two copies of $\ket\omega$. The exchange replaces their joint
state in the first copy by the product of its marginals. Its effect
far from the exchange boundary can be estimated by filtering a single
operator near that boundary.

Partition the system as $X B Y$, with $X,B\subset\pp$ and $Y$ containing
the exterior, including $F$, and the entire inner rim of width $\rho$
of $\pp$. We use either Hamiltonian in Eqs.~\eqref{eq:exact}
and \eqref{eq:pinned}, and denote its unique ground state by
$\ket\omega$ and its gap by $\gamma$. Put $I_0=I_\omega(X:Y)$.
For the eigenvalues and eigenvectors $(a_i,\ket i)$ of $\omega_{XY}$
and $(b_j,\ket{j'})$ of $\omega_X\otimes\omega_Y$, Jensen's inequality
gives
\begin{align*}
 \fid(\omega_{XY},\omega_X\otimes\omega_Y)
 &\ge\Tr\!\left[\sqrt{\omega_{XY}}\sqrt{\omega_X\otimes\omega_Y}\right]
   =\sum_{i,j}a_i|\langle i|j'\rangle|^2
         \exp\!\left[-\tfrac12\log(a_i/b_j)\right]\\
 &\ge\exp\!\left[-\tfrac12\Tr\omega_{XY}
     \big(\log\omega_{XY}-\log(\omega_X\otimes\omega_Y)\big)\right]
   =\ee^{-I_0/2}.
\end{align*}
We sum over nonzero weights, using
$\supp\omega_{XY}\subseteq\supp\omega_X\otimes\supp\omega_Y$.
By Uhlmann's theorem we can embed $B$ isometrically into sufficiently
large registers $B_XB_Y$ by an isometry $J_B$ so that
$\ket\chi=J_B\ket\omega$ has overlap at least $\ee^{-I_0/2}$ with a
product of purifications of $\omega_X$ and $\omega_Y$.
Let $S_X$ exchange the two copies of $X$, and put
$\ket\psi=\ket\omega^{\otimes2}$, $\ket\phi=S_X\ket\psi$.
Pulling the exchange on $B_X$ back to the two copies of $B$ yields
a contraction $W$ with a real positive transition amplitude,
\begin{align}
 W&=(J_B^\dagger)^{\otimes2}S_{B_X}J_B^{\otimes2},\nonumber\\
 z&=\bra\phi W\ket\psi
   =\bra\chi^{\otimes2}S_X S_{B_X}\ket\chi^{\otimes2}
   =\Tr\!\left[\left(\Tr_{YB_Y}\ket\chi\!\bra\chi\right)^2\right]
   \ge \norm{\Tr_{YB_Y}\ket\chi\!\bra\chi}_\infty^2
   \ge \ee^{-2I_0}.
 \label{eq:swapoverlap}
\end{align}

Let $H_1$ be the sum of two copies of the chosen Hamiltonian, shifted
to ground energy zero, $H_0$ the sum of the local terms wholly in $\pp$,
and $H'_i=S_XH_iS_X$. For $M_i(t)=\ee^{\ii tH'_i}W\ee^{-\ii tH_i}$
let $T_1=\int_{\mathbb R}G_u(t)M_1(t)\,dt$, $u\ge1$. The two ground
state equations give the forward and reverse transitions with the
same filter,
\begin{align}
 T_1\ket\psi-z\ket\phi
   &=\big(\ee^{-u(H'_1)^2/2}-\ket\phi\!\bra\phi\big)W\ket\psi,
 &\norm{T_1\ket\psi-z\ket\phi}&\le\ee^{-u\gamma^2/2},\nonumber\\
 T_1^\dagger\ket\phi-z\ket\psi
   &=\big(\ee^{-uH_1^2/2}-\ket\psi\!\bra\psi\big)W^\dagger\ket\phi,
 &\norm{T_1^\dagger\ket\phi-z\ket\psi}&\le\ee^{-u\gamma^2/2}.
 \label{eq:bothways}
\end{align}

To localize these transitions, let $\Gamma$ be the union of $B$ and
the supports of the terms of $H_0$ crossing the boundary of $X$.
Take $X_0\subseteq X$, $Y_0\subseteq Y$, keeping the rim and the
whole exterior in $Y_0$. We require, for fixed positive $\mu,\nu$
with $\mu$ sufficiently small,
\begin{align}
 \sum_{x\in(X_0\cup Y_0)\cap\pp}
            \ee^{-\mu\dist(x,\Gamma)} \le C\ee^{-\nu u}.
 \label{eq:margins}
\end{align}
This condition accommodates a varying distance from the boundary,
as will occur near the corners of a square in Sec.~\ref{sec:storage}.
Terms supported entirely in $X$ occur in identical pairs in the two
copies, so $H'_0-H_0$ is supported on the crossing terms. Write this
difference as $\sum_Z k_Z$ and let $U_x$ be a unitary on the pair of sites
at $x$. Duhamel's formula and Eq.~\eqref{eq:lr} within $\pp$ give
\begin{align}
 \op{[U_x,M_0(t)]}
 &\le\op{[\tau_{-t}^{H_0}(U_x),W]}
      +\op{\tau_{-t}^{H'_0}(U_x)-\tau_{-t}^{H_0}(U_x)}\nonumber\\
 &\le\op{[\tau_{-t}^{H_0}(U_x),W]}
   +\left|\int_0^t\sum_Z\op{[k_Z,\tau_{-s}^{H_0}(U_x)]}\,ds\right|
 \le C\ee^{v_1|t|-\mu\dist(x,\Gamma)}.
 \label{eq:near}
\end{align}
In the sum over $Z$ we used the bounded incident strength and decreased
the spatial decay rate to absorb the growth of lattice balls.

The part $K=H_1-H_0=H'_1-H'_0$ may contain an arbitrary interaction
outside $\pp$. Its wholly exterior terms commute with $M_0(t)$.
For each term $h$ crossing the rim, averaging on
$D_h=\pp\cap\supp h$ makes $M_0(t)$ commute with $h$. Summing over these terms, with
$\mathcal C=(X_0\cup Y_0)\cap\pp$, Eqs.~\eqref{eq:margins}
and \eqref{eq:near} imply
\begin{align*}
 \op{[K,M_0(t)]}
 &\le 2\sum_{h}\op h
       \op{M_0(t)-\E_{D_h}(M_0(t))}
 \le 2\sum_{x\in\mathcal C}\sum_{h:x\in D_h}\op h
                  \sup_{U_x}\op{[U_x,M_0(t)]}
 \le C\ee^{v_1|t|-\nu u},\\
 \op{M_1(t)-\E_{\mathcal C}(M_0(t))}
 &\le \left|\int_0^t\op{[K,M_0(s)]}\,ds\right|
      +\sum_{x\in\mathcal C}\sup_{U_x}\op{[U_x,M_0(t)]}
 \le C\ee^{v_2|t|-\nu u}.
\end{align*}
The integral follows by differentiating
$\ee^{\ii(t-s)H'_1}M_0(s)\ee^{-\ii(t-s)H_1}$.
We choose $a>0$ with $av_2<\nu/2$ and average this local approximation
over times $|t|\le au$. Including the discarded Gaussian tail gives
\begin{align*}
 T=\int_{-au}^{au}G_u(t)\E_{\mathcal C}(M_0(t))\,dt,\qquad
 \op{T-T_1}\le C\ee^{av_2u-\nu u}+\int_{|t|>au}G_u(t)\,dt\le C\ee^{-cu}.
\end{align*}
Hence both errors in
Eq.~\eqref{eq:bothways} with $T$ in place of $T_1$ are bounded by
$\delta=C\ee^{-cu}$. Only the spectrum of the full Hamiltonian enters
Eq.~\eqref{eq:bothways}.

It remains to compare the two reduced states in the first copy.
Indeed, tracing out the second copy and the complement of $X_0Y_0$
in the first gives
\begin{align*}
 \Tr_{\rm rest}\ket\psi\!\bra\psi
 &=\omega_{X_0Y_0},&
 \Tr_{\rm rest}\ket\phi\!\bra\phi
 &=\Tr_{\rm rest}\!\left[S_X(\omega\otimes\omega)S_X^\dagger\right]
   =\omega_{X_0}\otimes\omega_{Y_0}.
\end{align*}
After the swap, $X_0$ and $Y_0$ come from different copies.
Since $T$ acts only on the two copies of $\pp\setminus\mathcal C$,
it commutes with every joint observable $O$ on $X_0Y_0$.
Using both transitions of Eq.~\eqref{eq:bothways} in the variational
expression for the trace distance, we find
\begin{align*}
 2z\,\dt(\omega_{X_0Y_0},\omega_{X_0}\otimes\omega_{Y_0})
 &=\sup_{\op O\le1}
       \left|z\bra\phi O\ket\phi-z\bra\psi O\ket\psi\right|\nonumber\\
 &=\sup_{\op O\le1}\left|
     \bra\phi O\big(z\ket\phi-T\ket\psi\big)
     +\bra\phi[O,T]\ket\psi
     +\big(\bra\phi T-z\bra\psi\big)O\ket\psi\right|\nonumber\\
 &\le\norm{T\ket\psi-z\ket\phi}
        +\norm{T^\dagger\ket\phi-z\ket\psi}\le 2\delta .
\end{align*}
Dividing by the transition amplitude in Eq.~\eqref{eq:swapoverlap} therefore gives
\begin{align}
 \dt(\omega_{X_0Y_0},\omega_{X_0}\otimes\omega_{Y_0})
 \le\frac{\delta}{z}\le C\exp\!\left[2I_\omega(X:Y)-cu\right].
 \label{eq:swapbound}
\end{align}
Thus an information bound
$I_\omega(X:Y)=o(u)$ suffices for exponential decoupling farther inside
the two regions.

For rectangles we can obtain the required preliminary information
bound by joining smaller rectangles along a seam. Only the ends
of this seam require a separate estimate. We state it here in the
form needed below. Its proof in Sec.~\ref{sec:cellproof} uses
Eqs.~\eqref{eq:exact} and \eqref{eq:swapbound} on squares of area
less than $d$.

\begin{lemma}\label{lem:cell}
Let $G$ be a square of side $1\le l\le(1+\log d)^8$ in a planar portion of the torus and $B$ a union
of any of the eight neighboring squares of side $l$ in the same grid.
If $Y$ is disjoint from $GB$ and its physical sites are at distance
at least $l/10$ from $G$, then
\begin{align}
 I_g(G:Y\mid B)\le C_1(1+\log l)^{K_1}.
 \label{eq:cell}
\end{align}
The system $Y$ may include the reference $F$.
\end{lemma}

To transfer the estimate to $\omega$ we use the conditional entropy
bound of Winter~\cite{Winter}. At trace distance $\epsilon\le1$ the
change in $S(X\mid Y)$ is at most
$f(\epsilon,X)=2\epsilon |X|\log q+(1+\epsilon)h_2(\epsilon/(1+\epsilon))$,
where $h_2$ is binary entropy in nats. The change in $I(X:Y\mid B)$
is at most $2f(\epsilon,X)$, independently of the size of $YB$.
Consequently Eq.~\eqref{eq:cell} holds with adjusted constants on
$\omega$ for all the squares of side $O(\log^2 m)$ used below.
For comparison to a product of marginals it suffices to apply the
entropy bound once to $S(X\mid Y)$.

We now prove the rectangle estimate announced above. With $X$ in
the central square of side $2m$ and $v=\lceil C_{\rm rec}\log^2 m\rceil$,
we claim
\begin{align}
 I_g(X:\overline{X^{+v}}F)\le m^{-100},\qquad
 I_\omega(X:\overline{X^{+v}}F)\le m^{-100}.
 \label{eq:rect}
\end{align}
Let $w=\lceil c_0\log m\rceil$ for a sufficiently large constant $c_0$.
As we increase the allowed side sum of the rectangle from $R_0=1000t_0$
to $R_j=(9/8)^jR_0$, we increase the thickness from $t_0=100w$ to
$t_j=t_0+2jw$. Stop at the least $j_*$ with $R_{j_*}\ge5m$.
At scale $j$ we prove the bound $m^{-110}$ for $\omega$ with thickness
$t_j$ for rectangles with both sides at least $t_j$, side sum at most
$R_j$, and contained in the central square enlarged by $(j_*-j+1)w$.
This extra margin accommodates the enlargement in the next calculation.

Set $A=X^{+w}$, $\tau=t_j-2w$ and $Y=\overline{A^{+\tau}}F$.
At $j=0$ cover $A$ by all squares of a grid of spacing
$\lfloor\tau/8\rfloor$ that meet it. There are at most a constant number.
Insert the squares one at a time in $I_\omega(A:Y)$ after enlarging
$A$ to the cover. For each new square $G$, write the earlier ones as
$B$ touching $G$ and $D$ farther away. The chain rule gives
$I(G:Y\mid BD)\le I(G:YD\mid B)$, so Lemma~\ref{lem:cell} bounds
the total by $C(1+\log\tau)^{K_1}$.

At $j>0$ we have $\tau=t_{j-1}$. If the side sum of $A$ is at most
$R_{j-1}$, the preceding scale already gives $I_\omega(A:Y)\le m^{-110}$.
Otherwise let the sides of $A$ be $a\ge l$. Bisect the longer side,
leaving a central seam of width $\tau$ if $l\ge3\tau$ and of width
$l$ otherwise. Denote the two remaining rectangles by $A_L,A_R$,
with lengths differing by at most one. Since $a>R_{j-1}/2$ and
$R_{j-1}\ge900\tau$, each has length at least $3\tau$ and side sum at
most $3(R_j+4w)/4+1\le R_{j-1}$. Their distance is at least $\tau+1$,
and they fit in the preceding enlarged square.

For $l<3\tau$ the seam is a single square. Keep the adjacent $l$-square
on either side in the conditioning system and move the rest to $Y$ in
the chain rule bound. For $l\ge3\tau$ insert the two end squares of side
$\tau$ and keep the two adjacent squares on each side measured from that
end. In both cases the remaining sites are at distance at least a third
of the inserted side length. Denote these one or two squares by $G_i$,
their retained neighbors by $B_i$, and the more distant earlier sites by
$D_i$. If the seam has a middle $M$, its dimensions are $\tau$ by
$l-2\tau$ and $M^{+\tau}\subseteq A$. Writing $B=(\bar A F)\setminus Y$,
purity changes the conditioning on all of $A\setminus M$ to conditioning
on this exterior layer. Suppressing the state label, we find
\begin{align}
 I(M:Y\mid A\setminus M)
 &= I(M:Y\mid B)=I(M:YB)-I(M:B)\le m^{-110},\nonumber\\
 I(A:Y)
 &=I(A_L:Y)+I(A_R:Y\mid A_L)
   +\sum_i I(G_i:Y\mid B_iD_i)+I(M:Y\mid A\setminus M)\label{eq:seam}\\
 &\le I(A_L:Y)+I(A_R:YA_L)+\sum_i I(G_i:YD_i\mid B_i)+I(M:YB)
 \le 3m^{-110}+C(1+\log\tau)^{K_1}.\nonumber
\end{align}
Terms with $M$ are omitted in the short case. In particular no factor
proportional to the length of the seam appears.

Since $j_*=O(\log m)$, the bound on $I_\omega(A:Y)$ is $o(w)$.
The two inner regions $X$ and $\overline{X^{+t_j}}F$ are separated
from the intervening layer and the crossing interactions by at least
$w-O(\rho)$. The sum in Eq.~\eqref{eq:margins} is at most
$Cm^2\ee^{-\mu w}$. Increasing $c_0$ gives, by Eq.~\eqref{eq:swapbound},
trace distance at most $m^{-120}$ from the product on these regions,
and $f(m^{-120},X)\le m^{-110}$. This completes the induction.
Extend a shorter side to $t_{j_*}$ within the central square when
necessary. With $v\ge2t_{j_*}$, monotonicity under discarding sites
and Eq.~\eqref{eq:pinned} give Eq.~\eqref{eq:rect}.

A long boundary need not be straight. In the strip construction below
it will have a sequence of steps, and in Sec.~\ref{sec:storage} we will encounter a
rectangle with its four corners removed. In both cases it is the number
of corners that enters the preliminary information estimate. We give
the argument for the state $\omega$ of Eq.~\eqref{eq:rect}, so that it
also applies when $Q$ is only approximately correctable.

Let $A$ in the central square of side $2m$ be a union of $n_A$
rectangular tiles. Extend the horizontal and vertical cuts across
the bounding rectangle. All cuts and the four outer edges lie on
the same square grid of spacing $v$, with consecutive parallel lines
at least $20v$ apart. Call the tiles in $A$ occupied. Whenever
two diagonally opposite tiles at a vertex are occupied, assume that
at least one of the two intervening tiles is occupied as well. Write
$Y=\overline{A^{+2v}}F$. We claim that
\begin{align}
 I_\omega(A:Y)\le C n_A\left[m^{-100}+(1+\log v)^{K_1}\right].
 \label{eq:tiles}
\end{align}

To see this, trim a layer of width $v$ from each side shared by two
occupied tiles. The remaining rectangles have sides at least $18v$ and
are pairwise more than $v$ apart. At diagonal contacts the intervening
occupied tile ensures this separation in at least one coordinate.
Along a shared side the omitted strip has width $2v$. At each end of
the strip fill the first $2v$ of its length with $v$-squares, counting
each square only once at a junction. The unfilled middles are rectangles
of width $2v$ and length at least $16v$. Each is more than $v$ from
the exterior of $A$ and from every other middle, since at a crossing
the perpendicular strip extends only $v$ past the cut.

Insert the trimmed rectangles, the end squares and the middles, in
this order, in the chain rule for $I_\omega(A:Y)$. At each insertion
let $D$ be the part already included. For an end square $G$ write
$D=B_G D_G$, where $B_G$ is the union of all $v$-squares of $D$
touching $G$, including those in the trimmed rectangles. For a middle $M$, let $Z_M$ be the complement
of $DMY$ in the purification. In particular $Z_M$ includes all the
other middles yet to be filled. With $R$ denoting a trimmed rectangle,
Eqs.~\eqref{eq:cell} and \eqref{eq:rect} give
\begin{align*}
 I_\omega(R:Y\mid D)
 &\le I_\omega(R:YD)
 \le I_\omega(R:\overline{R^{+v}}F)\le m^{-100},\\
 I_\omega(G:Y\mid D)
 &=I_\omega(G:YD_G\mid B_G)-I_\omega(G:D_G\mid B_G)
 \le C(1+\log v)^{K_1},\\
 I_\omega(M:Y\mid D)
 &=I_\omega(M:Y\mid Z_M)
   =I_\omega(M:YZ_M)-I_\omega(M:Z_M)\\
 &\le I_\omega(M:\overline{M^{+v}}F)\le m^{-100}.
\end{align*}
The last two lines use purity and the separation of the unfilled
middles. Each occupied tile meets at most four shared sides, so the
sum of these contributions proves Eq.~\eqref{eq:tiles}. In Sec.~\ref{sec:storage}, removing four congruent
squares from the corners of a rectangle leaves five occupied tiles
in a $3\times3$ grid, to which the same estimate applies whenever the
cuts obey the spacing condition.

We now choose the scales for the strip. For large $b\le(\log d)^5$ put
\begin{align}
 t=\lceil b^{1/3}\rceil,\qquad p=\lfloor b^{1/40}\rfloor,\qquad
 M=\lceil\exp(4b^{1/10})\rceil,\qquad m=10M .
 \label{eq:scales}
\end{align}
Here $m=d^{o(1)}$ uniformly in $b$, so the square of side $20m$ is
exactly correctable by \eqref{eq:distance} and $\omega=g$ by Eq.~\eqref{eq:exact}.
A layer of thickness $t$ is much wider than $v=O(b^{1/5})$.
Let $X$ lie in a square of side $3M$, with a common top edge and a
lower boundary consisting of at most $p+2$ horizontal sections of
nondecreasing height. Each section has width and height at least $t$,
and each nonzero change of height is at least $t$. The following bound
holds for this shape, its reflections and rectangles of arbitrary thickness,
\begin{align}
 I_g(X:\overline{X^{+t}}F)\le M^{-10}.
 \label{eq:steps}
\end{align}

For a rectangle this follows from Eq.~\eqref{eq:rect}. For a stepped
boundary, enlarge $X$ by $\lfloor t/4\rfloor$ and let $A$ be the union
of all $v$-squares meeting the enlargement. The extended edges of $A$
produce $O((p+2)^2)$ tiles. The steps move by the same amount before
rounding, so the parallel lines remain separated by at least $t-2v>20v$.
The monotonicity of the heights ensures the condition at diagonal
contacts. Both $X$ and $\overline{X^{+t}}F$ are a distance of order $t$
from the intervening layer between $A$ and $Y=\overline{A^{+2v}}F$.
Since $\log m=o(t)$, the sum in Eq.~\eqref{eq:margins} is at most
$Cm^2\ee^{-c t}$ and we may take $u=t$. Combining
Eqs.~\eqref{eq:tiles} and \eqref{eq:swapbound}, we obtain
\begin{align*}
 I_g(A:Y)&\le C(p+2)^2\big[m^{-100}+(1+\log v)^{K_1}\big]=o(t),\\
 \dt\big(g_{X\overline{X^{+t}}F},g_X\otimes g_{\overline{X^{+t}}F}\big)
 &\le C\exp\!\left[2I_g(A:Y)-ct\right]\le C\ee^{-c't},\\
 I_g(X:\overline{X^{+t}}F)&\le f(C\ee^{-c't},X)\le M^{-10}.
\end{align*}
Thus Eq.~\eqref{eq:localrec} allows us to recover the interior from
a boundary layer surrounding it on all sides. To retain only one long
edge we need to estimate the cost of giving up the opposite edge.

\subsection{Conditional mutual information along a stepped boundary}
\label{sec:stair}

We place the part of the rectangle above the target strip in $W$
in Eq.~\eqref{eq:localrec}. Recovery from $C$ then leaves just the
lower edge and the two short ends. How much information about the
exterior do we lose by giving up the upper edge? We will bound the
mean of $I_g(X:\bar\Omega F\mid C)$ over individual rectangles $\Omega$. Increasing their
heights successively lets us count the contribution of the common
exterior only once. The correlations across their vertical sides
require a second average, over the widths of the rectangles.

\begin{figure}[!htbp]
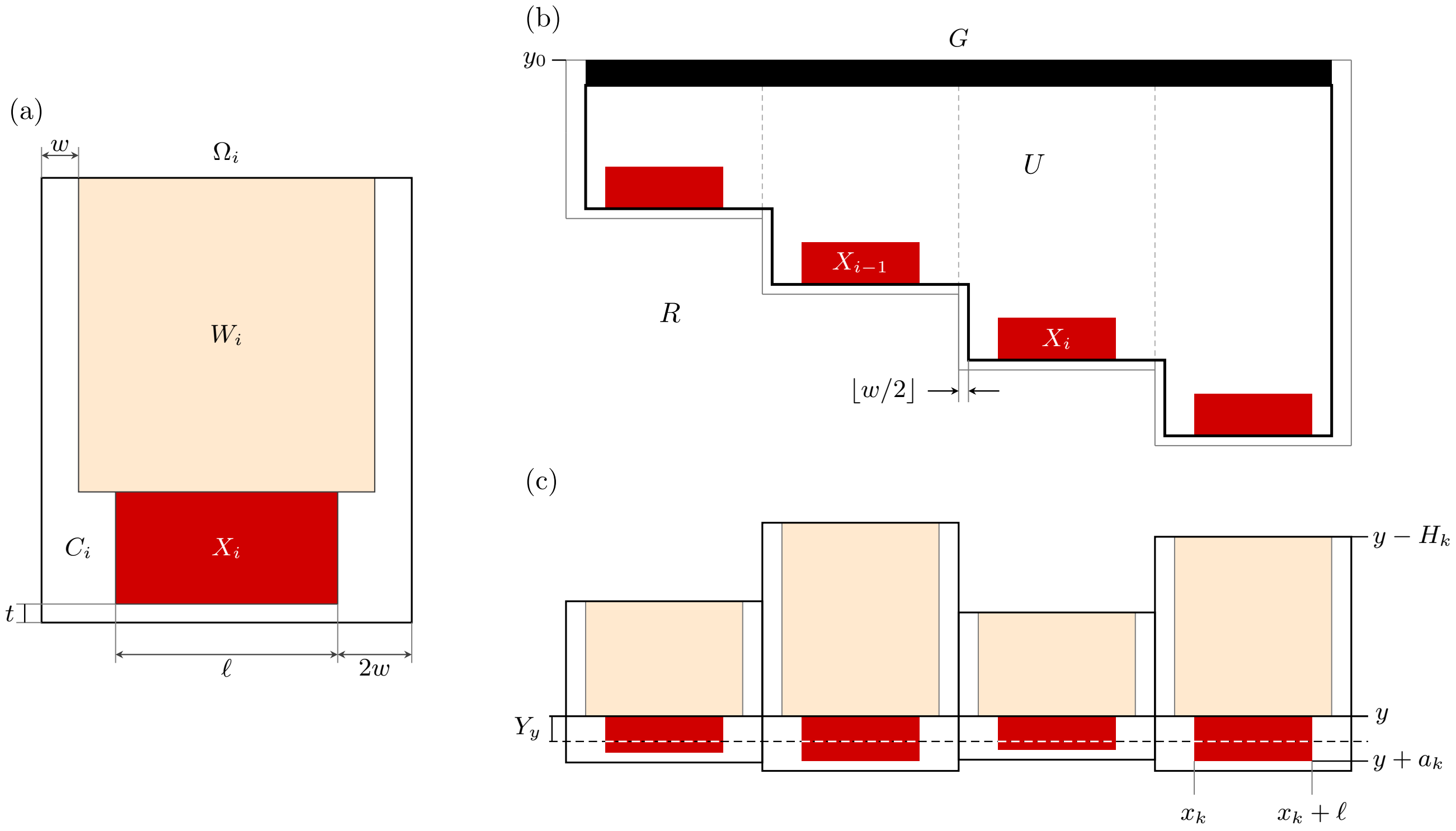

\centering
\SMDrawingTargets
\caption{\textbf{From staggered targets to a common starting row.}
(a) The white region $C_i$ separates the red target $X_i$ from the sides and bottom of $\Omega_i$.
In the central $\ell$ columns, $W_i$ (pale orange) lies above $X_i$ and $C_i$ occupies the bottom $t$ rows.
(b) The rectangles share a top row $y_0$, but successive targets are offset by $3b$ rows.
The stepped region $U$ below the black strip $G$ contains every $W_i\setminus G$ and $X_i$.
Thus a single conditional mutual information $I(U:R\mid G)$ bounds the sum in Eq.~\eqref{eq:onecost}.
(c) For recovery on $Y_y$, all targets start at row $y$.
In rectangle $k$, the target spans $[y,y+a_k)$ and covers the strip in the central columns since $a_k\ge b$.
The dashed line marks $y+b$. Margins are exaggerated.}
\label{fig:strip-targets}
\end{figure}

With $t,p,M$ as in Eq.~\eqref{eq:scales}, place $p$ adjacent rectangles
$\Omega_i$ of width $\ell+4w$ along the same top row $y_0$, starting
at column $x_0$. For $j\in\mathcal J_b=\mathbb Z\cap[b^{1/10},2b^{1/10}]$
take $\ell=2^j$ and $w=\lfloor\ell/b^5\rfloor$. Then $t\ll w\ll\ell$
and the collection fits in a square of side $M$. The central $\ell$
columns in rectangle $i$ start at $x_i=x_0+(i-1)(\ell+4w)+2w$.
For integers $a,h\in[b,2b]$ put $h_i=h+3bi$. The step height ensures
$h_{i-1}+a<h_i$ for $i>1$. In coordinates relative to $(x_i,y_0)$,
let
\begin{align}
 \Omega_i&=[-2w,\ell+2w)\times[0,h_i+a+t),&
 W_i&=[-w,\ell+w)\times[0,h_i),\nonumber\\
 X_i&=[0,\ell)\times[h_i,h_i+a),&
 C_i&=\Omega_i\setminus(W_i\cup X_i).
 \label{eq:patch}
\end{align}
In the central columns $C_i$ consists of just the bottom $t$ rows [Fig.~\ref{fig:strip-targets}(a)].
The extra columns at either end separate $X_i$ from the adjacent
rectangles. Let $R$ be the exterior of all the rectangles, including
$F$, and $Z_i=\bigcup_{k\ne i}\Omega_k$. In the pure state $g$ the
conditional mutual information in Eq.~\eqref{eq:localrec} splits as
\begin{align}
 e_i=I(X_i:Z_iR\mid C_i)
 &=I(X_i:Z_iR\mid W_i)
   =I(X_i:R\mid W_i)+I(X_i:Z_i\mid W_i R)\nonumber\\
 &=I(X_i:R\mid W_i)+I(X_i:Z_i\mid C_i).
 \label{eq:split}
\end{align}
The two uses of duality put the upper region $W_i$ in the conditioning
when comparing to the common exterior, and the end columns in the
conditioning when comparing to neighboring rectangles.

Both comparisons involve the information between regions $U$ and $V$
on opposite sides of a rectangle $G$ whose two sides have length at
least $10t$. In the horizontal direction $U$ adjoins the left side
of $G$ and has the same height. It is a rectangle and $V$ lies to the
right of $G$, possibly extending above or below it. In the vertical
direction $U$ has a flat top adjoining the bottom of $G$ across its
full width and a stepped lower boundary as in Eq.~\eqref{eq:steps}.
Here $V$ may be any system outside $GU$ at distance greater than $t$
from $U$ and from the bottom $4t$ rows of $G$. We use these geometries
and their reflections within the local squares specified above.
In both cases, for some fixed $K$,
\begin{align}
 I(U:V\mid G)\le C(1+\log b)^K .
 \label{eq:gapcmi}
\end{align}

To see why this cost is independent of the length of the separating
rectangle, remove a layer $H$ of thickness $t$ along its four edges,
leaving $G_0$. By purity, Eq.~\eqref{eq:steps}, and the chain rule,
\begin{align*}
 I(G_0:UV\mid H)&\le I(G_0:\bar G F\mid H)=I(G_0:\bar G F)\le M^{-10},\\
 I(U:V\mid G)&\le I(UG_0:V\mid H)
  = I(U:V\mid H)+I(G_0:V\mid HU)\le I(U:V\mid H)+M^{-10}.
\end{align*}
Adjoin the full end of $H$ nearest $U$ to $U$ and the opposite end
to $V$, forming $U'$ and $V'$. Each transfer from the conditioning
system to either argument increases the expression by a nonnegative
chain rule term. Two bars of thickness $t$ remain. Starting at $U'$,
let $B_1$ be the union of the initial $t$-square in each bar, $B_2$
the next pair and $B_3$ the rest. With $Z=V'B_3$,
\begin{align}
 I(U:V\mid H)
 &\le I(U':V'\mid B_1B_2B_3)
 \le I(U'B_1:Z\mid B_2)\nonumber\\
 &= I(U':ZB_2)-I(U':B_2)+I(B_1:Z\mid U'B_2)
 \le M^{-10}+I(B_1:Z\mid U'B_2).
 \label{eq:ends}
\end{align}
Indeed $U'$ is a rectangle or a stepped region more than $t$ sites
from $ZB_2$. Split $B_1$ into its two squares by the chain rule.
For each square retain as conditioning the next square in its bar
and the two adjacent squares in the end just added to $U$. All other
conditioning sites can be moved to the distant argument, including
the square at the opposite end of the common edge. The grid for each
of these two applications of Lemma~\ref{lem:cell} can be chosen
independently. This proves Eq.~\eqref{eq:gapcmi}.

To sum Eq.~\eqref{eq:split}, take $G$ to be the top $b$ rows across
all $p$ rectangles with the outermost $w$ columns at either end omitted.
Starting with $G$, adjoin $W_i\setminus G$ and then $X_i$ for
$i=1,\ldots,p$. Just before the first of these two additions the
region is $A_i=G\cup\bigcup_{k<i}(W_k\cup X_k)$. Just before the
second it is $A_i\cup W_i=L_iW_iD_i$, where $L_i$ and $D_i$ lie
to the left and right of $W_i$. Since $A_i\cap W_i=G\cap W_i$, the
chain rule gives, with entropies evaluated in $g$,
\begin{align}
 \sum_{i=1}^p I(X_i:R\mid W_iL_iD_i)
 &=\sum_{i=1}^p\big[I((W_i\setminus G)X_i:R\mid A_i)
                    -I(W_i\setminus G:R\mid A_i)\big]\nonumber\\
 &\le I\left(\bigcup_{i=1}^p[(W_i\setminus G)\cup X_i]:R\,\middle|\,G\right)
 \le I(U:R\mid G) \le C(1+\log b)^K .
 \label{eq:onecost}
\end{align}
As shown in Fig.~\ref{fig:strip-targets}(b), $U$ starts immediately below $G$ and has the same horizontal
extent. Its lower edge in rectangle $i$ is at $y_0+h_i+a$ (excluded),
with each internal step displaced to the right by $\lfloor w/2\rfloor$.
The displacement preserves the inclusion of $W_i\setminus G$ and $X_i$
because $W_i$ starts $w$ columns inside its rectangle. It also separates
the vertical part of the step from the exterior below the preceding
rectangle. The bottom $t$ rows give a distance $t+1$ from the exterior
directly below each horizontal section. The end margins and $b-4t>t$
ensure separation at the ends and above. This is the vertical geometry
of Eq.~\eqref{eq:gapcmi}.

Including $L_iD_i$ in the conditioning introduces two lateral
contributions. For the contribution from the neighbors let
$Z_{<i}=\bigcup_{k<i}\Omega_k$ and $Z_{>i}=\bigcup_{k>i}\Omega_k$.
Within $\Omega_i$ denote the two outer bars of width $w$ by $L_0,R_0$
and the central $\ell+2w$ columns by $P_i$, suppressing $i$ on the bars.
Moving $C_i\cap P_i$ from the conditioning to $X_i$ and adjoining
$W_i$ gives $I(X_i:Z_i\mid C_i)\le I(P_i:Z_i\mid L_0R_0)$.
Substituting in Eq.~\eqref{eq:split} and expanding both contributions,
we obtain
\begin{align}
 \sum_{i=1}^p e_i
 &=\sum_{i=1}^p I(X_i:Z_iR\mid C_i)
   =\sum_{i=1}^p\big[I(X_i:R\mid W_i)+I(X_i:Z_i\mid C_i)\big]\nonumber\\
 &\le\sum_{i=1}^p\big[I(X_i:L_iD_iR\mid W_i)
                       +I(P_i:Z_{<i}Z_{>i}\mid L_0R_0)\big]\nonumber\\
 &=\sum_{i=1}^p I(X_i:R\mid W_iL_iD_i)
   +\sum_{i=1}^p\big[I(X_i:L_i\mid W_i)+I(X_i:D_i\mid W_iL_i)\big]\nonumber\\
 &\quad+\sum_{i=1}^p\big[I(P_i:Z_{<i}\mid L_0R_0)
                    +I(P_i:Z_{>i}\mid L_0R_0Z_{<i})\big]\nonumber\\
 &\le I(U:R\mid G)
   +\sum_{i=1}^p\big[I(X_i:L_i\mid W_i)+I(X_i:D_i\mid W_iL_i)\big]\nonumber\\
 &\quad+\sum_{i=1}^p\big[I(P_iR_0:Z_{<i}\mid L_0)
                    +I(Z_{<i}L_0P_i:Z_{>i}\mid R_0)\big].
 \label{eq:expose}
\end{align}
The first term now contributes only $C(1+\log b)^K/p$ to the mean.
Each of the four remaining terms compares the two sides of a vertical
cut. We will sum their contributions by resolving the shorter side
into successive columns.

Place a cut between columns $x-1$ and $x$. Starting at the same
top row on its two sides, take heights $10t\le H_-\le H_+\le10pb$.
On the taller side take a rectangle $D_*$ of width $M$. On the shorter
side let $Q_c$ be the column of height $H_-$ at distance $c$ from the
cut, starting with $c=0$. Thus $Q_c$ is at $x-1-c$ if the shorter side
is on the left, and at $x+c$ otherwise. Write $Q_{[a,c)}$ for columns
$a$ through $c-1$. With $w_j=\lfloor 2^j/b^5\rfloor$ and $m_j=10p\,2^j$
we have $10t\le w_j<m_j<M$ for large $b$. At a fixed cut and fixed
heights the increments in the chain rule are the same for all $j$,
\begin{align}
 \sum_{j\in\mathcal J_b}I(D_*:Q_{[w_j,m_j)}\mid Q_{[0,w_j)})
 &=\sum_{j\in\mathcal J_b}\sum_{c=w_j}^{m_j-1}
     I(D_*:Q_c\mid Q_{[0,c)})\nonumber\\
 &=\sum_{c=10t}^{M-1}\left(\sum_{j\in\mathcal J_b}
   \mathbf1_{\{c/(10p)<2^j<(c+1)b^5\}}\right)
       I(D_*:Q_c\mid Q_{[0,c)})\nonumber\\
 &\le [1+\log_2(20pb^5)]\sum_{c=10t}^{M-1}I(D_*:Q_c\mid Q_{[0,c)})\nonumber\\
 &=[1+\log_2(20pb^5)]\,I(Q_{[10t,M)}:D_*\mid Q_{[0,10t)})
 \le C(1+\log b)^K\log b .
 \label{eq:cuts}
\end{align}
The last inequality is Eq.~\eqref{eq:gapcmi} with $G=Q_{[0,10t)}$,
$U=Q_{[10t,M)}$ and $V=D_*$, reflecting the rectangles if necessary.
The gain comes from the multiplicity of each column, which grows only
logarithmically in $b$.

To apply Eq.~\eqref{eq:cuts}, retain the leftmost $w$ columns of $W_i$
in the conditioning of $I(X_i:L_i\mid W_i)$ and transfer the rest
to $X_i$. The sites in $L_i$ fit within height $h_i$ by
$h_{i-1}+a<h_i$ for $i>1$. In $I(X_i:D_i\mid W_i L_i)$ retain
the rightmost $w$ columns of $W_i$ and transfer the rest, including
$L_i$, to $X_i$. To the right only $G$ has been included.
In the last two terms of Eq.~\eqref{eq:expose} the bars $L_0,R_0$
already have the required width. In the order of the four terms,
the cut, the side containing the conditioning columns and the two
heights are therefore
\begin{align*}
 (x_i,\mathrm{left},h_i,h_i+a),&\qquad
 (x_i+\ell,\mathrm{right},h_i,h_i+a),\\
 (x_i-w,\mathrm{left},h_i+a+t,h_i+a+t),&\qquad
 (x_i+\ell+2w,\mathrm{left},h_i+a+t,h_p+a+t).
\end{align*}
Enlarging the targets on either side to the rectangles in
Eq.~\eqref{eq:cuts} preserves the conditioning columns, since
$p(\ell+4w)\le m_j$. The heights are independent of $j$.

The cuts themselves move with $j$. We average their positions before
summing over widths. For any one of these four geometries, fix
$i,h,a,y_0$ and let $f_j(x)$ denote the summand on the left of
Eq.~\eqref{eq:cuts} at cut $x$. The cut in the actual configuration is
$x_0+s_j$, with $|s_j|\le 2p\,2^j$. For an interval $\mathcal J$ of
length $\lambda_0\ge M^2$ all its translates lie in an interval
$\mathcal J^+$ of length at most $2\lambda_0$. By nonnegativity,
\begin{align}
 \frac1{\lambda_0|\mathcal J_b|}\sum_{j\in\mathcal J_b}
                    \sum_{x_0\in\mathcal J} f_j(x_0+s_j)
 &=\frac1{\lambda_0|\mathcal J_b|}\sum_{j\in\mathcal J_b}
                    \sum_{x\in\mathcal J+s_j} f_j(x)
 \le \frac1{\lambda_0|\mathcal J_b|}\sum_{x\in\mathcal J^+}
                    \sum_{j\in\mathcal J_b} f_j(x)\nonumber\\
 &\le \frac{C(1+\log b)^K\log b}{|\mathcal J_b|}.
 \label{eq:translate}
\end{align}
Here we sum over integer representatives of the intervals on the
torus, retaining multiplicities. This use of translations allows for
spatially varying interactions.

Choose $i$ uniformly in $\{1,\ldots,p\}$, $j$ uniformly in $\mathcal J_b$,
and the upper left corner $(x_i,y_0+h_i)$ of $X_i$ uniformly in a
rectangle of $\lambda$ columns and $b^2$ rows, all independently.
For the widths in Lemma~\ref{lem:strip}, $\log\lambda\ge b^{1/5}$
ensures $\lambda\ge M^2$ for large $b$. Fix $h,a$ for the moment.
Translating the positions back to the origins $(x_0,y_0)$ shifts
them by $O(p\ell)=o(\lambda)$ columns and $O(pb)=o(b^2)$ rows.
Enlarge the domains to common intervals $\mathcal J_x,\mathcal J_y$
of lengths $2\lambda,2b^2$. With $e_i$ evaluated at the indicated
origin, Eqs.~\eqref{eq:onecost}, \eqref{eq:expose} and
\eqref{eq:translate} now give
\begin{align}
 \E e_i
 &\le\frac1{\lambda b^2|\mathcal J_b|p}
  \sum_{y_0\in\mathcal J_y}\sum_{j\in\mathcal J_b}
  \sum_{x_0\in\mathcal J_x}\sum_{i=1}^p e_i(x_0,y_0;j,h,a)\nonumber\\
 &\le \frac{C(1+\log b)^K}{p}
       +\frac{C(1+\log b)^K\log b}{|\mathcal J_b|}
 \le C'(1+\log b)^K\left(b^{-1/40}+b^{-1/10}\log b\right)
 \le b^{-1/60}.
 \label{eq:avg}
\end{align}
This estimate is uniform in $h,a$ and therefore holds also when both
are chosen independently and uniformly from the integers in $[b,2b]$.

We now pass from targets at staggered heights to a strip on which
all targets begin at the same row $y$. The quantity $e_i$ in
Eq.~\eqref{eq:split} depends only on the rectangle, its partition and
its full complement. Consequently we may choose the height label
independently for each rectangle in the strip.

For a fixed $j$ set $l_j=\ell+4w$ and take a uniform offset $s$ modulo
$l_j$ from the left endpoint of $\inter$. Keep the $m_s$ full rectangles
of width $l_j$ in this grid, using a single interval of integer columns
even when $\lambda=N$. For large $b$, $m_s\ge\lambda/(2l_j)$.
Write $x_{s,k}$ for the first central column of the $k$th rectangle
and $\bar e_j(x,y)$ for the average over $i,h,a$ at target position
$(x,y)$. Each admissible start occurs for just one offset. Thus
\begin{align*}
 \frac1{l_j}\sum_{s=0}^{l_j-1}\frac1{m_s}
       \sum_{k=1}^{m_s}\bar e_j(x_{s,k},y)
 &\le\frac2\lambda\sum_{s=0}^{l_j-1}\sum_{k=1}^{m_s}
       \bar e_j(x_{s,k},y)
 \le\frac2\lambda\sum_{x\in\inter}\bar e_j(x,y).
\end{align*}
Averaging over $j$ and any $b^2$ consecutive rows gives a mean cost of
at most $2b^{-1/60}$ by Eq.~\eqref{eq:avg}.

We will use this choice recursively. The lower edge retained in a
rectangle must fit in a narrower strip. We also reserve an upper strip
in case both edges are needed. Assume Lemma~\ref{lem:strip} for smaller
widths and fix $y,j,s$. In rectangle $k$ write $x_k=x_{s,k}$
and draw $i_k,h^{(k)},a_k$ independently with the distributions of
$i,h,a$ above. To align the targets at row $y$ as in Fig.~\ref{fig:strip-targets}(c),
we set the top row of rectangle $k$ to $y-H_k$, where $H_k=h^{(k)}+3bi_k$.
The two narrower strips have a common column interval and starting
rows given by
\begin{align}
 b'=3t,\qquad \lambda'=\ell-2t,\qquad
 \inter'_k=[x_k+t,x_k+\ell-t),\qquad
 y_{k,\mathrm u}=y-H_k,\qquad y_{k,\mathrm l}=y+a_k-t .
 \label{eq:children}
\end{align}
Since $\log\lambda'=\Theta(b^{1/10})$, we have
$b'\le(\log\lambda')^5$ and $b'<\sqrt b$ for large $b$.
The two regions of Eq.~\eqref{eq:strips} for these strips are disjoint
because $(b')^2=o(b)$. Both lie in $\Omega_y$, as $H_k+a_k+t=O(pb)=o(b^2)$.

For fixed $i_k$, varying $h^{(k)}$ and $a_k$ independently moves the two
starting rows through $b+1$ consecutive positions each. Let $\mathcal G_k$
be the event that both positions admit the operations of the induction
hypothesis for $\inter'_k$. Each complete interval of $(b')^2$ positions
contains at least half admissible rows. We resample only $(h^{(k)},a_k)$
in each rectangle, conditioning on its own $\mathcal G_k$. Write $e(k)$
for its conditional mutual information. With $m=m_s$, the original
and resampled expectations over the local pairs, for fixed height
labels, satisfy
\begin{align}
 \Pr(\mathcal G_k)
 &\ge\left[\frac{\lfloor(b+1)/(b')^2\rfloor(b')^2}{2(b+1)}\right]^2
 \ge\tfrac19,\nonumber\\
 \E'\left[\frac1m\sum_{k=1}^m e(k)\right]
 &=\frac1m\sum_{k=1}^m
 \frac{\E[e(k)\mathbf1_{\mathcal G_k}]}{\Pr(\mathcal G_k)}
 \le\frac9m\sum_{k=1}^m \E e(k).
 \label{eq:choose}
\end{align}
The distribution of the height labels, offset, width and row is
unchanged. Averaging over these choices bounds the new mean by
$18b^{-1/60}$. Hence at least half the rows admit a placement with
mean at most $36b^{-1/60}$. Fix one such placement for each of these
rows. For $\mathcal E=\{k:e(k)>b^{-1/120}\}$ we have
\begin{align}
 \frac{|\mathcal E|}m
 &\le \frac{b^{1/120}}m\sum_{k=1}^m e(k)\le36b^{-1/120},
 & \max_{k\notin\mathcal E}\sqrt{e(k)}&\le b^{-1/240}.
 \label{eq:chosen}
\end{align}
For every rectangle outside $\mathcal E$, Eq.~\eqref{eq:localrec}
now removes the upper edge at a small cost in vector norm. Adding
these costs over all rectangles would still give a bound growing
with the length of the strip. We next show how to perform the
recoveries jointly while allowing a few additional upper edges in
each term of the transformed observable.

\subsection{Joint recovery and the weight of observables}
\label{sec:joint}

The two requirements in Eq.~\eqref{eq:stripbound} concern different
objects. The vector estimate tests the action of the unitary on a
single state. The support estimate tests its action on every observable
on the strip. This distinction allows us to compensate for the
accumulated change of the state while retaining the local action of
the recoveries on most rectangles.

Consider $m$ disjoint regions of at most $B$ physical sites each,
with independent ancillas in pure states. Let $U_i$ be a unitary on region $i$
and its ancilla, and suppose $\norm{(U_i-I)\ket\zeta}\le\delta\le1$
for the same encoded purification $\ket\zeta$ with all ancillas attached.
We include any additional pure registers in $\ket\zeta$ as they are
introduced. For $\lambda\ge3$ and $j_*=\lceil42\log\lambda\rceil$
with $j_* B<d$, we will construct a unitary $\widehat U$ satisfying
\begin{align}
 \norm{(\widehat U-I)\ket\zeta}\le\lambda^{-32},\qquad
 \#\{\text{exceptional regions in each term}\}
 \le C\left(m\sqrt\delta+m^{3/4}B^{1/4}\sqrt{\log\lambda}\right).
 \label{eq:joint}
\end{align}
Here the expansion is obtained by writing an observable as a sum of
products on its support, conjugating by $\widehat U$, and contracting
the ancillary registers with their initial states. Outside the
exceptional regions of each resulting term, the factors are the
ordinary local pullbacks under $U_i$, or identities, up to an overall
scalar. In particular a local identity remains an identity there. The
exterior support does not grow.

The product of the $U_i$ gives the desired pullback everywhere, with
a vector error bounded by $m\delta$, proving the claim for $\delta=0$.
For $\delta>0$, inverting the entire product would also undo the
change in support. Instead we arrange that the inverse phase can be
computed on the spectral subspaces carrying most of the input weight,
with each term of the computation acting on few regions.

A finite clock makes the phases discrete. A longer period reduces the
fraction of clocks returning to zero but allows a larger deviation
from the input before a clock returns. We take
$L_{\rm c}=\max(2,\lceil\delta^{-1/2}\rceil)$, which balances
$m/L_{\rm c}$ and $mL_{\rm c}\delta$ in the support bound below.
Prepare each clock in $\ket+=L_{\rm c}^{-1/2}\sum_{a=0}^{L_{\rm c}-1}\ket a$
and advance it while applying $U_i$, undoing the preceding powers
when it returns to $\ket0$. The resulting unitary and its spectral
projection at eigenvalue $1$ are
\begin{align}
 S_i&=\sum_{a=0}^{L_{\rm c}-2}\ket{a+1}\!\bra a\otimes U_i
        +\ket0\!\bra{L_{\rm c}-1}\otimes U_i^{1-L_{\rm c}},
 &S_i^{L_{\rm c}}&=I,\qquad
 \Pi_i=\frac1{L_{\rm c}}\sum_{a=0}^{L_{\rm c}-1} S_i^a .
 \label{eq:clock}
\end{align}
If
$\ket\zeta=\ket+_i\ket{\zeta_i}$, the vector
$L_{\rm c}^{-1/2}\sum_a\ket a_i U_i^a\ket{\zeta_i}$ belongs to the
range of $\Pi_i$. The observable $K=\sum_i(I-\Pi_i)$ counts the nonzero
eigenphases in each joint eigenspace of the $S_i$. Hence
\begin{align}
 \av K
 &=\sum_{i=1}^m\norm{(I-\Pi_i)\ket\zeta}^2
 \le\frac1{L_{\rm c}}\sum_{i=1}^m\sum_{a=0}^{L_{\rm c}-1}
     \norm{(U_i^a-I)\ket{\zeta_i}}^2
 \le\frac{m\delta^2}{L_{\rm c}}\sum_{a=0}^{L_{\rm c}-1}a^2
 \le mL_{\rm c}^2\delta^2 .
 \label{eq:mean}
\end{align}
Here $\av O=\bra\zeta O\ket\zeta$. To attain the accuracy $\lambda^{-32}$
we need the probability that $K$ substantially exceeds its mean.
The code distance allows us to estimate high moments of this fluctuation.

In fact the following estimate holds for a sum $K$ of any $m$ projections
on the respective regions and their ancillas. Let $X=K-\av K I$ and
$u_j=\av{|X|^{2j}}^{1/(2j)}$. Write $\ket{\alpha_i}$ for the
initial local ancilla, excluding the clock, and
$\ket\alpha=\bigotimes_i\ket{+,\alpha_i}$ for their joint state
with the clocks. With the ground energy of $H$ still set to zero, the Hamiltonian
$\widetilde H=H+\Delta\sum_i(I-\ket{+,\alpha_i}\!\bra{+,\alpha_i})$
has ground projection $\widetilde P=P\otimes\ket\alpha\!\bra\alpha
\otimes I_F$ and gap at least $\Delta$. Each summand of $X^j$ meets at
most $j$ regions. Taking the ancilla matrix element of the whole power
and using \eqref{eq:weight} gives, for $1\le j\le j_*$,
\begin{align}
 \bra\alpha X^j\ket\alpha\in\W_{\le jB},\qquad
 \widetilde P X^j\widetilde P
 &=\big(P\bra\alpha X^j\ket\alpha P\big)\otimes
        \ket\alpha\!\bra\alpha\otimes I_F
   =\av{X^j}\widetilde P .
 \label{eq:power}
\end{align}
The component of $X^j\ket\zeta$ orthogonal to the ground space costs
energy at least $\Delta$ per unit squared norm. We compare this energy
to the change of the count under a single interaction,
\begin{align}
 2\Delta\big(u_j^{2j}-|\av{X^j}|^2\big)
 &=2\Delta\bra\zeta X^j(I-\widetilde P)X^j\ket\zeta
   \le 2\bra\zeta X^j\widetilde H X^j\ket\zeta\nonumber\\
 &=\av{2X^j\widetilde H X^j-X^{2j}\widetilde H-\widetilde H X^{2j}}
   =\av{[X^j,[\widetilde H,X^j]]}.
 \label{eq:energy}
\end{align}
Only the power $X^j$ in Eq.~\eqref{eq:power} requires scalar
compression. This is why $jB<d$ suffices.

Write $K=\sum_{a=0}^m a P_a$, $x_a=a-\av K$ and
$\ket{\zeta_a}=P_a\ket\zeta$. Each term $h$ of $\widetilde H$ meets
at most a fixed number $\nu\ge1$ of regions. It preserves the count
on the others, so $P_a hP_c=0$ when $|a-c|>\nu$. Within this band,
$|x_a^j-x_c^j|\le j\nu(\min\{|x_a|,|x_c|\}+\nu)^{j-1}$. Resolving the
two sides of the interaction in the same spectral projections gives
\begin{align}
 \left|\av{[X^j,[h,X^j]]}\right|
 &=\left|\sum_{|a-c|\le\nu}
       (2x_a^j x_c^j-x_a^{2j}-x_c^{2j})\bra{\zeta_a}h\ket{\zeta_c}\right|
 \nonumber\\
 &\le\frac{\op h}{2}\sum_{|a-c|\le\nu}
      (x_a^j-x_c^j)^2\left(\norm{\ket{\zeta_a}}^2+\norm{\ket{\zeta_c}}^2\right)
 \nonumber\\
 &\le \nu^2(2\nu+1)j^2\op h
        \sum_{a=0}^m (|x_a|+\nu)^{2j-2}\norm{\ket{\zeta_a}}^2
 = C_\nu j^2\op h\,\av{(|X|+\nu)^{2j-2}} .
 \label{eq:band}
\end{align}
The sum of the norms of the terms meeting these regions is $O(mB)$
by \eqref{eq:gap}, including one penalty per region. Thus Eqs.~\eqref{eq:energy}
and \eqref{eq:band} give $u_1^2\le CmB$. The same second moment
controls the ground space contribution at every higher order. For
$2\le j\le j_*$, Cauchy--Schwarz and the triangle inequality in the spectral
measure of $X$ yield
\begin{align}
 |\av{X^j}|^2
 &\le \av{X^2}\av{|X|^{2j-2}}\le u_1^2u_j^{2j-2},\nonumber\\
 u_j^{2j}
 &\le u_1^2u_j^{2j-2}+CmBj^2\av{(|X|+\nu)^{2j-2}}
 \le C'mBj^2(u_j+\nu)^{2j-2},\nonumber\\
 u_j-(j-1)\nu
 &\le u_j\left(1-\frac{\nu}{u_j+\nu}\right)^{j-1}
 =\frac{u_j^j}{(u_j+\nu)^{j-1}}\le Cj\sqrt{mB}.
 \label{eq:moments}
\end{align}
The last line uses Bernoulli's inequality. Absorbing $(j-1)\nu$ into
the bound and applying Markov's inequality at $j_*$, we obtain
\begin{align}
 \Pr_{\zeta}\{K>\av K+3Cj_*\sqrt{mB}\}
 \le\frac{\av{|K-\av K I|^{2j_*}}}{(3Cj_*\sqrt{mB})^{2j_*}}
 \le 3^{-2j_*}.
 \label{eq:tail}
\end{align}

We now use this concentration to cancel the action of
$S=\prod_i S_i$ on the input. On a joint eigenspace, only positions
with nontrivial eigenvalues contribute to the inverse phase of $S$. It can be computed without expanding a
product over all the regions. To see this, let $P_{i,a}$ be the
spectral projection of $S_i$ for $\exp(2\pi\ii a/L_{\rm c})$.
A query of the phase label has the form
\begin{align}
 \mathcal O=\sum_{i=1}^m\sum_{a=0}^{L_{\rm c}-1}
       \ket i\!\bra i\otimes P_{i,a}\otimes T^a,\qquad
 T\ket c=\ket{c+1\bmod L_{\rm c}}.
 \label{eq:query}
\end{align}
It acts on one physical region per summand. On each joint eigenspace
it is a query of an ordinary string of phase labels.

Let $a_*=3Cj_*\sqrt{mB}$ and
$s=\min\{m,\lceil mL_{\rm c}^2\delta^2+a_*\rceil\}$.
For each string $\mathbf a$ of phase labels take an arbitrary vector
$\ket{\psi_{\mathbf a}}$ in the range of $\bigotimes_iP_{i,a_i}$.
On this space $K$ counts the indices with $a_i\ne0$. Given only
the upper bound $s$ on this count, the exact algorithm described by
van Apeldoorn, Gribling and Nieuwboer~\cite{enumerate} finds all such
indices with certainty using $O(\sqrt{ms})$ binary queries. Each binary
query can be implemented by reading $a_i$ with Eq.~\eqref{eq:query},
testing whether it vanishes and erasing the label with the inverse query.

Let $\mathcal A$ perform the enumeration coherently and read the phase
labels at the reported indices, retaining all intermediate outcomes in
a work register. Bound the number of queries by the same maximum on all
inputs. For $\#\{i:a_i\ne0\}\le s$, every output of nonzero amplitude
records the same set of indices and labels, possibly in different orders.
A diagonal unitary $D_{\rm ph}$ multiplying each record by the inverse product
of the reported phases thus gives a common phase before uncomputation,
\begin{align}
 \widehat B\ket{\psi_{\mathbf a}}\ket0
 &=\mathcal A^\dagger D_{\rm ph}\mathcal A\ket{\psi_{\mathbf a}}\ket0
 =\exp\!\left(-\frac{2\pi\ii}{L_{\rm c}}\sum_{i:a_i\ne0}a_i\right)
       \mathcal A^\dagger\mathcal A\ket{\psi_{\mathbf a}}\ket0\nonumber\\
 &=\left(\prod_{i=1}^m S_i^\dagger\right)\ket{\psi_{\mathbf a}}\ket0
 =S^\dagger\ket{\psi_{\mathbf a}}\ket0 .
 \label{eq:coherent}
\end{align}
The forward and inverse computations together use $Q=O(\sqrt{ms}+s)
=O(\sqrt{ms})$ queries of $\mathcal O$ or $\mathcal O^\dagger$.
With the work register initially in $\ket0$, Eqs.~\eqref{eq:mean},
\eqref{eq:tail} and \eqref{eq:coherent} give
\begin{align}
 \norm{(\widehat B-S^\dagger)\ket\zeta}
 &=\norm{(\widehat B-S^\dagger)\mathbf1_{\{K>s\}}\ket\zeta}
 \le2\sqrt{\Pr_\zeta\{K>s\}}\le 2\cdot 3^{-j_*}.
 \label{eq:inverse}
\end{align}

The support also depends on how many clocks return to zero.
For a clock configuration $\mathbf c$ put
$r(\mathbf c)=\#\{i:c_i=L_{\rm c}-1\}$ and
$r_*=\min\{m,\lceil m/L_{\rm c}+a_*\rceil\}$.
Write $S=\sum_{\mathbf c}\ket{\mathbf c+\mathbf1}\!\bra{\mathbf c}
\otimes W_{\mathbf c}$, with addition modulo $L_{\rm c}$.
By Eq.~\eqref{eq:clock}, $W_{\mathbf c}$ is the product of $U_i$
at the clocks that advance without returning to zero, and
$U_i^{1-L_{\rm c}}$ at the others. For
$\ket\zeta=\ket+^{\otimes m}\ket{\zeta_0}$, we have
\begin{align*}
 \Pr_{S^\dagger\zeta}(\mathbf c)
 &=\norm{(\bra{\mathbf c}\otimes I)S^\dagger\ket\zeta}^2
 =L_{\rm c}^{-m}\norm{W_{\mathbf c}^\dagger\ket{\zeta_0}}^2
 =L_{\rm c}^{-m}=\Pr_\zeta(\mathbf c),\\
 \Pr_{S^\dagger\zeta}\{r>r_*\}
 &=\Pr_\zeta\{r>r_*\}\le 3^{-2j_*}.
\end{align*}
The last inequality applies Eq.~\eqref{eq:tail} to the sum of the
clock position projections, of mean $m/L_{\rm c}$. The phase labels
and the clock positions enter two separate estimates.

For $r(\mathbf c)\le r_*$ take $V_{\mathbf c}=W_{\mathbf c}$.
Otherwise let $V_{\mathbf c}$ swap all $m$ physical regions with
fresh registers in $\ket0$ untouched by $\widehat B$. On every
configuration advance the clocks by the same permutation. The resulting
operator $\widehat S$ is unitary and $\widehat U=\widehat S\widehat B$
satisfies
\begin{align}
 \widehat S&=\sum_{\mathbf c}\ket{\mathbf c+\mathbf1}\!\bra{\mathbf c}
                  \otimes V_{\mathbf c},\qquad
 \widehat S^\dagger(O\otimes I)\widehat S
 =\sum_{\mathbf c}\ket{\mathbf c}\!\bra{\mathbf c}\otimes
              V_{\mathbf c}^\dagger(O\otimes I)V_{\mathbf c},\nonumber\\
 \norm{(\widehat U-I)\ket\zeta}
 &\le\norm{\widehat S(\widehat B-S^\dagger)\ket\zeta}
      +\norm{(\widehat S-S)S^\dagger\ket\zeta}\nonumber\\
 &\le 2\cdot3^{-j_*}
     +2\sqrt{\Pr_{S^\dagger\zeta}\{r>r_*\}}
 \le4\cdot3^{-j_*}\le\lambda^{-32}.
 \label{eq:controlled}
\end{align}

We now follow a product observable $O=O_{\rm ext}\otimes\bigotimes_i O_i$
through this operation. The spectral projection in Eq.~\eqref{eq:inverse}
controls the vector error. For the support we instead expand every query
in $\widehat B$ by Eq.~\eqref{eq:query}, keeping all clock configurations.
Write $\widehat B=\sum_\beta B_\beta$, where $\beta$ lists the indices
and labels in one term. Between queries the circuit acts only on its
work registers. Each $B_\beta$ therefore acts on those registers and
on a set $J_\beta$ of at most $Q$ regions with their clocks and ancillas.
For a pair of terms put $\mathcal Q=J_\beta\cup J_{\beta'}$ and
$\mathcal X=\mathcal Q\cup\{i:c_i=L_{\rm c}-1\}$. Taking the matrix element in the initial
state $\ket{\mathrm{aux}}$ of all auxiliary registers gives
\begin{align}
 &\bra{\mathrm{aux}}\widehat U^\dagger(O\otimes I)\widehat U\ket{\mathrm{aux}}
 =\sum_{\mathbf c,\beta,\beta'}
   \bra{\mathrm{aux}} B_{\beta'}^\dagger
   \big[\ket{\mathbf c}\!\bra{\mathbf c}\otimes
          V_{\mathbf c}^\dagger(O\otimes I)V_{\mathbf c}\big]
       B_\beta \ket{\mathrm{aux}}\nonumber\\
 &\quad=O_{\rm ext}\otimes
 \sum_{\mathbf c,\beta,\beta'}
 \begin{cases}
 \displaystyle L_{\rm c}^{-(m-|\mathcal X|)}\,A_{\mathcal X}\otimes
       \bigotimes_{i\notin\mathcal X}
         \bra{\alpha_i}U_i^\dagger(O_i\otimes I)U_i\ket{\alpha_i},
                                      & r(\mathbf c)\le r_*,\\[4pt]
 \displaystyle L_{\rm c}^{-(m-|\mathcal Q|)}
      \left(\prod_{i=1}^m\bra0 O_i\ket0\right)
         A_{\mathcal Q}\otimes I_{\mathcal Q^c},           & r(\mathbf c)>r_* .
 \end{cases}
 \label{eq:paths}
\end{align}
Here $A_{\mathcal X}$ and $A_{\mathcal Q}$ are the remaining matrix elements on the indicated
regions, including the contraction over the common work registers,
for the given $\mathbf c,\beta,\beta'$. In the first case neither query
sequence touches $i\notin\mathcal X$, and the clock contributes
$|\langle c_i|+\rangle|^2=1/L_{\rm c}$ alongside the ordinary pullback
under $U_i$. In the second case the swap transfers every $O_i$ to
a fresh register. Its matrix element is then $\bra0 O_i\ket0$,
leaving only the two query sequences on $\mathcal Q$. In particular a region
where $O_i=I$ remains trivial outside the indicated exceptional set
in both cases.

Expanding a general observable in a product basis on its support
now gives the same bound on the number of exceptions in every term.
Using $\min(m,x)\le\sqrt{mx}$, we obtain
\begin{align}
 \#\{\text{exceptional regions}\}
 &\le |J_\beta|+|J_{\beta'}|+r_*\le 2Q+r_*\nonumber\\
 &\le \frac m{L_{\rm c}}+\min(m,a_*+1)
      +C\sqrt{m\big(mL_{\rm c}^2\delta^2+a_*+1\big)}\nonumber\\
 &\le C\left[\frac m{L_{\rm c}}+mL_{\rm c}\delta
                   +\sqrt{m(1+j_*\sqrt{mB})}\right]
 \le C'\left[m\sqrt\delta+m^{3/4}B^{1/4}\sqrt{\log\lambda}\right].
 \label{eq:exceptions}
\end{align}
This proves Eq.~\eqref{eq:joint}. The local unitaries can themselves
be joint recoveries on narrower strips, since only their action on the
initial state and the number of physical sites in each region entered
the estimate.

\begin{proof}[Proof of Lemma~\ref{lem:strip}]
We induct on the width $b$. Write $c(b)\lambda$ for the allowed weight
in $\Omega_y$ in each term of Eq.~\eqref{eq:stripbound}.
Below a fixed threshold the identity works on every row, with $c(b)=b$.
For larger $b$ the construction in Sec.~\ref{sec:stair} gives, for at
least half the rows, a placement obeying Eq.~\eqref{eq:chosen} with
both narrower strips in Eq.~\eqref{eq:children} available in each
rectangle. Fix such a row and placement. We will use three joint
recoveries, with the same target accuracy $\lambda^{-32}$ throughout.

We use Eq.~\eqref{eq:joint} on at most $2m$ regions at a time.
Each full column interval inside $\Omega_y$ contains at most
$B_0=4(\ell+4w)b^2$ sites. Uniformly over the allowed parameters,
$\log\ell=O(\sqrt{\log d})$ and $b\le(\log d)^5$, so
$B_0\lceil42\log\lambda\rceil<d$ for large $d$. Write
$\epsilon_m=(B_0/m)^{1/4}\sqrt{\log\lambda}$. For any collection with
individual errors at most $\delta$, the number of exceptions in one
term is at most $Cm(\sqrt\delta+\epsilon_m)$.

Consider $O_{Y_yE}$ in Eq.~\eqref{eq:stripbound}. In each rectangle
$k\notin\mathcal E$, the region corresponding to $W_i$ in
Eq.~\eqref{eq:patch} lies entirely above row $y$, and the target
$X_i$ covers the strip in the central columns since $a_k\ge b$.
Apply Eq.~\eqref{eq:joint} to the recoveries in Eq.~\eqref{eq:localrec}
on these rectangles with $\delta=b^{-1/240}$. By Eq.~\eqref{eq:paths}
the pullback in the central columns is confined to $[y+a_k,y+a_k+t)$
except on a set $\mathcal E_1$ of rectangles that can depend on the
term. Including $\mathcal E$ in this set, Eqs.~\eqref{eq:chosen}
and \eqref{eq:exceptions} give
$|\mathcal E_1|\le Cm(b^{-1/480}+\epsilon_m)$.
The uncovered columns at the two ends of $\inter$ contribute at
most $2(\ell+4w)b$ sites.

The next recovery must work for every such set $\mathcal E_1$ at
once. In every rectangle take the central region
$[x_k,x_k+\ell)\times[y-H_k,y+a_k)$, whose interior after removal of
a boundary layer of thickness $t$ has mutual information at most
$M^{-10}$ with the exterior by Eq.~\eqref{eq:steps}. Use
Eq.~\eqref{eq:localrec} with $W$ empty and apply the joint construction
on these central regions with $\delta=M^{-5}$. Outside the new
exceptional set $\mathcal E_2$, the pullback leaves only the boundary
layer. If also $k\notin\mathcal E_1$ the input observable already acts
trivially on the central region, so no upper edge appears there.

In detail, for a term $O''$ after this second pullback and
$k\notin\mathcal E_2$, the support in the columns $\inter'_k$ inside
$\Omega_y$ satisfies
\begin{align}
 \supp O''\cap\big(\inter'_k\times[y-b^2,y+b^2)\big)
 &\subseteq\inter'_k\times
 \begin{cases}
 [y+a_k-t,y+a_k+t),&k\notin\mathcal E_1,\\
 [y+a_k-t,y+a_k+t)\cup[y-H_k,y-H_k+t),&k\in\mathcal E_1 .
 \end{cases}
 \label{eq:edges}
\end{align}
The first interval includes the lower strip retained in the preceding
pullback. It fits inside the lower strip of Eq.~\eqref{eq:children},
and $[y-H_k,y-H_k+t)$ fits inside the upper one. The other $4w+2t$
columns, outside $\inter'_k$, contribute at most $C(4w+2t)pb$ sites.

We can therefore apply Eq.~\eqref{eq:joint} to the inductive unitaries
on all $2m$ narrower strips, with individual error $(\lambda')^{-30}$.
Let $\mathcal E_3$ consist of the parent rectangles with an exception
in this last pullback. For $\mathcal E_2\cup\mathcal E_3$ we count
entire column intervals within $\Omega_y$. In every other rectangle
the identity on an unused strip remains the identity by
Eq.~\eqref{eq:paths}. Thus only the first exceptional set can add
a second long edge to the count. Denoting by $n_{\rm act}$ the number
of narrower strips with nontrivial input outside
$\mathcal E_2\cup\mathcal E_3$, we obtain
\begin{align}
 n_{\rm act}
 &\le\sum_{k\notin\mathcal E_2\cup\mathcal E_3}
       (1+\mathbf1_{\{k\in\mathcal E_1\}})
 \le m+|\mathcal E_1|\le m\big[1+C(b^{-1/480}+\epsilon_m)\big],\nonumber\\
 |\mathcal E_2\cup\mathcal E_3|
 &\le Cm\big[M^{-5/2}+(\lambda')^{-15}+\epsilon_m\big].
 \label{eq:active}
\end{align}
All three operations are fixed before any of these sets is counted.
Figure~\ref{fig:strip-support} shows why the doubling of the total length
in Fig.~2 of the main text can be avoided. The two strips are reserved in
every rectangle, but the count in Eq.~\eqref{eq:active} depends on which
strips an individual term actually reaches.

\begin{figure}[!htbp]
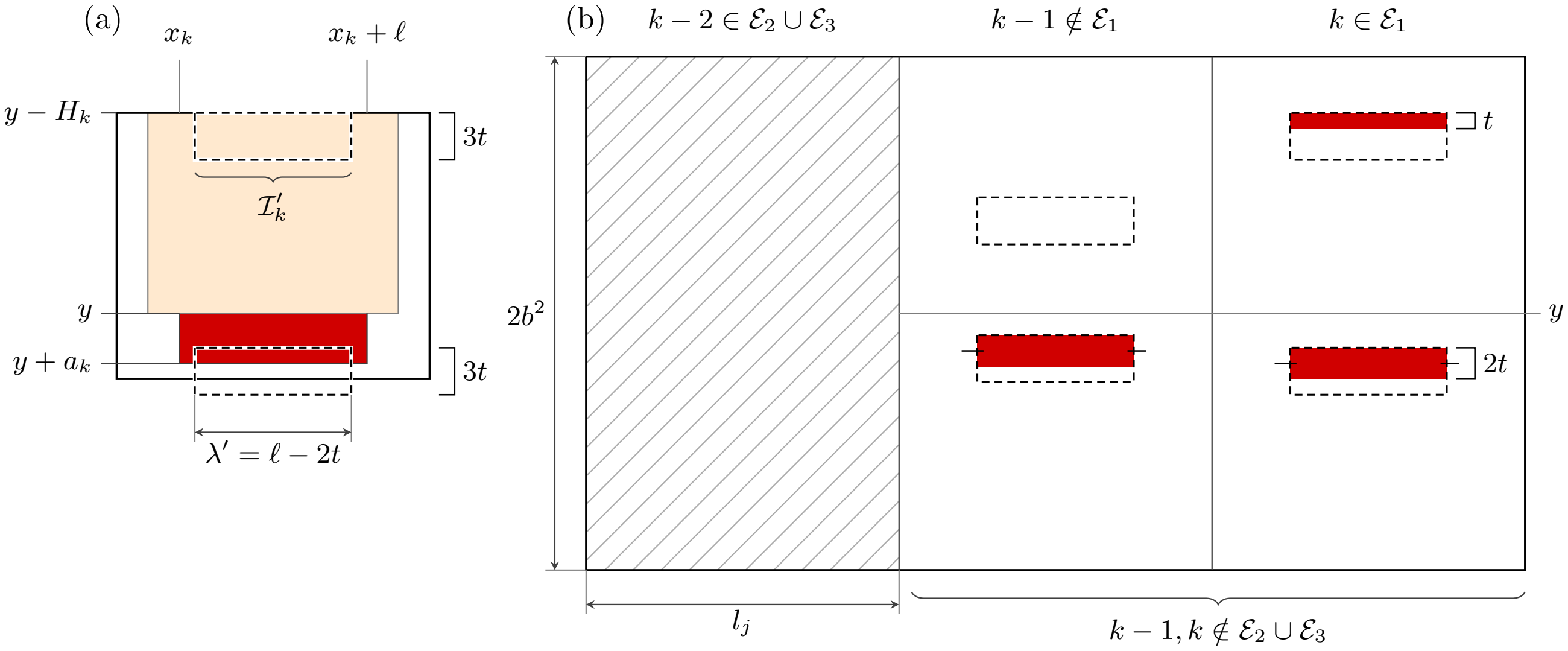

\centering
\SMDrawingStrips
\caption{\textbf{Support of a single operator term on the two narrower strips.}
(a) The target is red and the region above it is pale orange.
The dashed boxes reserve $3t$ rows along each edge over the interval $\inter'_k$ of length $\ell-2t$.
(b) In the central $\ell-2t$ columns of each unhatched rectangle, the red bands show where a single term may act before the last pullback [Eq.~\eqref{eq:edges}].
For $k-1\notin\mathcal E_1$, the lower band of thickness $2t$ suffices.
For $k\in\mathcal E_1$, the support may also meet the upper band of thickness $t$.
The hatched interval for $k-2\in\mathcal E_2\cup\mathcal E_3$ is counted once over all $2b^2$ rows of $\Omega_y$.
The vertical scale is compressed.}
\label{fig:strip-support}
\end{figure}

Let $U_1,U_2,U_3$ be the joint unitaries in the order of the pullbacks.
With independent ancillas the state undergoes $U_3$ first, so
$U=U_1U_2U_3$. Each ancilla is untouched by the other two unitaries,
so its initial matrix element can be taken immediately after the
corresponding pullback. For the same initial vector $\ket\zeta$ in all three
estimates, unitarity gives
\begin{align}
 \norm{(U-I)\ket\zeta}
 &=\norm{\big[U_1U_2(U_3-I)+U_1(U_2-I)+(U_1-I)\big]\ket\zeta}
 \le\sum_{\alpha=1}^3\norm{(U_\alpha-I)\ket\zeta}
 \le3\lambda^{-32}\le\lambda^{-30}.
 \label{eq:totalerror}
\end{align}
Thus the error is bounded before the expansion of the observable.
For each term $O'$ of that expansion, the number of sites in the
operating region follows from Eq.~\eqref{eq:active}, $m\lambda'\le\lambda$ and
$m(\ell+4w)\le\lambda$,
\begin{align}
 \frac{|\supp O'\cap\Omega_y|}{\lambda}
 &\le\frac{n_{\rm act}\lambda' c(3t)+2(\ell+4w)b
      +Cm(4w+2t)pb+B_0|\mathcal E_2\cup\mathcal E_3|}{\lambda}
 \nonumber\\
 &\le\big[1+C(b^{-1/480}+\epsilon_m)\big]c(3t)
   +C\left(\frac{b\ell}{\lambda}+\frac{(4w+2t)pb}{\ell}
              +b^2\big[M^{-5/2}+(\lambda')^{-15}+\epsilon_m\big]\right).
 \label{eq:cost}
\end{align}
Since $m\ge\lambda/[2(\ell+4w)]$,
$\epsilon_m\le Cb^{1/2}\ell^{1/2}\lambda^{-1/4}\sqrt{\log\lambda}$.
Here $\log\lambda\ge b^{1/5}$ whereas $\log\ell=O(b^{1/10})$,
so $\epsilon_m$, $b\ell/\lambda$ and $1/\ell$ decay faster than
any fixed inverse power of $b$. The end columns contribute
$O(pb^{-4}+tpb/\ell)$ since $w\le\ell/b^5$. We may therefore choose
\begin{align}
 c(b)+1=\big(1+Cb^{-1/480}\big)\big[c(3\lceil b^{1/3}\rceil)+1\big].
 \label{eq:recursion}
\end{align}
Let $b_0=b$, $b_{j+1}=3\lceil b_j^{1/3}\rceil$, stopping at the first
$b_s$ below the fixed threshold $b_*>1$. Since $b_{j+1}\le\sqrt{b_j}$
at each preceding scale, $b_{s-1-i}\ge b_*^{2^i}$. The excess length
from the second long edges is summable,
\begin{align*}
 c(b)+1
 &=\big[c(b_s)+1\big]\prod_{j=0}^{s-1}\big(1+Cb_j^{-1/480}\big)
 \le (b_*+1)\exp\!\left(C\sum_{j=0}^{s-1} b_j^{-1/480}\right)
 \le (b_*+1)\exp\!\left(C\sum_{i=0}^{\infty}b_*^{-2^i/480}\right).
\end{align*}
Thus Eq.~\eqref{eq:cost} gives a weight at most $C\lambda$, uniformly
in the initial width. Together with Eq.~\eqref{eq:totalerror} this
proves Eq.~\eqref{eq:stripbound}.
\end{proof}

In Sec.~\ref{sec:storage} a fixed segment of a grid line will lie between two strips
chosen independently on its two sides. Using both strips there costs
$O(\lambda)$ sites per term. Each segment requires this pair only once, since
Eq.~\eqref{eq:recursion} already accounts for the extra length at
all smaller scales.
We will add the weight at the segment ends and grid
intersections to this count, and sum the vector errors on the same
encoded purification. When the weight of every term is below $d$
and the total vector error is at most $\eta$, these are precisely the
two conditions in \eqref{eq:pullback}. Lemma~\ref{lem:recovery} then gives a single decoder on the
complement of the square with diamond norm error at most $2\eta$.

\section{Correctable squares and the storage bound}
\label{sec:storage}

The strips in Lemma~\ref{lem:strip} can be chosen on either side of a grid
line. We use this freedom to correct the erasure of a prescribed
square. After partitioning the square into tiles, we move the
support of an observable from the tile boundaries to pairs of
such strips. The weight of each term is then bounded by a constant
times the total length of the grid. This gives correctable squares
of side proportional to the code distance. To bound the number of
encoded qubits, we will also need to control correlations between
regions that meet at a corner.

\begin{theorem}\label{thm:storage}
For a Hamiltonian satisfying \eqref{eq:gap} on the open or periodic square
lattice of $n=L^2$ sites, suppose the ground space has dimension
$D\ge2$. Let $k=\log_2 D$ and let $d$ be the distance in \eqref{eq:distance}. Then
\begin{align}
 k d^2\le C n ,
 \label{eq:storage}
\end{align}
where $C$ depends only on $q,\rho,J$ and $\Delta$.
\end{theorem}

We work on the torus of side $N$ introduced in Sec.~\ref{sec:strips}, with $N=L$
or $N=10L$ for periodic or open boundary conditions, respectively.
In the latter case the decoder can prepare the added sites in their
fixed product state. As in Sec.~\ref{sec:erasure} we take $d$ sufficiently large
and use $N\ge\sqrt d$. Entropies are in nats.

\subsection{Erasure of a square}
\label{sec:squares}

\begin{lemma}\label{lem:square}
There are constants $c,C>0$ such that $N>cd$ and, for every square
$Q$ of side $r\le cd$, there is a decoding channel on $\bar Q$ with
\begin{align}
 \norm{\D_Q\circ\N_Q-\id_{\LogS}}_\diamond\le C r^{-30}.
 \label{eq:square}
\end{align}
\end{lemma}

\begin{proof}
We first prove correctability with diamond norm error at most $1/4$
for all squares of side $r\le\min\{\lfloor N/100\rfloor,\lfloor\alpha d\rfloor\}$.
We will choose $\alpha\le1$ from the weight bound below. The case
$r^2<d$ follows from \eqref{eq:distance}--\eqref{eq:schmidt}. For $r\ge\sqrt d$ suppose the
claim holds for all smaller squares. Fix $\sigma$ and the corresponding
purification $\ket g=\ket{g_\sigma}$ of Sec.~\ref{sec:erasure}.

Put $K=10^4$, $a=\lceil r/K\rceil$ and $m=3a$. Divide each coordinate
interval of $Q$ into $K$ intervals of length $a$ or $a-1$. Center
a square of side $20m$ on each tile and each grid segment, rounding
to the nearest lattice position. Since
$20m=60\lceil r/K\rceil<r$ for large $d$, these squares are
correctable by induction. Here $m\le d$ and $20m<N-2$,
as required in Sec.~\ref{sec:boundary}.

Let $v=\lceil C_{\rm rec}\log^2m\rceil$ as in \eqref{eq:rect}. Let $T$ be a rectangle in
the central $2m\times2m$ square of any one of these regions and
let $X$ be a rectangle with $X^{+v}\subseteq T$. Write $C=T\setminus X$ and
$R=\bar T F$. The state on $XCR$ is pure. Taking $W$ empty in \eqref{eq:localrec}
and using \eqref{eq:rect}, we find a unitary $U_T$ on $T$ and a fresh ancilla
$A_T$ such that
\begin{align}
 \norm{(U_T-I)\ket g\ket0_{A_T}}^2
 &\le I_g(X:R\mid C)=I_g(X:R)
 \le I_g(X:\overline{X^{+v}}F)\le m^{-100},\nonumber\\
 {}_{A_T}\!\bra0 U_T^\dagger(O_{XCR}\otimes I_{A_T})U_T\ket0_{A_T}
 &= I_X\otimes(\R_{C\to XC}^\dagger\otimes\id_R)(O_{XCR}).
 \label{eq:square-edge}
\end{align}
With $T$ a tile and $X$ obtained by removing $v$ rows or columns
along each side, the second line confines the observable to the
margins of the grid, including the outer edges. This holds for
observables coupling different tiles, since $R$ includes all the
other tiles.

The total length of the grid is $O_K(r)$. Counting all sites
within distance $v$ of the grid would therefore give a weight
bound of order $rv$. To remove the factor $v$, consider a horizontal
segment $e$ on the cut between rows $z-1$ and $z$, with column
interval $\inter_e$. Away from the ends, the margin along $e$ lies in the
rows $[z-v,z+v)$. Set $b=10v$ and remove $100b^2$ columns at
either end of $\inter_e$ to obtain $\inter_0$, reserving these
columns for the intersections. Removing another $b$ columns at
either end gives $\inter'$ of length
$\lambda_e=|e|-200b^2-2b$. Since $|e|\ge a-1$ and $v=O(\log^2 a)$,
we have $a/2\le\lambda_e\le a\le\min\{d,N\}$ and $b\le(\log\lambda_e)^5$.

Lemma~\ref{lem:strip} supplies an admissible row in each interval of $b^2$
rows for the strip of width $b$ over $\inter'$. Choose
$y_-\in[z-8b^2,z-7b^2)$ and $y_+\in[z+7b^2,z+8b^2)$.
The two strips form the long sides of a rectangle $T_e$ whose
interior $X_e$ contains the part of the original margin over $\inter'$.
In the coordinates of \eqref{eq:strips},
\begin{align}
 T_e&=\inter_0\times[y_-,y_++b),&
 X_e&=\inter'\times[y_-+b,y_+),\nonumber\\
 T_e\setminus X_e
 &=\big[(\inter_0\setminus\inter')\times[y_-,y_++b)\big]
       \cup Y_{e,-}\cup Y_{e,+},&
 Y_{e,\pm}&=\inter'\times[y_\pm,y_\pm+b).
 \label{eq:edge-transfer}
\end{align}
Indeed, $X_e^{+v}\subseteq T_e$, and $T_e$ lies in the central
square of side $2m$ about $e$ since $b^2=o(a)$. Thus
Eq.~\eqref{eq:square-edge} moves the support in $X_e$ to the two
chosen strips and the short sides of $T_e$. Interchanging rows and
columns gives the vertical construction.

Let $\mathcal E$ denote the grid segments, counting each shared edge
once. Collect in $E_0$ the short sides in Eq.~\eqref{eq:edge-transfer}
and the untouched end regions $(\inter_e\setminus\inter_0)\times
[z-v,z+v)$, with coordinates interchanged for vertical segments.
For a horizontal segment, the two regions
$\Omega_{e,\pm}=\inter'\times[y_\pm-b^2,y_\pm+b^2)$ are disjoint.
The part of each outside $T_e$ misses the original margins.
Both regions and $T_e$ lie within $10b^2$ of the cut, whereas
parallel lines are at least $a-1$ apart. Each horizontal rectangle
and its strips stop $100b^2$ columns
short of a vertical cut, and likewise for the vertical rectangles.
Hence all $\Omega_{e,\pm}$ are mutually disjoint and avoid $E_0$.

For fixed $\sigma$ choose all the operations independently of $O_Q$.
Let $U_1,U_2,U_3$ be the products of the unitaries for the tiles,
the rectangles $T_e$ and the strips, respectively, with independent
ancillas $A_1,A_2,A_3$. As in \eqref{eq:totalerror}, the physical operations act in
reverse order to the pullbacks, so $U_\sigma=U_1U_2U_3$.
Write $A=A_1A_2A_3$ and suppress identity factors. The first two
pullbacks remove the tile interiors and then the
interiors of the $T_e$. Expanding the resulting operator in a
product basis on its support gives
\begin{align}
 O^{(2)}
 &={}_{A_2}\!\bra0 U_2^\dagger
   \big[{}_{A_1}\!\bra0 U_1^\dagger O_Q U_1\ket0_{A_1}\big]U_2\ket0_{A_2},\qquad
 \supp O^{(2)}\cap\Omega_{e,\pm}\subseteq Y_{e,\pm},\nonumber\\
 O^{(2)}
 &=\sum_\beta O_{E_0}^{(\beta)}
     \otimes\bigotimes_{e\in\mathcal E}
        \big(O_{Y_{e,-}}^{(\beta)}\otimes O_{Y_{e,+}}^{(\beta)}\big),\qquad
 \supp O^{(2)}\subseteq E_0\cup\bigcup_{e\in\mathcal E}
 (Y_{e,-}\cup Y_{e,+}),\nonumber\\
 {}_A\!\bra0 U_\sigma^\dagger O_Q U_\sigma\ket0_A
 &={}_{A_3}\!\bra0 U_3^\dagger O^{(2)} U_3\ket0_{A_3}
 =\sum_j O_{\rm out}^{(j)},\qquad
 \supp O_{\rm out}^{(j)}\subseteq E_0\cup
    \bigcup_{e\in\mathcal E}\big(Z_{e,-}^{(j)}\cup Z_{e,+}^{(j)}\big).
 \label{eq:grid-pullback}
\end{align}
For the last line we used \eqref{eq:stripbound} with $E$ empty on each
strip factor. The factor on $E_0$ is unchanged,
and the identity on the rest of the exterior is preserved. Each
$Z_{e,\pm}^{(j)}\subseteq\Omega_{e,\pm}$ contains at most
$C_{\rm strip}\lambda_e$ sites, possibly outside $Q$. The weight
in \eqref{eq:stripbound} already includes the extra edges at smaller scales by
\eqref{eq:recursion}. Only the ends and short sides remain to be counted. Using
$b=10v$ and $y_+-y_-\le16b^2$ on each segment gives
\begin{align}
 |\supp O_{\rm out}^{(j)}|
 &\le |E_0|+\sum_{e\in\mathcal E}
             \big(|Z_{e,-}^{(j)}|+|Z_{e,+}^{(j)}|\big)
 \le |E_0|+2C_{\rm strip}\sum_{e\in\mathcal E}\lambda_e\nonumber\\
 &\le\sum_{e\in\mathcal E}
       \big[2(100b^2)(2v)+2b(16b^2+b)+2C_{\rm strip}\lambda_e\big]
 \le 74|\mathcal E|b^3+2C_{\rm strip}\sum_{e\in\mathcal E}\lambda_e\nonumber\\
 &\le 2K(K+1)\big(74b^3+2C_{\rm strip}a\big)\le C_K r .
 \label{eq:weight-grid}
\end{align}
Here $|\mathcal E|\le2K(K+1)$ and $b^3=o(a)$. The sets $Z_{e,\pm}^{(j)}$ in
Eq.~\eqref{eq:grid-pullback} can vary with $j$. The disturbance
of $\ket\zeta=\ket g\ket0_A$ is estimated for the
entire unitary. Applying the telescoping inequality in \eqref{eq:totalerror} to
the three products and to their factors, all on the same input, gives
\begin{align}
 \norm{(U_\sigma-I)\ket\zeta}
 &\le\sum_{i=1}^3\norm{(U_i-I)\ket\zeta}
 \le K^2m^{-50}+\sum_{e\in\mathcal E}\big[m^{-50}+2\lambda_e^{-30}\big]
 \le C'_K r^{-30}.
 \label{eq:error-grid}
\end{align}
Choose $0<\alpha<\min\{1,1/(2C_K)\}$. Equation~\eqref{eq:weight-grid}
puts every pullback in $\W_{\le d-1}$ for $r\le\alpha d$.
Together with Eq.~\eqref{eq:error-grid} this gives \eqref{eq:pullback} for every
$\sigma$. By \eqref{eq:decoder} a single decoder on $\bar Q$ has diamond norm error
at most $2C'_K r^{-30}\le1/4$ for $r\ge\sqrt d$ and sufficiently
large $d$. This completes the induction.

If $N\le\alpha d$, the same construction applies to the full torus
with $r=N$. Indeed, $60\lceil N/K\rceil\le\lfloor N/100\rfloor$,
so the outer squares are correctable by the preceding induction.
Counting the periodic cuts once gives $2K^2$ segments with the same
bounds on their lengths and separations. Equations~\eqref{eq:weight-grid}
and~\eqref{eq:error-grid} would give a decoder even after erasure of
the entire torus. Its output would be a fixed state $\tau$, so for two
orthogonal logical pure states $\rho_0,\rho_1$ we would have
\begin{align*}
 2=\norm{\rho_0-\rho_1}_1
 \le\norm{\rho_0-\tau}_1+\norm{\rho_1-\tau}_1
 \le 2\norm{\D_Q\circ\N_Q-\id_{\LogS}}_\diamond\le\tfrac12 .
\end{align*}
Thus $N>\alpha d$. Taking $c=\alpha/200$ puts every $r\le cd$
within the range of the induction and proves Eq.~\eqref{eq:square}.
\end{proof}

\Needspace{12\baselineskip}
\subsection{Correlations between cells of the same color}
\label{sec:corners}

\begin{proof}[Proof of Theorem~\ref{thm:storage}]
The decoder in Lemma~\ref{lem:square} may act on the entire complement of
a square. To pass from a single square to a union of cells, we
estimate how much information each cell adds about the reference
given the preceding cells. We adapt the checkerboard construction of
Bravyi, Poulin and Terhal~\cite{BPT} by retaining all four corners of each cell.

Take the encoded purification of the maximally mixed logical state,
$\ket g=D^{-1/2}\sum_{i=1}^D V\ket i\otimes\ket i_F$.
Let $c_0$ denote the constant $c$ in Lemma~\ref{lem:square} and set
$\ell=\lfloor c_0d/1000\rfloor$.
Divide each periodic direction into
$2\lfloor N/(2\ell)\rfloor$ intervals with lengths differing by at
most one. Each length lies between $\ell$ and $2\ell$. Since the
number of intervals is even, the rectangular cells can be colored
alternately black and white across both periodic cuts.
Let $B$ and $W$ be the unions of the black and white cells,
respectively. The purity of $g_{BWF}$ gives
\begin{align}
 I_g(B:F)+I_g(W:F)
 &=S_g(B)+S_g(W)+2S_g(F)-S_g(BF)-S_g(WF)\nonumber\\
 &=S_g(B)+S_g(W)+2S_g(F)-S_g(W)-S_g(B)
 =2\log D .
 \label{eq:colors}
\end{align}

For a cell $Q$ denote by $Y_Q$ the union of $F$, all the other
cells of its color and all sites outside $Q^{+6\ell}$. Order the
black cells $Q_i$ arbitrarily and put
$B_{<i}=\bigcup_{j<i}Q_j$. By the chain rule and monotonicity
under partial trace,
\begin{align}
 I_g(B:F)
 &=\sum_i I_g(Q_i:F\mid B_{<i})
 =\sum_i\big[I_g(Q_i:FB_{<i})-I_g(Q_i:B_{<i})\big]
 \le\sum_i I_g(Q_i:Y_{Q_i}).
 \label{eq:black}
\end{align}
The same bound holds for $W$. With $O(N^2/\ell^2)$ cells, it suffices
to prove $I_g(Q:Y_Q)=O(1)$ uniformly in $Q$.

Fix a cell $Q$ and write $Y=Y_Q$. Set $m=10\ell$ and center a
square of side $20m\le c_0d$ on $Q$, rounding to the nearest lattice
position. By Eq.~\eqref{eq:square} its recovery error is at most
$C(20m)^{-30}\le1/4$ for large $d$. The rectangle $Q$ lies in its
central square of side $2m$, so \eqref{eq:rect} applies with
$v=\lceil C_{\rm rec}\log^2m\rceil$. Since $v<\ell$, the only
physical sites of $Y$ within distance $v$ of $Q$ are in the four
diagonally adjacent cells. They form a set $T_v=Y\cap Q^{+v}$
of at most $4v^2$ sites. The chain rule and \eqref{eq:rect} give
\begin{align}
 I_g(Q:Y)
 &=I_g(Q:Y\setminus T_v)+I_g(Q:T_v\mid Y\setminus T_v)\nonumber\\
 &\le I_g(Q:\overline{Q^{+v}}F)+2S_g(T_v)
 \le m^{-100}+8v^2\log q=O\big((\log d)^4\big).
 \label{eq:direct}
\end{align}
Counting sites in $T_v$ would thus give only $kd^2=O(n(\log d)^4)$.
To remove the extra factor, we keep $Y$ intact and cut the corners
off $Q$ itself [Fig.~\ref{fig:cell-corner}]. We then bound the information gained as successive
layers are restored to $Q$.

\begin{figure}[!htbp]
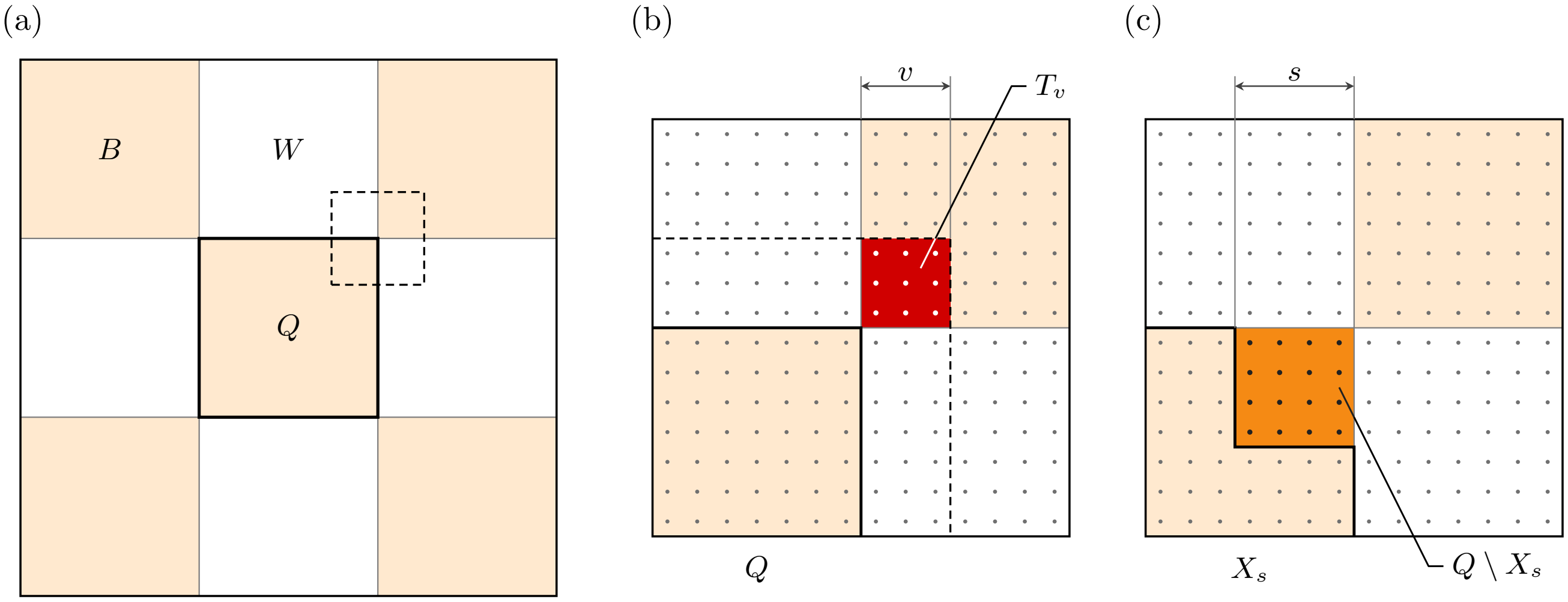

\centering
\SMDrawingCorner
\caption{\textbf{Two ways of treating a corner of the checkerboard.}
(a) The dashed window selects a corner of $Q$. We shade the black cells of $B$ in pale orange and leave the white cells of $W$ unshaded.
(b) The diagonal neighbor of $Q$ contributes the red $v\times v$ square to $T_v=Y\cap Q^{+v}$ in Eq.~\eqref{eq:direct}.
(c) We leave the neighbor intact and cut an $s\times s$ square (orange) from each corner of $Q$.
The heavy line traces the boundary of the remaining region $X_s$. Dots denote lattice sites.}
\label{fig:cell-corner}
\end{figure}

Let $\mathcal V_Q$ be the four corner sites of $Q$ and write
$r_x=\dist(x,\mathcal V_Q)$ on the torus. Two cells of the same color
are either diagonal neighbors or separated by a full interval along at
least one axis. For a diagonal neighbor, the coordinate distances from
$x\in Q$ are bounded below by the distances to the two sides at the
corresponding corner. In the periodic maximum norm this gives
\begin{align}
 \dist(x,y)\ge\min\{\ell,r_x\}
 \qquad (x\in Q,\ y\in Y\setminus F).
 \label{eq:corner-distance}
\end{align}

At a distance $s$ from the corners, a uniform buffer of width
proportional to $s$ would give an estimate of order $m^2\ee^{-cs}$
for the spatial sum in \eqref{eq:margins}. For fixed $s$ this estimate grows with
the cell. Equation~\eqref{eq:corner-distance} allows a wider buffer
farther along each side. As in Ref.~\cite{Storage2026}, we let the width grow
as the square root of the distance to the nearest corner. We truncate this growth at a scale
where we can apply \eqref{eq:tiles} to the cell with its corners removed.

Fix a sufficiently large integer $s_*$ and let $s_0$ be the first
member of $s_*,2s_*,4s_*,\ldots$ at least $(\log d)^4$.
Then $v\ll s_0<2(\log d)^4\ll\ell$ for large $d$, while
$\sqrt{s_*s_0}\gg\log m$ even at the smallest scale.
For $s=s_0,s_0/2,\ldots,s_*$ put
\begin{align}
 X_s=\{x\in Q:r_x\ge s\},\qquad
 w_s(x)=
 \begin{cases}
  s & r_x<s,\\
  \sqrt{s r_x} & s\le r_x<s_0,\\
  \sqrt{s s_0} & r_x\ge s_0 .
 \end{cases}
 \label{eq:width}
\end{align}
With $h=1/100$, take the union of the closed balls of radius
$h w_s$ about the sites on either side and write
\begin{align}
 A_s=\bigcup_{x\in X_s}\{x\}^{+h w_s(x)},\qquad
 C_s=F\cup\bigcup_{y\in Y\setminus F}\{y\}^{+h w_s(y)},\qquad
 J_s=I_g(A_s:C_s).
 \label{eq:corner-cores}
\end{align}
The slope of the width as a function of $r_x$ is at most $1/2$.
In particular, for $x\in X_s$, $y\in Y\setminus F$ and
$r=\dist(x,y)$, Eqs.~\eqref{eq:corner-distance} and~\eqref{eq:width}
give $w_s(x)\le r$ and $w_s(y)\le w_s(x)+r/2\le3r/2$.
Thus $A_s$ and $C_s$ are disjoint.

As $s$ decreases, $X_s$ gains sites at the corners while the
surrounding balls shrink. Only the newly covered sites can increase
the mutual information. We will show that $J_{s_0}\le1/4$ and that
\begin{align}
 J_s\le J_{2s}+Cs^2\ee^{-cs}
 \qquad (s_*\le s<s_0,\ J_{2s}\le1).
 \label{eq:corner-increment}
\end{align}

To compare successive scales we use the exchange of two copies in
Sec.~\ref{sec:boundary}. The auxiliary ground state $\omega$ in \eqref{eq:pinned} obeys
$\dt(\omega,g)\le\epsilon_m\le C\ee^{-cm}$. We first transfer the exchange
estimate to $g$. At scale $s$ take disjoint regions $\widehat A\supseteq A_s$
and $\widehat C\supseteq C_s$ in the roles of $X,Y$ in \eqref{eq:margins}--\eqref{eq:swapbound},
with $X_0=A_s$, $Y_0=C_s$ and filter parameter $s$. Since
$Q^{+6\ell}$ lies well inside the square $\pp$ of side $16m$,
the distant sites included in $Y$ ensure that $C_s$ contains the
exterior and the inner rim of width $\rho$ of $\pp$.

Suppose the spatial sum in \eqref{eq:margins} is at most $C\ee^{-\nu s}$.
Write $f(\epsilon,X)$ for Winter's bound~\cite{Winter} recalled
after \eqref{eq:cell}. Comparing $S(\widehat A)$ and
$S(\widehat A\mid\widehat C)$ in the two states bounds the change
in $I(\widehat A:\widehat C)$ by $2f(\epsilon_m,\widehat A)$.
By the triangle inequality, contractivity under partial trace and \eqref{eq:swapbound},
\begin{align}
 &\dt\big(g_{A_sC_s},g_{A_s}\otimes g_{C_s}\big)
 =\tfrac12\norm{g_{A_sC_s}-g_{A_s}\otimes g_{C_s}}_1\nonumber\\
 &\quad\le \dt(g_{A_sC_s},\omega_{A_sC_s})
   +\dt(\omega_{A_sC_s},\omega_{A_s}\otimes\omega_{C_s})
   +\dt(\omega_{A_s}\otimes\omega_{C_s},g_{A_s}\otimes g_{C_s})\nonumber\\
 &\quad\le \epsilon_m+C\exp\!\big[2I_\omega(\widehat A:\widehat C)-cs\big]
     +\dt(\omega_{A_s},g_{A_s})+\dt(\omega_{C_s},g_{C_s})\nonumber\\
 &\quad\le 3\epsilon_m+C\exp\!\big[2I_\omega(\widehat A:\widehat C)-cs\big]
 \le 3\epsilon_m+C\exp\!\big[2I_g(\widehat A:\widehat C)
              +4f(\epsilon_m,\widehat A)-cs\big]\nonumber\\
 &\quad\le C'\exp\!\big[2I_g(\widehat A:\widehat C)-c's\big].
 \label{eq:corner-swap}
\end{align}
Indeed, $|\widehat A|\le|\pp|=(16m)^2$ implies
$f(\epsilon_m,\widehat A)=o(1)$ uniformly in $s$, and $s\le s_0\ll m$.
The estimate is independent of the dimension of $\widehat C$.

At the initial scale $w_{s_0}=s_0$ everywhere. The set $X_{s_0}$
is the union of two rectangles, one spanning the height of $Q$ and
the other its width. In planar coordinates about $Q$, cover
$X_{s_0}^{+\lfloor s_0/5\rfloor}$ by all the squares of a grid of
spacing $v$ that meet it. Denote their union by $\widehat A$ and
put $\widehat C=\overline{\widehat A^{+2v}}F$. Enlarging each
rectangle in the maximum norm and rounding
outwards to the grid gives the same cover as enlarging their union.
Extending the cuts across the bounding
rectangle gives five occupied tiles in a $3\times3$ grid, with
no isolated diagonal contacts. All cuts, including the outer edges,
lie on the grid. The spacing is at least
$\min\{s_0-2v,\ell-2s_0\}>20v$, and $\widehat A$ lies in the
central square of side $2m$. Thus \eqref{eq:tiles} gives
$I_\omega(\widehat A:\widehat C)\le5C[m^{-100}+(1+\log v)^{K_1}]=o(s_0)$.

For the spatial estimate let $\Gamma$ consist, as in \eqref{eq:margins}, of
the intervening sites and the supports of the interactions in $\pp$
crossing the boundary of $\widehat A$. On the $A_{s_0}$ side the
enlargement leaves a margin of at least $\lfloor s_0/5\rfloor-hs_0$.
On the other side $Y\setminus F$ is at distance at least $s_0$
from $X_{s_0}$, of which the enlargement, rounding and exterior
layer use at most $s_0/5+3v$. Allowing for the interaction range,
\begin{align}
 \dist\big((A_{s_0}\cup C_{s_0})\cap\pp,\Gamma\big)
 &\ge\min\big\{\lfloor s_0/5\rfloor-hs_0,\ s_0-s_0/5-3v-hs_0\big\}
       -\rho\ge s_0/10,\nonumber\\
 \sum_{z\in(A_{s_0}\cup C_{s_0})\cap\pp}\ee^{-\mu\dist(z,\Gamma)}
 &\le (16m)^2\ee^{-\mu s_0/10}\le C\ee^{-\nu s_0}.
 \label{eq:corner-start}
\end{align}
The $I_\omega$ bound in Eq.~\eqref{eq:corner-swap} now gives
$\dt(g_{A_{s_0}C_{s_0}},g_{A_{s_0}}\otimes g_{C_{s_0}})\le C\ee^{-cs_0}$.
Since the two states agree on $A_{s_0}$, continuity of the
conditional entropy gives
\begin{align*}
 J_{s_0}
 &= S_g(A_{s_0})-S_g(A_{s_0}\mid C_{s_0})
 \le f(C\ee^{-cs_0},A_{s_0})\le C'm^2\ee^{-c's_0}\le\tfrac14
\end{align*}
for sufficiently large $d$, since $\log m=o(s_0)$.

Let $s<s_0$ and suppose $J_{2s}\le1$. Since
$w_{2s}(x)\ge\sqrt2\,w_s(x)$, we can enlarge the balls in
Eq.~\eqref{eq:corner-cores} by increasing $h$ to $6h/5$ while keeping
their radii below those at the preceding scale. This gives
$\widehat C$ on the $Y$ side, including $F$. On the $X_s$ side cover
the enlarged balls in the same planar coordinates by all grid squares
of side $a_s=\lfloor hs/40\rfloor$ meeting them and denote their union
by $\widehat A$. Take $s_*$ large enough that $a_s\ge hs/80$.
For centers $x\in X_s$, $y\in Y\setminus F$ at distance $r$, the
radii and the grid rounding use at most $(6h/5)(r+3r/2)+a_s\le r/2$.
Hence $\dist(\widehat A,\widehat C\setminus F)\ge s/2$.

\Needspace{11\baselineskip}
For $z\in(A_s\cup C_s)\cap\pp$ choose a center $x$ with
$\dist(z,x)\le h w_s(x)$. The enlarged ball leaves a margin of at
least $h w_s(x)/5$ around $z$. Since $w_s$ is $1/2$-Lipschitz,
$w_s(z)\le(1+h/2)w_s(x)$. We group the sites with $r_z<s_0$ by
their distance from the four corners. The shell
$2^js\le r_z<2^{j+1}s$ contains at most $C(2^js)^2$ sites of width
at least $2^{j/2}s$, with $r_z<s$ included in the first shell.
Beyond the cutoff the width is $\sqrt{ss_0}$ and we count all
of $\pp$. With $\Gamma$ defined for the present enlarged regions,
\begin{align}
 \dist(z,\Gamma)
 &\ge \tfrac h5 w_s(x)-\rho\ge\frac{h}{5(1+h/2)}w_s(z)-\rho,\nonumber\\
 \sum_{z\in(A_s\cup C_s)\cap\pp}\ee^{-\mu\dist(z,\Gamma)}
 &\le C\sum_{\substack{z\in\pp\\r_z<s_0}}\ee^{-c w_s(z)}
       +C\sum_{\substack{z\in\pp\\r_z\ge s_0}}\ee^{-c\sqrt{ss_0}}\nonumber\\
 &\le C\sum_{j\ge0:\,2^js<s_0}(2^js)^2\ee^{-c\,2^{j/2}s}
       +C(16m)^2\ee^{-c\sqrt{ss_0}}\nonumber\\
 &\le Cs^2\ee^{-cs/2}\sum_{j\ge0}4^j\ee^{-c\,2^{j/2}s/2}
       +C'\exp\!\left[2\log m-\tfrac c2s-\tfrac c2\sqrt{s}(\log d)^2\right]
 \le C''\ee^{-\nu s}.
 \label{eq:corner-sum}
\end{align}
In the last line we used $\sqrt{ss_0}\ge(s+\sqrt{s}(\log d)^2)/2$
and $m\le d$. The spatial sum thus decays uniformly in the length of
the sides.

The same enlargement isolates the part of $\widehat A$ whose
correlations are not yet controlled by $J_{2s}$. Let $G_1,\ldots,G_p$
be the grid squares in $\widehat A$ that are not wholly contained
in $A_{2s}$, and let $A_{\rm old}$ be the union of the remaining
squares. A grid square meeting an enlarged ball about $x$ lies within
distance $(6h/5)w_s(x)+a_s$ of $x$. For $x\in X_{2s}$ this entire
square belongs to $A_{2s}$, since
\begin{align*}
 \tfrac{6h}5 w_s(x)+a_s
 \le h\left(\tfrac65+\tfrac1{40}\right)w_s(x)
 < \sqrt2\,h w_s(x)\le h w_{2s}(x).
\end{align*}
On the other side the centers stay fixed, so $\widehat C\subseteq C_{2s}$.
Each $G_i$ must meet an enlarged ball centered at some
$x\in X_s\setminus X_{2s}$, where $r_x<2s$ and $w_s(x)\le\sqrt2\,s$.
Its radius including grid rounding is at most
$(6\sqrt2/5+1/40)hs<s$. Writing $Z=A_s\setminus A_{2s}$
for the newly covered sites, we obtain
\begin{align}
 Z&\subseteq\widehat A\setminus A_{2s}
   \subseteq\bigcup_{i=1}^p G_i\subseteq\mathcal V_Q^{+3s},&
 |Z|&\le p a_s^2\le4(6s+1)^2,\qquad p=O(1).
 \label{eq:corner-count}
\end{align}
Figure~\ref{fig:corner-cover} illustrates the two counts in Eq.~\eqref{eq:corner-count}. The number of squares controls the mutual information in the
exponent of Eq.~\eqref{eq:corner-swap}. The number of sites in $Z$
will control the change in entropy after the exchange.

\begin{figure}[!htbp]
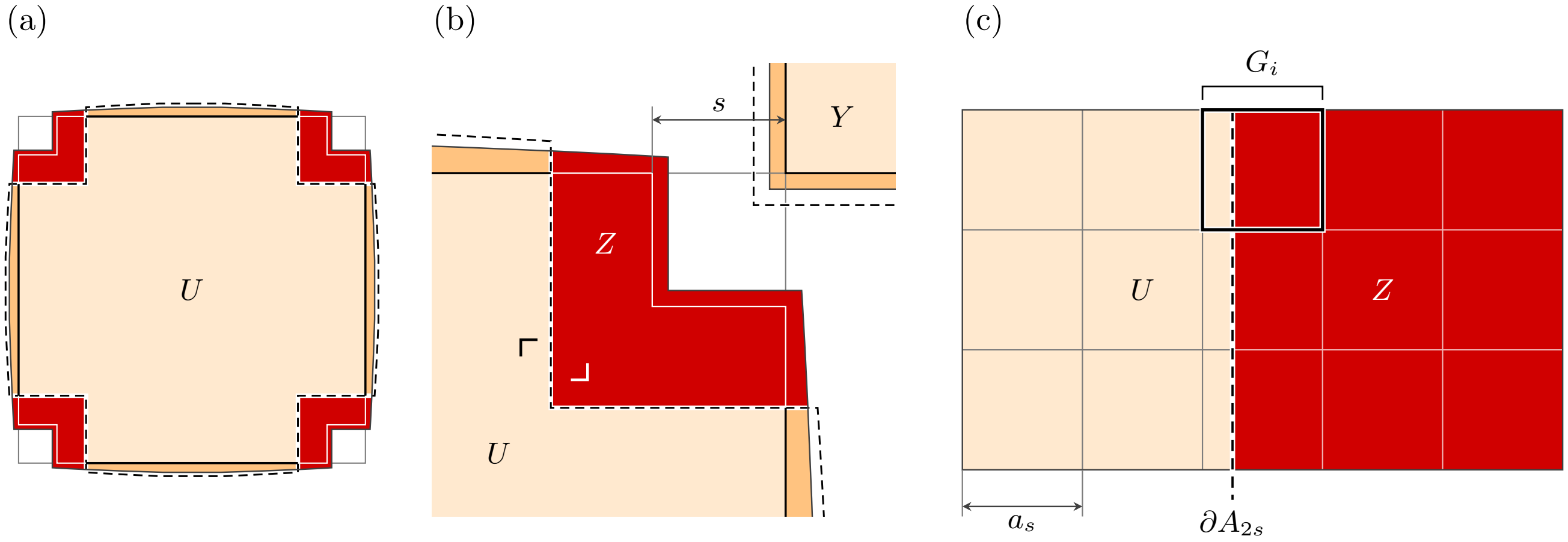

\centering
\SMDrawingCover
\caption{\textbf{Restoring the corners of a cell.}
(a) As the scale decreases from $2s$ to $s$, the new sites $Z=A_s\setminus A_{2s}$ appear in red near the four corners.
The two shades of orange together show the overlap $U=A_s\cap A_{2s}$. The darker shade marks $U\setminus X_s$.
White lines trace the boundary of $X_s$ within $Z$.
(b) The upper right corner of (a) is enlarged here. The two corner marks delimit the window enlarged in (c).
Dashed lines indicate the boundaries at scale $2s$.
(c) The black outline marks a grid square $G_i\subseteq\widehat A$ of side $a_s$ that straddles the boundary of $A_{2s}$.
The whole square contributes one term to Eq.~\eqref{eq:corner-coarse}, whereas the entropy estimate in Eq.~\eqref{eq:corner-fine} counts only sites in $Z$.
Buffer widths and the window in (b) are exaggerated.}
\label{fig:corner-cover}
\end{figure}

Add the $G_i$ to $A_{\rm old}$ in any order. Of the squares
already included, let $B_i$ be the union of those sharing an edge
or a vertex with $G_i$, and $D_i$ the union of the rest. Thus
$B_iD_i=A_{\rm old}\cup\bigcup_{j<i}G_j$. There are at most eight
neighbors in $B_i$, and every physical site of $\widehat C D_i$
is at distance at least $\min\{s/2,a_s+1\}\ge a_s/10$ from $G_i$.
Since $a_s=O((\log d)^4)$, Lemma~\ref{lem:cell} applies to
$(G_i,B_i,\widehat C D_i)$. The chain rule, strong subadditivity
and \eqref{eq:cell} give
\begin{align}
 I_g(\widehat A:\widehat C)
 &= I_g(A_{\rm old}G_1\cdots G_p:\widehat C)
  = I_g(A_{\rm old}:\widehat C)
      +\sum_{i=1}^p I_g(G_i:\widehat C\mid B_iD_i)\nonumber\\
 &= I_g(A_{\rm old}:\widehat C)
      +\sum_{i=1}^p\big[I_g(G_i:\widehat C D_i\mid B_i)
                              -I_g(G_i:D_i\mid B_i)\big]\nonumber\\
 &\le I_g(A_{2s}:C_{2s})
      +\sum_{i=1}^p I_g(G_i:\widehat C D_i\mid B_i)
  = J_{2s}+\sum_{i=1}^p\big[S_g(G_i\mid B_i)
                 -S_g(G_i\mid B_i\widehat C D_i)\big]\nonumber\\
 &\le J_{2s}+pC_1(1+\log a_s)^{K_1}
 \le J_{2s}+\frac{4(6s+1)^2}{a_s^2}\,C_1(1+\log a_s)^{K_1}
 \le J_{2s}+C(1+\log s)^{K_1}.
 \label{eq:corner-coarse}
\end{align}
\Needspace{8\baselineskip}
The added term grows sublinearly in $s$ and hence can be absorbed
in the exponential decay from the exchange. With
$\tau=g_{A_s}\otimes g_{C_s}$, Eqs.~\eqref{eq:corner-swap},
\eqref{eq:corner-sum} and~\eqref{eq:corner-coarse} give
\begin{align}
 \dt(g_{A_s C_s},\tau)
 &\le C\exp\!\big[2J_{2s}+C'(1+\log s)^{K_1}-cs\big]
 \le C''\ee^{-c's}
 \label{eq:corner-product}
\end{align}
for sufficiently large $s_*$, since $J_{2s}\le1$.

We can now estimate the information gained at the corners.
Write $U=A_s\cap A_{2s}$, so that $A_s=UZ$. Since $\tau_{UZ}=g_{UZ}$
and $\tau$ is a product across $UZ:C_s$, only the conditional
entropy of $Z$ given $UC_s$ needs a continuity estimate. Using
$C_s\subseteq C_{2s}$ and Eqs.~\eqref{eq:corner-count}
and~\eqref{eq:corner-product}, with constants renamed so that the
trace distance is at most $C\ee^{-cs}\le1$, we obtain
\begin{align}
 J_s
 &= I_g(U:C_s)+I_g(Z:C_s\mid U)
  = I_g(U:C_s)+S_g(Z\mid U)-S_g(Z\mid UC_s)\nonumber\\
 &= I_g(U:C_s)+S_\tau(Z\mid U)-S_g(Z\mid UC_s)
  = I_g(U:C_s)+S_\tau(Z\mid UC_s)-S_g(Z\mid UC_s)\nonumber\\
 &\le I_g(A_{2s}:C_{2s})
       +f\big(\dt(g_{A_s C_s},g_{A_s}\otimes g_{C_s}),Z\big)\nonumber\\
 &\le J_{2s}+2C\ee^{-cs}|Z|\log q
       +(1+C\ee^{-cs})h_2\!\left(\frac{C\ee^{-cs}}{1+C\ee^{-cs}}\right)
 \le J_{2s}+C's^2\ee^{-c's}.
 \label{eq:corner-fine}
\end{align}
In the last line we used $h_2(t)=O(t\log(1/t))$ as $t\to0$.
The factor $s^2$ in Eq.~\eqref{eq:corner-fine} comes solely from
the new sites in Eq.~\eqref{eq:corner-count}. Summing
Eq.~\eqref{eq:corner-increment} from the initial scale gives
\begin{align*}
 J_s
 &\le J_{s_0}+\sum_{j:\,s\le 2^j s_*<s_0}
       C(2^j s_*)^2\ee^{-c2^j s_*}
 \le \tfrac14+Cs_*^2\sum_{j=0}^\infty4^j\ee^{-c2^j s_*}\le\tfrac34 .
\end{align*}
We fix $s_*$ so that the last sum including its prefactor is at
most $1/2$, independently of $d$. This ensures the hypothesis
$J_{2s}\le1$ at every step.

Only $|Q\setminus X_{s_*}|\le4s_*^2$ sites remain to be restored.
Since $X_{s_*}\subseteq A_{s_*}$ and $Y\subseteq C_{s_*}$, the
same entropy estimate as in Eq.~\eqref{eq:direct} now gives
\begin{align}
 I_g(Q:Y)
 &= I_g(X_{s_*}:Y)+I_g(Q\setminus X_{s_*}:Y\mid X_{s_*})\nonumber\\
 &\le I_g(A_{s_*}:C_{s_*})+2S_g(Q\setminus X_{s_*})
 \le J_{s_*}+8s_*^2\log q\le C .
 \label{eq:whole-cell}
\end{align}
Thus the four corners contribute at most a constant per cell,
with all other cells of its color intact. Summing
Eq.~\eqref{eq:whole-cell} over both colors in
Eqs.~\eqref{eq:colors} and~\eqref{eq:black}, we conclude that
\begin{align}
 2k\log 2
 &= I_g(B:F)+I_g(W:F)
 \le\sum_{Q\subseteq B} I_g(Q:Y_Q)+\sum_{Q\subseteq W} I_g(Q:Y_Q)
 \nonumber\\
 &\le C\left(2\left\lfloor\frac{N}{2\ell}\right\rfloor\right)^2
 \le C\frac{N^2}{\ell^2}\le C'\frac{n}{d^2},
 \label{eq:storage-total}
\end{align}
where the sums run over cells and we used $\ell=\Theta(d)$ and
$N\le10L$. This proves Eq.~\eqref{eq:storage}.
\end{proof}

Both the estimate along a strip in Sec.~\ref{sec:strips} and the corner estimate
in Eq.~\eqref{eq:corner-coarse} reduce to a bound on the conditional
mutual information of a square of side at most $(1+\log d)^8$.
At these scales a surrounding square can be chosen to contain fewer
than $d$ sites and is therefore exactly correctable. In Sec.~\ref{sec:cellproof} we
use the corresponding construction in \eqref{eq:exact} to prove Lemma~\ref{lem:cell}.

\section{Conditional mutual information of a square}
\label{sec:cellproof}

In \eqref{eq:corner-coarse} a square at a corner is added to a region that already
contains some of its neighbors. These neighbors can share an entire
edge with the new square. Moving them from the conditioning system
to the distant region would bring the two regions into contact.
The same difficulty occurs at the ends of a seam in \eqref{eq:seam}.
Purity gives us a choice of two conditioning systems. By filling
the square in a suitable order we can keep one of them far from
the part being added.

We prove Lemma~\ref{lem:cell} for the state $\ket g=\ket{g_\sigma}$ of Sec.~\ref{sec:erasure}.
Let $G$ be a square of side $1\le l\le(1+\log d)^8$ in a planar
portion of the torus. Let $B$ be the union of any subset of the
eight neighboring squares of the same grid, and $Y$ any system
disjoint from $GB$ whose physical sites are at distance at least
$l/10$ from $G$. In particular, $Y$ may contain $F$. We use the
periodic maximum norm of Sec.~\ref{sec:strips} for neighborhoods and natural
logarithms for entropy. For large $d$ a square of side any fixed
multiple of $l$ fits in a planar portion of the torus and has
$o(d)$ sites. By \eqref{eq:distance}--\eqref{eq:schmidt} it is exactly correctable. The exterior
projection in \eqref{eq:exact} then selects $\ket g$ as the unique ground
state with gap at least $\Delta$ while leaving all interactions
inside the square unchanged.

We adapt the local construction of Ref.~\cite{Storage2026}.
The two orders of filling the square follow Lemma~3.2 of
OpenAI's \emph{Polynomial PEPS approximation of gapped square-grid ground states}.
Our entropy and energy estimates adapt the argument in OpenAI's
\emph{A two-dimensional area law from a global spectral gap}.
We give the derivation for the finite systems considered here,
keeping the reference and the exterior interaction throughout.

\subsection{From conditional mutual information to separated regions}
\label{sec:cell-reduction}

Suppose that $T$ is the next part of $G$ in the chain rule for
$I_g(G:Y\mid B)$. Write $Z$ for $B$ together with the parts already
included, and $Z'$ for the complement of $TYZ$ in the purification.
The entropy of $TZ$ equals that of $YZ'$, and similarly for the
other three entropies. Consequently
\begin{align}
 I_g(T:Y\mid Z)
 &=S_g(T\mid Z)-S_g(T\mid ZY)
   =S_g(T\mid Z')-S_g(T\mid Z'Y)\nonumber\\
 &=I_g(T:YZ)-I_g(T:Z)
   =I_g(T:YZ')-I_g(T:Z')
 \le\min\{I_g(T:YZ),I_g(T:YZ')\}.
 \label{eq:two-orders}
\end{align}
If $T$ touches an earlier part, the second bound can still be
small. We first determine how far $T$ must lie from the systems
on the chosen side.

\begin{lemma}\label{lem:sublinear}
Fix a bound on the number of rectangles. Let $X$ be a nonempty union
of at most this many lattice rectangles in a square of side $v$,
where $v\le C_0(1+\log d)^8$ for a fixed $C_0$. There are constants
$0<\delta<1$ and $C_2,C$ such that, for
$r=\lceil C_2 v\rceil$, $b=\lfloor r^{1-\delta}\rfloor$ and
$S_0=X^{+b}$,
\begin{align}
 I_g(X:\overline{S_0}F)\le C r^{1-\delta}.
 \label{eq:sublinear}
\end{align}
The constants are uniform in the logical state and in the size of
the exterior.
\end{lemma}

The exponent in Eq.~\eqref{eq:sublinear} matters because the
exchange in \eqref{eq:swapbound} costs an exponential in the mutual information.
An upper bound of order $r$ from the entropy of $X$ alone would
require a buffer comparable to the size of the square. We show
how to use a narrower buffer before proving the lemma.

Fix $1-\delta<\beta<\gamma<1$. Let $T$ be a bounded union of
rectangles in a square of side $v$, and take
$X=T^{+\lfloor v^\beta/4\rfloor}$, which is still a union of at most
the same number of rectangles in a square of side $2v$. Use the
parameters of Lemma~\ref{lem:sublinear} for this enlarged square,
so $r=\Theta(v)$ and $b=o(v^\beta)$. For the exchange of two copies
use the exact Hamiltonian in \eqref{eq:exact}, with the outer square centered
on the working region. The partition $X B Y$ of \eqref{eq:margins} is now
$X,\ S_0\setminus X,\ \overline{S_0}F$. In particular the middle
system in that exchange is the buffer around $X$. The retained
systems are $X_0=T$ and $Y_0=\overline{T^{+\lfloor v^\beta\rfloor}}F$.
We can take $\pp$ to be a concentric square of side a sufficiently
large fixed multiple of $v$ inside the exactly correctable square.
In particular $Y_0$ contains the whole exterior and the inner rim.
The intervening layer and the supports crossing the cut at $X$
are at distance at least $v^\beta/8$ from either retained region
for large $v$. Thus \eqref{eq:margins} holds with $u=v^\beta$, since its sum is
at most $Cv^2\ee^{-\mu v^\beta/8}$. By \eqref{eq:swapbound} and the conditional
entropy continuity bound of Winter~\cite{Winter},
\begin{align}
 \epsilon&=\dt(g_{TY_0},g_T\otimes g_{Y_0})
 \le C\exp\!\big[2I_g(X:\overline{S_0}F)-cv^\beta\big]
 \le C\exp\!\big[2C'r^{1-\delta}-cv^\beta\big]\le C''\ee^{-c'v^\beta},
 \nonumber\\
 I_g(T:Y_0)&=S_{g_T\otimes g_{Y_0}}(T\mid Y_0)-S_g(T\mid Y_0)
 \le 2\epsilon |T|\log q+(1+\epsilon)h_2\!\left(\frac{\epsilon}{1+\epsilon}\right)
 \le C .
 \label{eq:separated}
\end{align}
Here $h_2$ denotes binary entropy. The bound applies by partial trace
to any system whose physical sites are farther than $v^\beta$ from $T$.
For bounded $v$ we use $I_g(T:Y_0)\le2v^2\log q$.

\begin{figure}[!htbp]
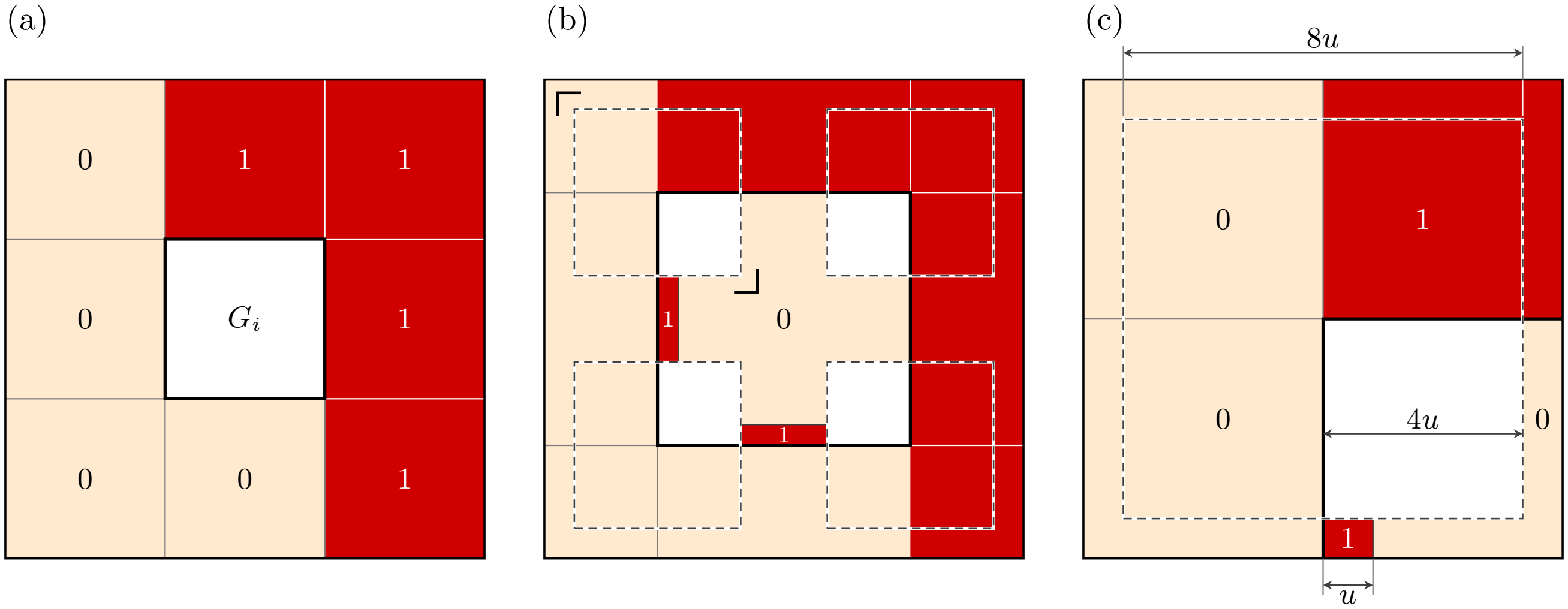

\centering
\SMDrawingGrid
\caption{\textbf{Filling one square of the covering grid.}
(a) For the square $G=G_i$ in Fig.~\ref{fig:corner-cover}(c), colors now indicate the labels of its neighbors.
In this example, the three neighbors on the left and the previously added square below form $B_i$ and carry label $0$ (pale orange).
The remaining neighbors carry label $1$ (red).
(b) Outside the dashed boxes, sites of $G$ within distance $u$ of $B_i$ receive label $1$ and the rest receive label $0$.
The two disjoint red strips in $G$ form a single region in $\mathcal T_1$.
(c) At the marked corner, only the white $4u\times4u$ square inside $G$ remains unassigned in the reserved box of side $8u$.
The spacing between boxes is compressed.}
\label{fig:grid-labels}
\end{figure}

We now partition $G$ so that one of the two arguments in
Eq.~\eqref{eq:two-orders} always has this separation, apart from
a small set of sites. Figure~\ref{fig:grid-labels} illustrates the
construction for a term of Eq.~\eqref{eq:corner-coarse}, with $G=G_i$,
$B=B_i$ and $Y=\widehat C D_i$.
Label the exterior $B$ by 0 and the remaining
exterior by 1, including $F$. Initially the only square to be
filled is $G$. At a given generation the squares still to be
filled have side $v$ and are more than $10v$ apart. In each
square and its padding of width $v$, the boundaries between sites labeled 0, sites labeled 1 and
unassigned sites lie on a rectangular grid containing the sides
of the square. Its parallel lines are at least $v/8$ apart.
These properties hold at the outset.

Set $u=\lceil v^\gamma\rceil$. At every grid intersection within
$10u$ of the square, reserve a box of side $8u$ centered at the
intersection. We use half-open intervals with integer endpoints,
retaining all previous assignments. Outside these boxes, the closed
$u$-neighborhood of an unassigned site crosses at most one grid
line, since $u=o(v)$ and any crossing of two perpendicular lines
would place the site in a reserved box. It therefore meets at most
one old label. Give the site label 1 if it sees an old 0, and label 0
otherwise, using the assignments at the start of this generation.
Group the sites just assigned each label in one square into a single
region $T$. Each such $T$ consists of a bounded number of rectangles,
since only the old lines, their offsets by $u$, and the sides of the
reserved boxes are needed. Its distance from all earlier sites of
its own label exceeds $u$, and regions of the same label created in
different squares have this separation as well.

Only reserved boxes meeting unassigned sites are retained for the
next generation. Their centers are at least $v/8$ apart. For sufficiently
large $v$, each new box and its padding lie in the old padded square,
and the only lines required there have offsets $0,\pm u,\pm4u$
from the lines through its center. This gives the required grid
spacing and separation for the next generation. Stop at a fixed
threshold large enough that above it $v/10>v^\beta$ and
$8\lceil v^\gamma\rceil\le v^{(1+\gamma)/2}$. The number of
generations is $O(1+\log\log(\ee+l))$. Since each square produces at
most a constant number of children, the total number of regions and
of unassigned sites at termination is at most $C(1+\log l)^K$.

Write $T'\prec T$ for the order of creation, breaking ties within
each generation arbitrarily. Denote the regions of each label by
$\mathcal T_0,\mathcal T_1$ and the remaining sites by $J$. In the
chain rule for $I_g(G:Y\mid B)$ insert $\mathcal T_0$ in increasing
order, then the sites of $J$, and finally $\mathcal T_1$ in
decreasing order. The two conditioning systems we use in
Eq.~\eqref{eq:two-orders} are
\begin{align*}
 Z_T&=B\cup\!\!\!\bigcup_{\substack{T'\in\mathcal T_0\\T'\prec T}}\!\!\!T'
     \qquad (T\in\mathcal T_0),&
 Z'_T&=\big[(\bar G F)\setminus BY\big]\cup
       \!\!\!\bigcup_{\substack{T'\in\mathcal T_1\\T'\prec T}}\!\!\!T'
     \qquad (T\in\mathcal T_1).
\end{align*}
Indeed, the regions of label 1 created earlier are precisely those
of that label still to be inserted. In either order the physical
sites on the chosen side are farther than $v^\beta$ from $T$,
as are those of $Y$ since $l/10\ge v/10>v^\beta$.
Thus Eq.~\eqref{eq:separated} bounds each increment by a constant,
and each site of $J$ costs at most $2\log q$. It remains to prove
the sublinear bound in Lemma~\ref{lem:sublinear}.

\subsection{Entropy estimates for a region and its boundary}
\label{sec:entropy-bounds}

How much of the correlation across a buffer is carried by $X$?
Write the full system as $XUMR$, with $U$ adjacent to $X$, $M$ a
middle region in $S_0\setminus X$ and $R$ containing
$\overline{S_0}F$. We can group $X$ either with $U$ or with $R$.
For any pure state on the four systems the two mutual informations
are $I(XU:R)=S(XU)+S(R)-S(M)$ and
$I(U:XR)=S(U)+S(UM)-S(M)$. The entropy of the middle region
cancels in their difference. In fact,
\begin{align}
 2S(X)+I(XU:R)-I(U:XR)
 &=2S(X)+S(XU)+S(R)-S(U)-S(XR)\nonumber\\
 &=2S(X)+I(X:R)-I(X:U)\nonumber\\
 &=I(X:R)+I(X:MR)\nonumber\\
 &=2I(X:R)+I(X:M\mid R)
   \ge 2I(X:\overline{S_0}F).
 \label{eq:entropy-difference}
\end{align}
The third equality uses purity, and the last bound follows from
strong subadditivity. A projection onto a maximally entangled state
will transfer the Schmidt index of $X$ to an auxiliary register
on the far side. This gives access to both partitions through the
norm of a single vector on many copies. The comparison has an
entropy cost along the moving boundaries of $M$. To control it
we first establish a bound on the entropy of rectangles with an
exponent strictly below the volume law.

The first step is to relate the entropy of a rectangle to its
conditional entropy given a surrounding layer. We shall apply
positive operators on successively larger rectangles. Their action
changes the Schmidt probabilities at each cut, and the gap limits
the extent of this change.

Consider a unique ground vector $\ket\Omega$
of a sum of uniformly bounded Hermitian terms $h_i$ with gap bounded
below by a positive constant. For a cut at $T$, let $d_i$ be the
dimension on the specified support of $h_i$ and let
$\mathcal B=1+\sum_{i\ {\rm crossing}}\log^2(\ee d_i)$, summing only
over supports meeting both sides. For $\rho=\Omega_T$ put
$L(u)=\log\Tr\rho^{1-u}$. We claim that
\begin{align}
 L(u)-uS(\rho)\le C\mathcal B u^2,\qquad |u|\le c/\sqrt{\mathcal B}.
 \label{eq:surprisal}
\end{align}
Here and below powers on the support are taken to vanish on the
kernel unless an invertible extension is indicated.

Indeed, apply $D_u=\rho^{-u/2}$, extended by the identity on the
kernel, to $\ket\Omega$ and normalize. The new vector
$\ket{\Omega_u}=\ee^{-L(u)/2}D_u\ket\Omega$ has marginal
$\sigma=\rho^{1-u}\ee^{-L(u)}$. It is an eigenvector of the conjugated
Hamiltonian with the original ground energy. Terms outside $T$ are
unchanged and those inside have unchanged expectation under
conjugation since $[D_u,\sigma]=0$. For a crossing term set
$F_i(z)=\bra{\Omega_u}\sigma^z h_i\sigma^{-z}\ket{\Omega_u}$.
On the imaginary axis $|F_i|\le\op{h_i}$. To bound it on a strip,
expand $h_i$ in at most $d_i^2$ products of a matrix unit and a
block of norm at most $\op{h_i}$. For one product $A\otimes B$,
in Schmidt bases with probabilities $p_j$, $|\operatorname{Re}z|\le1/4$
gives
\begin{align*}
 \left|\sum_{j,k} p_j^{1/2+z}p_k^{1/2-z}A_{jk}B_{jk}\right|
 &\le \sum_{j,k}(p_j+p_k)|A_{jk}B_{jk}|
 \le 2\op A\op B ,
\end{align*}
by Cauchy--Schwarz on rows and columns. All sums here are on the
positive spectrum. The three-lines theorem between the imaginary
axis and either edge bounds $|F_i(z)|$ by $C\op{h_i}$ on a disk
of radius $c/\log(\ee d_i)$. Since $F_i'(0)$ is imaginary, Cauchy's
estimate at $z_u=-u/[2(1-u)]$ bounds
$|\operatorname{Re}F_i(z_u)-F_i(0)|$ by $Cu^2\log^2(\ee d_i)$.
At $z_u$ the conjugation agrees in expectation with that by $D_u$.
Subtracting the ground energy and using the gap gives
\begin{align}
 1-\exp\!\big[2L(u/2)-L(u)\big]
 &=1-|\langle\Omega|\Omega_u\rangle|^2
 \le C\sum_{i\ {\rm crossing}}\big[F_i(0)-\operatorname{Re}F_i(z_u)\big]
 \le C'\mathcal B u^2 .
 \label{eq:tilt}
\end{align}
For small enough $c$ this implies $L(u)\le2L(u/2)+C\mathcal B u^2$.
Iteration gives Eq.~\eqref{eq:surprisal} since $L'(0)=S(\rho)$.
In particular the total probability of $|-\log p-S(\rho)|>w$
for the eigenvalues $p$ sampled from $\rho$ is at most
$C\exp[-cw/\sqrt{\mathcal B}]$, by applying the two signs of $u$.

We apply this estimate to the Hamiltonian in \eqref{eq:exact}. Consider a
rectangle $T$ of maximal side at most $r$ with $T^{+C_p r}$ inside
the square on which that Hamiltonian agrees with the original
interactions. We use nested rectangles $T_j=T^{+(r+jD_1)}$ for
$1\le j\le m_1=\lfloor(C_p-1)r/D_1\rfloor$, where the integer
$D_1>2\rho+2$ is fixed and $\rho$ again denotes the interaction
range. No interaction crosses two of these cuts. Their crossing
counts and $\mathcal B_j$ are at most $C(2r+jD_1)$. Choose
\begin{align}
 Z_r=\sum_{j=1}^{m_1}\frac1{2r+jD_1},\qquad
 a_j=\frac{2}{Z_r(2r+jD_1)},\qquad
 \sum_j a_j=2,\qquad \sum_j(2r+jD_1)a_j^2=\frac4{Z_r}.
 \label{eq:contour-weights}
\end{align}
The last sum can be made uniformly small by increasing the fixed
integer $C_p$, since $Z_r$ grows at least logarithmically in $C_p$.
We also take $a_j\le1/2$ and $a_j/(1-a_j)\le c/\sqrt{\mathcal B_j}$.

For each $j$ maximize $\|L_j\cdots L_1\ket g\|$ over positive
operators $L_i$ on $T_i$ with $\Tr L_i^{2/a_i}=1$ and
$L_i\ge\epsilon I$, using a common floor small enough to allow
strict feasibility. Write $N_j$ for the maximum, $N_0=1$, and
$\ket\phi=L_j\cdots L_1\ket g/N_j$ at a maximizer.
The key point is that $|\langle g|\phi\rangle|\ge1/2$ for every
length $j$. To see how the different cuts contribute to the energy,
start at the outermost one and put $K_{>i}=L_j\cdots L_{i+1}$,
with $K_{>j}=I$. If $[\phi_{T_h},L_h]=0$ for $h>i$, cyclicity of
the trace removes these conjugations in descending order. Indeed,
for every $O$ supported on $T_h$,
\begin{align*}
 \bra\phi L_h O L_h^{-1}\ket\phi
 &=\Tr\!\left(\phi_{T_h}L_h O L_h^{-1}\right)
 =\Tr\!\left(L_h^{-1}\phi_{T_h}L_h O\right)
 =\Tr(\phi_{T_h}O)=\bra\phi O\ket\phi .
\end{align*}
All preceding filters act inside $T_h$. For $B^\dagger=-B$ on $T_i$ the variation
$L_i(u)=\ee^{uB}L_i\ee^{-uB}$ preserves both constraints. Hence
\begin{align*}
 0&=\left.\frac{d}{du}\log\|K_{>i}L_i(u)L_{i-1}\cdots L_1\ket g\|\right|_{u=0}
   =\operatorname{Re}\bra\phi K_{>i}(B-L_i B L_i^{-1})K_{>i}^{-1}\ket\phi\\
  &=\operatorname{Re}\Tr\!\left[\phi_{T_i}(B-L_i B L_i^{-1})\right]
   =-\operatorname{Re}\Tr\!\left[(L_i^{-1}\phi_{T_i}L_i)B\right].
\end{align*}
Thus $L_i^{-1}\phi_{T_i}L_i$ is Hermitian, which gives
$[\phi_{T_i},L_i^2]=0$ and hence $[\phi_{T_i},L_i]=0$ by positivity.
Starting with $i=j$ proves the assertion at every cut.

In the joint eigenbasis of $L_i,\phi_{T_i}$ let their
eigenvalues be $\lambda_k,p_k$ and put $x_k=\lambda_k^{2/a_i}$.
A diagonal variation gives $(a_i/2)\sum_k p_k\,dx_k/x_k$ for the
differential of the log norm. On the simplex $\sum_k x_k=1$,
all free coordinates have a common ratio $p_k/x_k=\lambda>0$ and
the others have ratio at most $\lambda$. Thus
\begin{align*}
 x_k=\max\{\epsilon^{2/a_i},p_k/\lambda\},\qquad
 \left|\log(\lambda_k/\lambda_h)\right|
 \le \tfrac{a_i}2\left|\log(p_k/p_h)\right|\quad(p_kp_h>0).
\end{align*}

Now conjugate the Hamiltonian in \eqref{eq:exact} by $L_j\cdots L_1$.
Its expectation in $\ket\phi$ equals the ground energy. For a
support crossing no cut, the filters are either disjoint from
the support or cancel in expectation as above. A term crossing
$T_i$ is disjoint from all smaller rectangles and lies entirely
inside $T_{i+1}$ when $i<j$. Only the conjugation by $L_i$ remains.
Pair the
two orders of its Schmidt indices in the real part. The change in
the coefficient of each matrix element is bounded by
\begin{align*}
 \sqrt{p_kp_h}\big[\cosh\log(\lambda_k/\lambda_h)-1\big]
 &\le \tfrac12 a_i^2\sqrt{p_kp_h}\,z^2\cosh(z/2)
 \le C a_i^2(p_k+p_h),\qquad z=\tfrac12\log(p_k/p_h).
\end{align*}
Zero probabilities contribute zero. The crossing terms now have
bounded support dimension. The row and column estimate above and
Eq.~\eqref{eq:contour-weights} bound the energy excess by $C/Z_r$.
The exterior projection crosses none of the cuts. By \eqref{eq:exact} this
proves the overlap claim for large fixed $C_p$, uniformly in the
floor and in $j$.

For an optimizing product of length $j$ the overlap gives
$N_j/2\le|\bra g L_j\cdots L_1\ket g|\le\|L_j\ket g\|N_{j-1}$.
H\"older's inequality and Eq.~\eqref{eq:surprisal} with
$u=-a_j/(1-a_j)$ yield
\begin{align}
 \log\|L_j\ket g\|^2
 &\le(1-a_j)\log\Tr g_{T_j}^{1/(1-a_j)}
 \le-a_j S_g(T_j)+C\mathcal B_j a_j^2,\nonumber\\
 -2\log N_{m_1}
 &\ge\sum_{j=1}^{m_1}\big[a_j S_g(T_j)-C\mathcal B_j a_j^2-2\log2\big]
 \ge\sum_{j=1}^{m_1}a_j S_g(T_j)-Cr .
 \label{eq:prefix}
\end{align}

To bound the same norm from below, resolve the state across the
original rectangle, $\ket g=\sum_i\sqrt{p_i}\ket{u_i}_T\ket{w_i}$.
Let the floor tend to zero and denote the limiting maxima again by
$N_j$. These are the maxima over positive semidefinite filters by
compactness and approximation by strictly positive operators.
Put $V_j=T_j\setminus T$. For a fixed Schmidt index $i$ use
$\ket{u_i}\!\bra{u_i}\otimes M_j$ at every cut, with $M_j$ on $V_j$
and $\Tr M_j^{2/a_j}=1$. All these projections select the same
component, so their combined cost is a single factor $\sqrt{p_i}$.
Thus $N_{m_1}\ge\sqrt{p_i}\,N^{(i)}$, where $N^{(i)}$ is the maximum
of $\|M_{m_1}\cdots M_1\ket{w_i}\|$.

For invertible $M_j$ apply the three-lines theorem to
$M_{m_1}^z\cdots M_1^z\ket{w_i}$ on $0\le\operatorname{Re}z\le1$.
The norm is one on the imaginary axis. On the other boundary,
moving the imaginary powers to the left conjugates each $M_j$
by unitaries on smaller $V_h$, preserving the trace constraint.
The norm there is at most $N^{(i)}$. Consequently
$\log\|M_{m_1}^x\cdots M_1^x\ket{w_i}\|\le x\log N^{(i)}$ for
$0\le x\le1$, with equality at zero. Take
$M_j=[(1-\varepsilon)(w_i)_{V_j}+\varepsilon I/\dim\HH_{V_j}]^{a_j/2}$.
The right derivative at zero yields
\begin{align*}
 \log N^{(i)}
 &\ge\left.\frac{d}{dx}\log\|M_{m_1}^x\cdots M_1^x\ket{w_i}\|\right|_{x=0^+}
   =\operatorname{Re}\bra{w_i}\sum_j\log M_j\ket{w_i}\\
 &=\sum_j\Tr\!\left[(w_i)_{V_j}\log M_j\right]
   =\frac12\sum_j a_j\Tr\!\left[(w_i)_{V_j}
   \log\!\left((1-\varepsilon)(w_i)_{V_j}
                      +\frac{\varepsilon I}{\dim\HH_{V_j}}\right)\right]\\
 &\xrightarrow{\ \varepsilon\downarrow0\ }-\frac12\sum_j a_j S_{w_i}(V_j).
\end{align*}
Since $\sum_i p_i(w_i)_{V_j}=g_{V_j}$, averaging over the Schmidt
index and using concavity brings us back to the original state.
Together with Eq.~\eqref{eq:prefix} this gives
\begin{align}
 \sum_j a_j S_g(T_j)-Cr
 &\le -2\log N_{m_1}\le\sum_i p_i\big[-\log p_i-2\log N^{(i)}\big]\nonumber\\
 &\le S_g(T)+\sum_j a_j\sum_i p_i S_{w_i}(V_j)
 \le S_g(T)+\sum_j a_j S_g(V_j),\nonumber\\
 2 S_g(T\mid T^{+C_p r}\setminus T)
 &\le \sum_j a_j S_g(T\mid V_j)
 =\sum_j a_j\big[S_g(T_j)-S_g(V_j)\big]\le S_g(T)+Cr .
 \label{eq:conditional-start}
\end{align}
The last line uses strong subadditivity and $\sum_j a_j=2$.
The factor of two permits an improvement of the volume bound
whenever the conditioning region fits inside a larger rectangle.

In a fixed square inside the unmodified region let $F_{\rm box}(r)$
be the supremum of the entropies of its rectangles of maximal side
at most $r$. Divide a rectangle of maximal side at most $M_0r$
into rectangles of side $r$ with shorter final intervals as needed.
At most $4(C_p+2)M_0$ of the resulting rectangles lack room for the
padding in Eq.~\eqref{eq:conditional-start} inside the parent.
Order the rectangles uniformly at random. Each interior rectangle
comes after all the others meeting its padding with probability at
least $p_0=(2C_p+5)^{-2}$. Its conditional entropy on that event
is at most half its entropy plus $Cr$. Otherwise its entropy alone
is an upper bound. For fixed $M_0\ge16(C_p+2)$, averaging the chain
rule gives
\begin{align}
 F_{\rm box}(M_0r)
 &\le\big[(1-p_0/2)M_0^2+2p_0(C_p+2)M_0\big]F_{\rm box}(r)+CM_0^2r
 \le (1-p_0/4)M_0^2 F_{\rm box}(r)+CM_0^2r .
 \label{eq:box-initial}
\end{align}
Since $M_0<(1-p_0/4)M_0^2<M_0^2$, iteration from $r=1$ gives
$F_{\rm box}(r)\le Cr^{1+e_0}$ with
$e_0=\log_{M_0}[(1-p_0/4)M_0^2]-1\in(0,1)$.
We will improve this exponent using a layer of thickness $b=o(r)$.

To control the energy after moving a cut we need positive terms,
each annihilating the ground state. Restoring the ground energy $E_0$ of $H$, we filter the original
physical interactions before adding the exterior projection in \eqref{eq:exact}.
By \eqref{eq:distance} we have $Ph_ZP=c_ZP$ with $\sum_Zc_Z=E_0$ since
all interactions have bounded weight. Take $f$ real and even with
$\int f=1$, Fourier support in $(-\Delta,\Delta)$ and
$|f(t)|\le C\ee^{-c\sqrt{|t|}}$. For example, convolve the uniform
probability densities on intervals $[-a_0/j^2,a_0/j^2]$, $j\ge1$,
with sum of half widths less than $\Delta$. The limiting density
is constant and positive near zero since the first half width exceeds
the remaining sum. The first $\lfloor\sqrt{a_0|t|/2}\rfloor$ sinc
factors in its Fourier transform have modulus at most $1/2$.
Normalize this transform by its integral to obtain $f$.

For the exactly correctable square $Q$ containing our window let
$E_Q$ denote the projection $E$ in \eqref{eq:exact}. Spectral calculus gives
\begin{align}
 M_Z&=\int_{\mathbb R}f(t)\,\ee^{\ii tH}h_Z\ee^{-\ii tH}\,dt-c_Z I,
 \qquad M_ZP=\big[\widehat f(H-E_0I)h_Z-c_ZI\big]P=0,\nonumber\\
 \sum_ZM_Z&=H-E_0I,\qquad K_Z=|M_Z|/C_*,\qquad
 0\le K_Z\le I,\qquad K_ZP=0,\nonumber\\
 H_+&=\sum_Z K_Z\otimes I_F+I-I_Q\otimes E_Q
 \ge \frac{H-E_0I}{C_*}\otimes I_F+I-I_Q\otimes E_Q
 \ge \Delta_+(I-\ket g\!\bra g).
 \label{eq:positive-sum}
\end{align}
Here $C_*\ge1$ bounds the norms of the $M_Z$ and
$\Delta_+=\min\{1,\Delta/C_*\}$. We used $|M_Z|\ge M_Z$ and the
fact that $I_Q\otimes E_Q$ restricts to $\ket g\!\bra g$ on the code
tensored with $F$.

Choose an anchor in each $Z$, with bounded multiplicity by \eqref{eq:gap}.
Write $\mathbb E_{D^c}$ for the conditional expectation onto $D$
obtained by averaging over the complementary sites as in
Sec.~\ref{sec:boundary}~\cite{NSY}. For the graph ball $D$ of radius $R_0$ about
the anchor, \eqref{eq:lr} and summation over distance shells give, for
sufficiently small $a_1>0$,
\begin{align}
 \op{M_Z-\mathbb E_{D^c}M_Z}
 &\le\int_{\mathbb R}|f(t)|\min\!\left\{2J,
     \sum_{x\notin D}\sup_{U_x}\op{[\tau^H_{-t}(U_x),h_Z]}\right\}\,dt
     \nonumber\\
 &\le C\int_{|t|\le a_1R_0}|f(t)|\,\ee^{v_0|t|-\mu R_0}\,dt
      +2J\int_{|t|>a_1R_0}|f(t)|\,dt\le C'\ee^{-c\sqrt{R_0}},\nonumber\\
 C_*\op{K_Z-\mathbb E_{D^c}K_Z}
 &\le 2\op{|M_Z|-|\mathbb E_{D^c}M_Z|}
 \le 2\op{M_Z^2-(\mathbb E_{D^c}M_Z)^2}^{1/2}
 \le C''\ee^{-c'\sqrt{R_0}}.
 \label{eq:positive-tail}
\end{align}
The supremum is over single-site unitaries. We have telescoped
the averages on $D^c$ and used
$\op{[U_x,\tau_t^H(h_Z)]}=\op{[\tau_{-t}^H(U_x),h_Z]}$.
The square root estimate follows by operator monotonicity in the
two orders, using $\sqrt{A+\varepsilon I}\le\sqrt A+\sqrt\varepsilon I$
for $A\ge0$.

For $S_0=X^{+b}$ in Lemma~\ref{lem:sublinear} put
$r_0=\lceil C_3\log^2 r\rceil$. For anchors at graph distance at most
$r_0$ from $S_0$ replace $K_Z$ by its conditional expectation onto
the graph ball of radius $r_0$. We take this entire ball as the
specified support of the resulting term in all subsequent cuts
and moves. For all other anchors average on
$S_0$ itself, leaving an operator entirely outside $S_0$. At distance
$j>r_0$ we can compare both operators to the same approximation
of radius $\lfloor j/2\rfloor$ in Eq.~\eqref{eq:positive-tail}.
The exterior projection is unchanged. Thus the resulting sum
$\widetilde H$ consists of positive contractions and satisfies
\begin{align}
 \op{\widetilde H-H_+}
 &\le C|S_0|\left[(1+r_0)^2\ee^{-c\sqrt{r_0}}
           +\sum_{j>r_0}(j+1)^2\ee^{-c\sqrt j}\right]\le r^{-1000},\nonumber\\
 0\le\widetilde E_0&\le r^{-1000},\quad
 \widetilde\Delta\ge\Delta_+-2r^{-1000}\ge\Delta_+/2,\quad
 \dt(\widetilde\Omega,g)^2
 \le\frac{\bra{\widetilde\Omega}H_+\ket{\widetilde\Omega}}{\Delta_+}
 \le\frac{2r^{-1000}}{\Delta_+}.
 \label{eq:positive-local}
\end{align}
We took $C_3$ sufficiently large and used $|S_0|=O(r^2)$.
Here $\widetilde E_0,\widetilde\Delta,\ket{\widetilde\Omega}$
are the ground energy, gap and ground vector of $\widetilde H$.
The spectral bounds follow from the variational principle on the
full system. By Winter's bound the cost of changing states in
entropies or conditional entropies with $O(r^2)$ sites on the
unconditioned side is $O(r^{-490})$. In the comparisons below all
entropies refer to $\widetilde\Omega$ unless specified otherwise.

We return to the partition $XUMR$ of Eq.~\eqref{eq:entropy-difference}.
An interaction lying wholly on one side of a cut commutes with
permutations of the copies on that side when summed over copies.
The energy cost will therefore come from interactions split by a cut.
We randomize the position of each boundary so that any given
interaction is rarely split. If it is split, we need a lower bound
on the probability of moving the boundary past its entire support.
We first estimate the entropy of the layers swept out by these moves.

Write $d_X(x)=\dist(x,X)$ in the periodic maximum norm.
A layer at depth $j$, $1\le j\le b$, is the difference between
$X^{+j}$ and $X^{+(j-1)}$. It is contained in the union of the
corresponding layers of the constituent rectangles, each of size
$O(v+j)$. Since $b=o(v)$, we can fix $C_2$ in
Lemma~\ref{lem:sublinear} large enough that each layer has at most
$r$ sites. Suppose in a window containing $S_0$ that
$F_{\rm box}(u)\le C_e u^{1+e}$ with $0<e\le e_0$.
This holds initially by Eq.~\eqref{eq:box-initial}.

Partition $X^{+j}\setminus X$ into maximal dyadic squares contained
in it, limiting their side to the largest power of two at most $b$.
At the largest size the area bound $rb$ gives $O(r/b)$ squares.
At any smaller side $u$, the parent of a maximal square meets both
the set and its complement. The boundary consists of a bounded
number of line segments of length $O(r)$, so only $O(r/u)$ such
squares occur. The same argument applies to $X$ with side capped
at the largest power of two at most $r$. By subadditivity and entropy
continuity applied to Eq.~\eqref{eq:positive-local},
\begin{align*}
 S_{\widetilde\Omega}(X^{+j}\setminus X)
 &\le S_g(X^{+j}\setminus X)+o(1)
 \le C_e\sum_{\substack{u\le b\\u\ {\rm dyadic}}}
          \frac r u\,u^{1+e}+o(1)\le C'_e rb^e,\\
 S_{\widetilde\Omega}(X)
 &\le S_g(X)+o(1)
 \le C_e\sum_{\substack{u\le r\\u\ {\rm dyadic}}}
          \frac r u\,u^{1+e}+o(1)\le C'_e r^{1+e}.
\end{align*}
Here the continuity error is taken on the whole set before
subdivision. In each layer fix an ordering in $r$ positions,
leaving blank positions if necessary. Let $\mathcal T$ denote all
prefixes of these ordered layers, starting at depth one. A partial
last layer contributes at most $r\log q$. Thus, enlarging $C_e$,
\begin{align}
 \max_{T\in\mathcal T} S_{\widetilde\Omega}(T)
 \le B_{\rm sh}=C_e(rb^e+r),\qquad
 S_{\widetilde\Omega}(X)\le C_e r^{1+e}.
 \label{eq:prefix-shell}
\end{align}

Choose $\delta\le e$, $\delta<\mu<1-\delta$ and put
$m=\lfloor r^\mu\rfloor$, $K=\lfloor b/(8m)\rfloor$ and
$D_0=\lceil r^\delta\rceil$. The length scales satisfy
$r_0\ll D_0\ll m\ll b$. For each $k=1,\ldots,K$, independently
choose an integer $\xi_k$ uniformly from $[0,m)$.
In band $k$ start with the partition
\begin{align*}
 j_k=8(k-1)m+m+\xi_k,\qquad
 XU=X^{+j_k},\qquad
 M=X^{+(j_k+4m)}\setminus X^{+j_k},\qquad
 R=\overline{X^{+(j_k+4m)}}F .
\end{align*}
We will move sites from $M$ into $U$ or $R$. The original offset
sets the location of the band, whereas the individual moves allow
the boundaries to follow the interaction supports.

In each of $rm$ successive pairs of rounds, first advance the
boundary by one position and then sample an interaction. Each round
acts in all $K$ bands. The advances alternate between the near side
$XU$ and the far side $R$, traversing the original middle layers
in order from the near end and in reverse order from the far end,
respectively. A site still in $M$ at the indicated position is
transferred to the receiving side. The schedule advances even for
a blank position or a site already transferred. Use oriented depth
$\lambda_+=d_X$ on the near side and $\lambda_-=-d_X$ on the far
side. After $n_+,n_-$ scheduled advances on the respective sides,
the next positions have oriented depths
\begin{align*}
 f_+=j_k+1+\lfloor n_+/r\rfloor,\qquad
 f_-=-(j_k+4m)+\lfloor n_-/r\rfloor .
\end{align*}

When sampling an interaction, choose either side with probability
$1/2$ and write $\lambda,f$ for its oriented depth and current
scheduled depth. List all labeled anchors of the local balls with
$f-r_0\le\lambda\le f+D_0$, including anchors still in $M$.
All these layers have unsigned depth in $[1,b]$. By the bounded
multiplicity of anchors, the list can be padded with blanks to
$N_{\rm list}=\lceil C rD_0\rceil$ positions. Choose one position uniformly.
If its ball meets both the receiving side and $M$, transfer the
entire intersection of the ball with $M$ to that side, as illustrated
for the near side in Fig.~\ref{fig:boundary-move}. Otherwise
the partition is unchanged. The choices are conditionally independent
between bands. A history records the offsets and all choices up
to the current round.

Since $d_X$ changes by at most one per graph edge, every newly
transferred site has $\lambda\le f+D_0+r_0$. The scheduled depth
$f$ is nondecreasing and advances by at most $m/2+O(1)$ layers.
Thus the two moving boundaries in each band remain at distance
$\Omega(m)$ from one another and from the boundaries in any other
band. In particular $XU_kM_k\subseteq XU_{k'}$ for $k<k'$, even
when the two partitions come from different histories. Every
support split by the partition meets $S_0$ and is therefore a graph
ball of radius $r_0$. It can be split in only one band, between
$M$ and just one of the two sides.

All positions behind a scheduled boundary have been assigned on that
side. Hence $U$ contains its scheduled prefix, and $UM$ is contained
in the prefix left after the scheduled advances from the far end.
For either $Q=U$ or $Q=UM$, its corresponding $T\in\mathcal T$
differs from $Q$ in at most $O(D_0)$ layers. In particular
$1+\log\dim\HH_{Q\triangle T}\le B_{\rm exc}=CrD_0$.
Thus $B_{\rm sh}$ bounds the entropy of the ordered layers and
$B_{\rm exc}$ bounds the cost of replacing them by the actual region.
A full prefix has $O(r)$ boundary edges by the layer count,
and a change at one site affects at most four edges. Thus each of
$XU,R,M,U,UM$ has $O(rD_0)$ boundary edges on the lattice.
Only anchors within graph distance $r_0$ of these edges can
contribute to the sum in Eq.~\eqref{eq:surprisal}. Each such
support has log dimension $O(r_0^2)$. We can therefore take
$\mathcal B\le CrD_0(1+\log r)^C$ simultaneously for these cuts.
For $X$ alone the same bound holds without $D_0$.

If a support is split, its anchor $x_i$ must satisfy
$f-r_0\le\lambda(x_i)\le f+D_0+2r_0$ on the side it meets.
There are at most $CKrD_0$ split supports in all bands combined.
For a fixed local term $i$ only a bounded number of bands can reach $x_i$.
At a fixed round the two values of $f$ are affine in $\xi_k$
with slopes $1$ and $-1$, irrespective of previous samples.
Consequently
\begin{align}
 \Pr(i\text{ is split})
 &\le\sum_{k,\pm}\frac1m\left|\left\{\xi_k\in[0,m)\cap\mathbb Z:
 f_\pm-r_0\le\lambda_\pm(x_i)\le f_\pm+D_0+2r_0\right\}\right|
 \le \frac{CD_0}{m}.
 \label{eq:geom-prob}
\end{align}
The estimate holds before and after a round, and hence also for any
convex combination of these two distributions.

For the reverse estimate, call a history good if every physical site assigned
to either side in every band has oriented depth at most $f+D_0/2$
on that side. Suppose that a site exceeds this depth at round $\ell$.
It must have been transferred by sampling a ball which already met
its receiving side. Choose a previously assigned site of that side
in the ball and trace its assignment backwards, stopping at a site
present initially or added by a scheduled advance. If the resulting
chain has $h$ sampled balls and the earliest was sampled at round
$\ell_1$, their diameters and the advance schedule give
\begin{align*}
 2r_0h
 &> D_0/2+f(\ell)-f(\ell_1)-O(1)
 \ge D_0/2+\frac{\ell-\ell_1}{4r}-O(1),\qquad
 h\ge cD_0/r_0,\qquad \ell-\ell_1\le C r r_0 h .
\end{align*}
In fact one scheduled position on that side is consumed every four
rounds. For each link there are at most $Cr_0^2$ possible labeled
anchors and $Cr_0^2$ possible predecessors. For prescribed times
and anchors the probability of the required choices is at most
$(2N_{\rm list})^{-h}$ by conditioning successively in chronological order.
The endpoint lies in $S_0$, so the number of choices of endpoint,
time, band and side is at most polynomial in $r$. A union bound gives
\begin{align}
 \Pr(\text{a history fails to be good})
 &\le Cr^C\!\sum_{h\ge cD_0/r_0}
   \binom{\lceil C r r_0 h\rceil}{h}
   \left(\frac{Cr_0^4}{2N_{\rm list}}\right)^h
 \le C'r^C\!\sum_{h\ge cD_0/r_0}
   \left(\frac{C'r_0^5}{D_0}\right)^h
 \le r^{-100}.
 \label{eq:geom-good}
\end{align}
The last inequality follows from $r_0=O(\log^2 r)$ and $D_0\ge r^\delta$
for large $r$. In a good history every split anchor satisfies
$f-r_0\le\lambda(x_i)\le f+D_0/2+r_0\le f+D_0$.
The next sampling round thus selects that side and that interaction
with conditional probability $1/(2N_{\rm list})\ge c/(rD_0)$, provided the
history is taken immediately before sampling. The portion transferred
is exactly the part of the split support lying in $M$.

We next express the entropies of the two cuts in
Eq.~\eqref{eq:entropy-difference} in terms of representations of
the symmetric group. Use $t$ identical copies of the system, with
an auxiliary pair $CC'$ in each copy. In this comparison $A=CXU$
and $B=C'R$ denote the two sides of the middle region $M$.
Work on the subspace invariant under simultaneous permutations
of the complete copies. For each subsystem $Q$ the
Schur--Weyl decomposition~\cite{CSW} gives
$\HH_Q^{\otimes t}=\bigoplus_{\lambda\vdash t}[\lambda]\otimes V_\lambda^Q$.
Here $[\lambda]$ is the irreducible representation of the symmetric
group with diagram $\lambda$, $d_\lambda=\dim[\lambda]$, and
$V_\lambda^Q$ is the corresponding multiplicity space. We omit
diagrams with more than $\dim\HH_Q$ rows. Both the number of diagrams
and $\dim V_\lambda^Q$ grow at most polynomially in $t$ at fixed
single-copy dimension, the latter by the Weyl dimension formula.
Denote the sector projectors by $P_\lambda^Q$ and put
$F_Q=\sum_\lambda(\log d_\lambda)P_\lambda^Q$.

The projectors are central in the corresponding permutation
algebra. Projectors for nested subsystems commute because a
permutation on the larger system acts simultaneously on the
smaller system and its complement there. Disjoint subsystems also
commute. On the joint symmetric space the two sides of a bipartition
have identical labels, since the trivial representation occurs in
$[\lambda]\otimes[\mu]$ precisely when $\lambda=\mu$. Thus for a
partition $A,M,B$ in one band we can use $A,AM,M$ in place of
$A,B,M$ for label calculations. Across distinct bands these regions
are nested or disjoint even for different choices of offsets and
moves. This is why the auxiliary registers are placed on opposite
sides in every band.

We need a weight that measures the logarithm of a representation
dimension and also permits a local change of the cut. Let $d_{\rm tot}$
be the dimension of one complete copy, pad each diagram with zeros
to this length and put $l_i=\lambda_i+d_{\rm tot}-i$.
For a total weight $W\ge1$ take $a=W/K$, $\alpha=a/2$ and
$c_\alpha=d_{\rm tot}+(1+\alpha)\binom{d_{\rm tot}}2$. Define
\begin{align}
 W_{Q,t}
 &=\sum_{\lambda\vdash t}P_\lambda^Q\,
  \frac{\Gamma(c_\alpha)}{\Gamma(c_\alpha+\alpha t)}
  \prod_{i=1}^{d_{\rm tot}}
   \frac{\Gamma(1+\alpha l_i)}{\Gamma(1+\alpha(d_{\rm tot}-i))},
 &\mathcal A(A,M,B)&=(W_{A,t}^{-1}W_{B,t}^{-1}W_{M,t})^2 .
 \label{eq:central-w}
\end{align}
Indeed $d_\lambda=t!\prod_{i<j}(l_i-l_j)/\prod_i l_i!$ by the
hook length formula. Using Stirling's estimate at fixed dimension
and $\sum_i l_i=t+\binom{d_{\rm tot}}2$ gives, uniformly on the diagrams,
\begin{align*}
 \log W_{Q,t}\big|_\lambda
 &=\alpha\left(\sum_i l_i\log l_i-t\log t\right)+O_{\rm fix}(\log(t+2))
 =-\alpha\log d_\lambda+O_{\rm fix}(\log(t+2)),\\
 \log\mathcal A(A,M,B)
 &=a(F_A+F_B-F_M)+O_{\rm fix}(\log(t+2)).
\end{align*}
We use $0\log0=0$ and operator norm for the last remainder.
The exact weights, including their dependence on the row index,
will be used when a subsystem moves from $M$ to either side.

Operators from distinct bands commute. Two choices of a boundary
within the same band may give overlapping regions with neither
contained in the other. To interpolate between the corresponding
operators we use the weighted geometric mean
\begin{align}
 D\#_p J=D^{1/2}(D^{-1/2}JD^{-1/2})^pD^{1/2},\qquad 0\le p\le1
 \label{eq:mean-branch}
\end{align}
for strictly positive $D,J$. The mean is covariant under invertible
congruences by the polar decomposition of $D^{1/2}S$ for a change
of variables $S$. Reducing to $D=I$ then gives
$D\#_p J=J\#_{1-p}D$. Operator monotonicity of the power yields
monotonicity in both inputs. Given a finite distribution we group
the choices in a fixed binary tree and take the mean at each vertex
with the conditional probabilities of its two descendants. Zero
weights are omitted. The root depends on the grouping, which is
kept fixed throughout each interpolation.

For leaves $A_j$ with probabilities $\pi_j$ and root $\mathcal M$,
we need two comparisons. For any unit vector $\ket u$ the first
bounds the expectation in that vector. The second preserves a
common lower bound up to a scalar factor. If $P_0$ is an orthogonal
projection and $A_j\ge c_jP_0$ with $c_j>0$ for all $j$, then
\begin{align}
 \bra u\mathcal M\ket u
 &\le\prod_j\bra u A_j\ket u^{\pi_j},\qquad
 \mathcal M\ge\left(\prod_j c_j^{\pi_j}\right)P_0 .
 \label{eq:means}
\end{align}
For the first inequality apply scalar Jensen to the power in
Eq.~\eqref{eq:mean-branch} in the normalized vector proportional to
$D^{1/2}\ket u$ and iterate. For the second, let $A_j\ge c_* I$
for all $j$ at fixed $t$. Compare to the commuting inputs
$(1-\varepsilon)c_jP_0+\varepsilon c_* I$ and send $\varepsilon$
to zero. Products over bands factor through the tree, since
powers and inverses of products from mutually commuting algebras
factor in the same way.

Begin with the distribution of the offsets. At each subsequent
round keep the preceding tree and replace each terminal operator
by the mean in Eq.~\eqref{eq:mean-branch} of that operator and the
tree for its possible successors. Use the same $p$ at every such
vertex. At $p=0$ this gives the preceding root, and at $p=1$ it
gives the starting root of the next round. This endpoint identity
will allow the changes of a logarithmic norm to telescope.

We now compare the two cuts in Eq.~\eqref{eq:entropy-difference}.
Moving $X$ from the near side to the far side replaces $I(XU:R)$
by $I(U:XR)$. We can make this change simultaneously in every band
by placing one member of a maximally entangled pair on each side
and projecting $X$ and the near member onto a Bell state. The far
member then carries the Schmidt index of $X$. To control the
probability of this projection we choose the auxiliary dimension
according to the Schmidt spectrum of $X$.

Write $\ket{\widetilde\Omega}=\sum_i\sqrt{p_i}\ket i_X\ket{w_i}$
and $S_X=S(X)$, with entropies evaluated in $\widetilde\Omega$.
Take $E_*=\{i:p_i>0,\ |{-\log p_i}-S_X|\le w\}$ with $w=r^{3/5}$.
Let $z=\sum_{i\in E_*}p_i$, $d_*=|E_*|$ and
$S'=-\sum_{i\in E_*}(p_i/z)\log(p_i/z)$.
The tail estimate from Eq.~\eqref{eq:surprisal} for $X$ gives
$z\ge1-r^{-100}$. Summing the bounds on $p_i$ over $E_*$ and
averaging $-\log(p_i/z)$ give
$|\log d_*-S_X|,|S'-S_X|\le w+|\log z|$.
Let $C,C'$ have bases indexed by $E_*$. The two states of interest
on the enlarged system are
\begin{align*}
 \ket{\widetilde\Omega}\ket{\Phi}_{CC'}\quad\text{and}\quad
 \ket{\Phi}_{XC}\ket\psi,\qquad
 \ket{\Phi}_{CC'}=\frac1{\sqrt{d_*}}\sum_{i\in E_*}\ket i_C\ket i_{C'},
 \qquad
 \ket\psi=\sum_{i\in E_*}\sqrt{\frac{p_i}{z}}\,\ket i_{C'}\ket{w_i},
\end{align*}
where $\ket{\Phi}_{XC}$ uses the same index set in $X$.

For each leaf $j$ and band $k$ the partition is
$A=CXU$, $M$, $B=C'R$, with the dependence of $U,M,R$ on $j,k$
understood. Denote the corresponding operator by
$\mathcal A_{j,k}=\mathcal A(A,M,B)$ and the mean of these operators
at fixed $k$ by $\mathcal M_k$. Thus
$\mathcal M=\prod_{k=1}^K\mathcal M_k$ has leaves
$\prod_{k=1}^K\mathcal A_{j,k}$. For any band quantity set
$\av{G}=K^{-1}\sum_{k=1}^K\sum_j\pi_j G(j,k)$, where $\pi_j$ is the
probability of leaf $j$. By purity, the two brackets in
Eq.~\eqref{eq:entropy-difference} are
\begin{align*}
 G_1=I(XU:R)=S(XU)+S(R)-S(M),\qquad
 G_2=I(U:XR)=S(U)+S(UM)-S(M).
\end{align*}
The Bell component alone gives a lower bound on the squared norm
of the weighted vector and hence an upper bound on its negative
logarithm in terms of $\av{G_2}$. For the reverse inequality we
keep both auxiliary registers and use the gap to control the fraction of
excited copies. The ground state copies give the term
$\av{G_1}$, while the registers contribute $2S'$.

In the limit $t\to\infty$ we fix the system, the possible partitions
and all parameters of a single copy. The degree and coefficients of
$\operatorname{poly}(t)$ and the constants in $O_{\rm fix}$ may
depend on these data.

\begin{lemma}\label{lem:comp-norm}
One can choose a Schur sector $\lambda_t$ of $(C')^{\otimes t}$
independently of the interpolation parameter such that
$\ket{\chi_t}=P_{\lambda_t}^{C'}(\ket{\widetilde\Omega}\ket\Phi_{CC'})^{\otimes t}$
is nonzero. Put $s=1/4$ and define
\begin{align}
 \mathcal N_t&=\norm{\mathcal M^{-s}\ket{\chi_t}},\qquad
 \ket{v_t}=\frac{\mathcal M^{-s}\ket{\chi_t}}{\mathcal N_t},\qquad
 \mathcal L_t=-\frac1t\log\mathcal N_t^2,\nonumber\\
 E&=\frac{\bra{v_t}\overline{\widetilde H}\ket{v_t}
           -\widetilde E_0}{\widetilde\Delta},
 \qquad \overline{\widetilde H}=\frac1t\sum_{i=1}^t\widetilde H^{(i)},
 \qquad \overline{\widetilde H}\ket{\chi_t}=\widetilde E_0\ket{\chi_t}.
 \label{eq:comp-norm}
\end{align}
For $0<\tau<1/2$ and sufficiently small $a=W/K$ we have
\begin{align}
 \mathcal L_t
 &\le 2\log d_*-\log z+2sW\left(\frac{2B_{\rm sh}}z+2B_{\rm exc}\right)
       +o_t(1),\nonumber\\
 \mathcal L_t
 &\ge 2sW\left[2S'-C\left(\tau\log d_*+\frac{h_2(\tau)}a
                                 +\frac E\tau S'\right)\right]-o_t(1).
 \label{eq:comp-rough}
\end{align}
If $a\sqrt{\mathcal B}$ is sufficiently small, then
\begin{align}
 \mathcal L_t
 &\le 2\log d_*-\log z+
  2sW\left[\av{G_2}+C\left(a\mathcal B+\frac{|\log z|}a\right)\right]
      +o_t(1),\nonumber\\
 \mathcal L_t
 &\ge 2sW\left[2S'+(1-\tau)\av{G_1}
   -C\left(\tau\log d_*+\frac{h_2(\tau)}a+a\mathcal B\right)
   -C\frac E\tau\left(S'+\max_{j,k}G_1(j,k)\right)\right]-o_t(1).
 \label{eq:comp-sharp}
\end{align}
The remainders are uniform in the probabilities of the leaves.
\end{lemma}

\begin{proof}
We choose the label on $C'$ according to the Schmidt distribution
after projection. To this end, let $\rho$ be a permutation invariant
density operator on $Q^{\otimes t}$ and put $L_\rho=-\log\rho$ on
its support. In a Schur sector $\lambda$, $\rho$ is the product of
$I_{[\lambda]}/d_\lambda$ and a subnormalized density operator
$\sigma_\lambda$ on the multiplicity space. Thus $F_Q$ commutes with
$L_\rho$ and $L_\rho-F_Q=-\log\sigma_\lambda\ge0$ on this sector,
with the identity on $[\lambda]$ understood. For $0\le u\le1$,
\begin{align*}
 \Tr\rho\,\ee^{u(L_\rho-F_Q)}
 \le \Tr\rho\,\ee^{L_\rho-F_Q}
 =\sum_\lambda\operatorname{rank}\sigma_\lambda
 \le\operatorname{poly}(t).
\end{align*}
For $\rho=\rho_Q^{\otimes t}$ with $\rho_Q$ the marginal of
$\widetilde\Omega$, Eq.~\eqref{eq:surprisal} applies directly to
$L_\rho$ by independence. The positive exponential moment of
$F_Q-tS(Q)$ is bounded by that of $L_\rho-tS(Q)$. For the opposite
sign, Cauchy--Schwarz gives
\begin{align}
 \Tr\rho\,\ee^{-u(F_Q-tS(Q))}
 &\le\left[\Tr\rho\,\ee^{-2u(L_\rho-tS(Q))}
                \Tr\rho\,\ee^{2u(L_\rho-F_Q)}\right]^{1/2}
 \le\operatorname{poly}(t)\ee^{Ct\mathcal B u^2},\nonumber\\
 \log\Tr\rho\,\ee^{\pm u(F_Q-tS(Q))}
 &\le Ct\mathcal B u^2+O_{\rm fix}(\log(t+2)),
 \qquad 0\le u\le c/\sqrt{\mathcal B}.
 \label{eq:comp-moment}
\end{align}
Here $c$ is small enough for the moment at $2u$.

For the $C'$ marginal of $\ket\psi^{\otimes t}$ the sum of the
$t$ independent variables $-\log(p_i/z)$ differs from $tS'$ by
at most $t^{3/4}$ with probability tending to one, by Chebyshev's
inequality. The probability that $L_\rho-F_{C'}>t^{3/4}$ is at most
$\operatorname{poly}(t)\ee^{-t^{3/4}}$ by the multiplicity bound.
There are polynomially many labels, so one of them, $\lambda_t$,
has $\log d_{\lambda_t}=tS'+o(t)$ and its projector $P_{\lambda_t}^{C'}$ satisfies
$q_t=\norm{P_{\lambda_t}^{C'}\ket\psi^{\otimes t}}^2\ge1/\operatorname{poly}(t)$.
The maximally mixed marginal on $C'$ of the initial pair gives this
projector positive probability. Thus $0<\norm{\ket{\chi_t}}\le1$.
The projection leaves the original $t$ copies of the ground state
unchanged, which gives the last equality in Eq.~\eqref{eq:comp-norm}.
Since the auxiliary pair is symmetric under simultaneous permutations
of its copies, $\ket{\chi_t}$ has label $\lambda_t$ on both $C$ and
$C'$. Both labels are preserved by all the band operators by nesting.

Let $P_\Phi$ project onto $\ket\Phi_{XC}^{\otimes t}$ on the indicated
factors, and write $\ket{\xi_t}=(\ket\Phi_{XC}\ket\psi)^{\otimes t}$.
The projection commutes with permutations of the copies of $CXU$,
hence with each band operator and $\mathcal M$. It also commutes
with $P_{\lambda_t}^{C'}$. The contraction with the pair on $XC$ gives
\begin{align}
 {}_{XC}\!\bra\Phi\big(\ket{\widetilde\Omega}\ket\Phi_{CC'}\big)
 &=\frac1{d_*}\sum_{i\in E_*}\sqrt{p_i}\ket i_{C'}\ket{w_i}
   =\frac{\sqrt z}{d_*}\ket\psi,\qquad
 P_\Phi\ket{\chi_t}=\left(\frac{\sqrt z}{d_*}\right)^tP_{\lambda_t}^{C'}\ket{\xi_t},
 \nonumber\\
 \mathcal N_t^2
 &\ge\norm{P_\Phi\mathcal M^{-s}\ket{\chi_t}}^2
   =\left(\frac z{d_*^2}\right)^t
     \norm{\widetilde{\mathcal M}^{-s}P_{\lambda_t}^{C'}\ket{\xi_t}}^2 .
 \label{eq:comp-bell}
\end{align}
The tilde denotes restriction to the range of $P_\Phi$ in the joint
symmetric space. On this range $CXU$ carries the label of $U$, since
permutations act trivially on the repeated pair. By complementarity,
$C'R$ carries the label of $UM$. Therefore
\begin{align}
 \widetilde{\mathcal A}_{j,k}
 &=(W_{U,t}^{-1}W_{UM,t}^{-1}W_{M,t})^2,\qquad
 \log\widetilde{\mathcal A}_{j,k}
 =a(F_U+F_{UM}-F_M)+O_{\rm fix}(\log(t+2)).
 \label{eq:comp-after}
\end{align}
Thus the labels $U,UM,M$ reproduce the combination of entropies
in $I(U:XR)$ in Eq.~\eqref{eq:entropy-difference}. The remainder in Eq.~\eqref{eq:comp-after} is in operator norm.
The Schmidt truncation affects the state in which we evaluate the labels. Indeed, for every subsystem $Q$
of $UMR$ we have $\rho_Q=z\psi_Q+(1-z)\rho_{Q,\mathrm{rem}}$
after tracing out the Schmidt index, with the last term absent
if $z=1$. Hence $S(\psi_Q)\le S(Q)/z$ by concavity, and
$\psi_Q^{\otimes t}\le z^{-t}\rho_Q^{\otimes t}$. These two
comparisons give the coarse and sharp bounds, respectively.

To obtain the first upper bound, we can treat every band using the
same entropy cutoffs. For disjoint $Q,T$ the compatible labels obey
$|F_Q-F_T|\le F_{QT}\le F_Q+F_T$. Indeed, if $[\nu]$ occurs in
$[\lambda]\otimes[\mu]$, then $d_\nu\le d_\lambda d_\mu$, and
self-duality of the symmetric group representations gives the other
two inequalities. In particular for nested $Q,T$,
$F_Q\le F_T+t\log\dim\HH_{Q\triangle T}$.

For every member $T$ of the nested family of prefixes outside $X$
impose the spectral cutoff $F_T\le t(S(T)/z+1)$.
In $\ket{\xi_t}$ each failure probability is exponentially small
in $t$. Indeed $F_T\le-\log\psi_T^{\otimes t}$ on the support, and
the latter has the law of a sum of bounded independent variables with
mean at most $S(T)/z$ per copy. The cutoffs commute with each other
and with $P_{\lambda_t}^{C'}$. With finitely many prefixes their common projection
on $P_{\lambda_t}^{C'}\ket{\xi_t}$ thus has squared norm at least $q_t/2$ for
large $t$. Normalize it to $\ket\varphi$. For $Q=U,UM$ in any band,
the corresponding prefix $T$ is nested with $Q$ and satisfies
$1+\log\dim\HH_{Q\triangle T}\le B_{\rm exc}$.
Since the two labels commute, $\ket\varphi$ is in the spectral
subspace $F_Q\le t(B_{\rm sh}/z+B_{\rm exc})$. Only commutation
with the corresponding prefix is needed for this inference.

In a given leaf the labels in Eq.~\eqref{eq:comp-after} commute
across all bands. Dropping $-F_M$ and applying the vector inequality
for the geometric mean, we obtain
\begin{align*}
 \bra\varphi\widetilde{\mathcal M}\ket\varphi
 &\le\prod_j\left(\bra\varphi\prod_{k=1}^K
          \widetilde{\mathcal A}_{j,k}\ket\varphi\right)^{\pi_j}
 \le\operatorname{poly}(t)
     \exp\!\left[2taK(B_{\rm sh}/z+B_{\rm exc})\right],\\
 q_t/2
 &\le\big|\bra\varphi P_{\lambda_t}^{C'}\ket{\xi_t}\big|^2
 \le\bra\varphi\widetilde{\mathcal M}^{2s}\ket\varphi
       \norm{\widetilde{\mathcal M}^{-s}P_{\lambda_t}^{C'}\ket{\xi_t}}^2
 \le\left(\bra\varphi\widetilde{\mathcal M}\ket\varphi\right)^{2s}
        \left(\frac{d_*^2}z\right)^t\mathcal N_t^2 .
\end{align*}
The last inequality uses $2s\le1$ and Eq.~\eqref{eq:comp-bell}.
Taking logarithms gives the upper bound in Eq.~\eqref{eq:comp-rough}.

\Needspace{18\baselineskip}
For the sharper bound we retain the middle label $F_M$ and use
$\ket{\widehat\xi_t}=P_{\lambda_t}^{C'}\ket{\xi_t}/\sqrt{q_t}$ without the cutoffs.
The projector $P_{\lambda_t}^{C'}$ commutes with every restricted band operator.
By Eq.~\eqref{eq:comp-bell}, Jensen's inequality and
Eq.~\eqref{eq:means},
\begin{align*}
 &\mathcal L_t-2\log d_*+\log z\\
 &\quad\le -\frac{\log q_t}t
   -\frac1t\log\bra{\widehat\xi_t}\widetilde{\mathcal M}^{-2s}\ket{\widehat\xi_t}
 \le -\frac{\log q_t}t+\frac{2s}t\sum_{k=1}^K
   \bra{\widehat\xi_t}\log\widetilde{\mathcal M}_k\ket{\widehat\xi_t}\\
 &\quad\le -\frac{\log q_t}t+\frac{2s}t\sum_{k,j}\pi_j
      \log\bra{\widehat\xi_t}\widetilde{\mathcal A}_{j,k}\ket{\widehat\xi_t}
 \le \frac{2s}t\sum_{k,j}\pi_j
      \log\bra{\xi_t}\widetilde{\mathcal A}_{j,k}\ket{\xi_t}+o_t(1)\\
 &\quad\le\frac{2s}{3t}\sum_{k,j}\pi_j\log\!\left[
     \Tr(\psi_U^{\otimes t}\ee^{3aF_U})
     \Tr(\psi_{UM}^{\otimes t}\ee^{3aF_{UM}})
     \Tr(\psi_M^{\otimes t}\ee^{-3aF_M})\right]+o_t(1)\\
 &\quad\le\frac{2s}t\sum_{k,j}\pi_j
   \left\{ta\big[S(U)+S(UM)-S(M)\big]+Cta^2\mathcal B+t|\log z|\right\}+o_t(1)\\
 &\quad=2sW\left[\av{I(U:XR)}+Ca\mathcal B+\frac{|\log z|}a\right]+o_t(1).
\end{align*}
In passing to the leaves we used concavity of the logarithm and
then removed the projection on $C'$ at a cost of at most
$-\log q_t=O_{\rm fix}(\log(t+2))$ per logarithm. The three
traces follow by H\"older's inequality for the joint spectral measure
in Eq.~\eqref{eq:comp-after}. Replacing each marginal by its upper
bound $z^{-t}\rho_Q^{\otimes t}$ and applying Eq.~\eqref{eq:comp-moment}
at $3a$ gives the upper bound in Eq.~\eqref{eq:comp-sharp}.

The lower bounds use the two auxiliary labels retained by
$\ket{v_t}$. Work in the joint symmetric space with both labels
fixed to $\lambda_t$. Let $Q_i=I-\ket{\widetilde\Omega}
\bra{\widetilde\Omega}$ on the original system of copy $i$ and
$\Pi$ be the spectral projector of $\sum_i Q_i$ on $[0,\tau t]$.
The sum preserves this space by permutation invariance. The gap gives
\begin{align}
 \overline{\widetilde H}-\widetilde E_0 I
 \ge\frac{\widetilde\Delta}t\sum_{i=1}^t Q_i
 \ge \tau\widetilde\Delta(I-\Pi),\qquad
 \bra{v_t}(I-\Pi)\ket{v_t}\le\min\{1,E/\tau\}.
 \label{eq:comp-energy}
\end{align}
To use this estimate we need a lower bound on every band operator
in terms of the same $\Pi$. We obtain it by estimating the inverse
on $\operatorname{ran}\Pi$.

A unit vector $\ket u$ in this range has orthogonal components
$\ket{u_J}=\prod_{i\in J}Q_i\prod_{i\notin J}(I-Q_i)\ket u$
with $m_J=|J|\le\tau t$. On $J^c$ the original systems factor as
$\ket{\widetilde\Omega}^{\otimes(t-m_J)}$.
Each component keeps both auxiliary labels on the full set of copies
and is invariant under simultaneous permutations within $J$ and
within $J^c$ separately. To evaluate the inverse on these components
we extend the band operator to the full tensor power by its formula
on the disjoint parts $A,M,B$.

For any subsystem $Q$, write $F_Q^J,F_Q^{J^c}$ for the two
logarithms of Specht dimensions upon restriction to the subgroups,
using zero on an empty group. They commute with $F_Q$ by centrality.
An irreducible subspace for the product subgroup is contained in
the original irreducible module, and its translates by representatives
of the subgroup cosets span that module. Hence
\begin{align*}
 F_Q^J+F_Q^{J^c}\le F_Q\le F_Q^J+F_Q^{J^c}+\log\binom{t}{m_J}.
\end{align*}
Applying this to the three commuting labels and setting
$G=F_A+F_B-F_M$ gives
\begin{align*}
 \mathcal A_{j,k}^{-1}
 &\le\operatorname{poly}(t)\exp[-a(F_A+F_B-F_M)]
 \le\operatorname{poly}(t)\binom{t}{m_J}^{a}
                     \ee^{-aG^J}\ee^{-aG^{J^c}},\\
 F_C^{J^c}, F_{C'}^{J^c}
 &\ge\log d_{\lambda_t}-m_J\log d_*-\log\binom{t}{m_J}
 = tS'-m_J\log d_*-\log\binom{t}{m_J}-o(t)
 \quad\text{on }\ket{u_J}.
\end{align*}
The second line follows from the dimension $d_*^{m_J}$ of
either auxiliary system on $J$. By symmetry on $J$, the label of
$M$ there coincides with that of $AB$, so $G^J$ is nonnegative
on the spectral support of $\ket{u_J}$. This allows us to drop
$\ee^{-aG^J}$ in the expectation since $G^{J^c}$ acts on the
remaining copies.

On $J^c$ suppress the superscript and put $Q=XU$. Separating each
auxiliary label from the physical label on its side yields
\begin{align*}
 G^{J^c}
 &= F_{QC}+F_{RC'}-F_M
  = F_Q+F_R-F_M+F_C+F_{C'}-D_C-D_{C'},\\
 D_C&=F_Q+F_C-F_{QC},\qquad
 D_{C'}=F_R+F_{C'}-F_{RC'}.
\end{align*}
All the terms commute, and $D_C,D_{C'}\ge0$. The marginal on $QC$
of the normalized component is a product of
$\rho_Q^{\otimes(t-m_J)}$ and a permutation invariant state on the
auxiliary copies. Conditional on their labels $\lambda,\mu$, the
two Specht factors are independently maximally mixed. If
$m_{\lambda\mu}^{\nu}$ is the multiplicity of $[\nu]$ in
$[\lambda]\otimes[\mu]$ under diagonal permutations, then
\begin{align*}
 \Pr(\nu\mid\lambda,\mu)
 &= m_{\lambda\mu}^{\nu}\frac{d_\nu}{d_\lambda d_\mu},\qquad
 \E\big[\ee^{uD_C}\mid\lambda,\mu\big]
 =\sum_\nu m_{\lambda\mu}^{\nu}
    \left(\frac{d_\nu}{d_\lambda d_\mu}\right)^{1-u}
 \le\sum_\nu m_{\lambda\mu}^{\nu}\le\operatorname{poly}(t),
 \quad 0\le u\le1.
\end{align*}
Indeed $[\lambda]\otimes[\mu]$ embeds into the tensor power of
$QC$ by choosing a vector in each multiplicity space. Thus the
multiplicities in the sum are bounded by the corresponding
Schur--Weyl multiplicities on $QC$. The same estimate holds for
$D_{C'}$ on $RC'$.

The physical copies on $J^c$ are symmetric, so
$F_Q+F_R-F_M\ge0$ on their spectral support by complementarity.
This spectral projection commutes with $D_C$ and $D_{C'}$.
Consequently, in the expectation $\av{\cdot}_J$ of the normalized
component, the contribution of these physical labels can be
discarded for the coarse bound, leaving
$\av{\ee^{a(D_C+D_{C'})}}_J
 \le\av{\ee^{2aD_C}}_J^{1/2}\av{\ee^{2aD_{C'}}}_J^{1/2}
 \le\operatorname{poly}(t)$.
For the sharper bound, retaining all three labels and applying
Eq.~\eqref{eq:comp-moment} to the ground state copies gives
\begin{align*}
 &\log\av{\exp[-a(F_Q+F_R-F_M)+a(D_C+D_{C'})]}_J\\
 &\quad\le\frac15\log\!\left[
    \av{\ee^{-5aF_Q}}_J\av{\ee^{-5aF_R}}_J\av{\ee^{5aF_M}}_J
    \av{\ee^{5aD_C}}_J\av{\ee^{5aD_{C'}}}_J\right]\\
 &\quad\le -(t-m_J)a\big[S(XU)+S(R)-S(M)\big]
            +Cta^2\mathcal B+O_{\rm fix}(\log(t+2)).
\end{align*}
Here $5a\le1$ and $5a\sqrt{\mathcal B}\le c$ suffice.
Restoring both auxiliary labels, we obtain
\begin{align*}
 \log\frac{\bra{u_J}\mathcal A_{j,k}^{-1}\ket{u_J}}
              {\norm{\ket{u_J}}^2}
 &\le -2taS'-(t-m_J)aG_1(j,k)+2am_J\log d_*
       +3a\log\binom{t}{m_J}+Cta^2\mathcal B+o(t)
\end{align*}
for every nonzero component. The coarse estimate omits both
$G_1$ and $a^2\mathcal B$.

The sum over different sets of excited copies is coherent. There
are at most $(t+1)\ee^{t h_2(\tau)}$ terms, and $G_1\ge0$ by
subadditivity. Using $\sum_J\norm{\ket{u_J}}^2=1$ gives
\begin{align}
 \norm{\mathcal A_{j,k}^{-1/2}\ket u}^2
 &\le (t+1)\ee^{t h_2(\tau)}
       \sum_J\norm{\mathcal A_{j,k}^{-1/2}\ket{u_J}}^2
 \le \ee^{-taL_{j,k}+o(t)},\nonumber\\
 L_{j,k}
 &=2S'+(1-\tau)G_1(j,k)
       -C\left(\tau\log d_*+\frac{h_2(\tau)}a+a\mathcal B\right).
 \label{eq:comp-inverse}
\end{align}
In the coarse version we drop $G_1$ and $a\mathcal B$.
To recover an operator lower bound from Eq.~\eqref{eq:comp-inverse}
we can test on any vector $\ket y$ of the space under consideration.
Inserting the inverse next to $\Pi$ gives
\begin{align*}
 \bra y\Pi\ket y
 &=\norm{\Pi\mathcal A_{j,k}^{-1/2}\mathcal A_{j,k}^{1/2}\ket y}^2
 \le\op{\Pi\mathcal A_{j,k}^{-1/2}}^2\bra y\mathcal A_{j,k}\ket y\\
 &=\op{\Pi\mathcal A_{j,k}^{-1}\Pi}\bra y\mathcal A_{j,k}\ket y
 =\sup_{\substack{u\in\operatorname{ran}\Pi\\\norm u=1}}
      \bra u\mathcal A_{j,k}^{-1}\ket u\,\bra y\mathcal A_{j,k}\ket y\\
 &\le \ee^{-taL_{j,k}+o(t)}\bra y\mathcal A_{j,k}\ket y .
\end{align*}
Equivalently, for $D>0$ and an orthogonal projection $P_0$,
$D\ge cP_0$ if and only if
$\op{P_0 D^{-1}P_0}\le c^{-1}$ for $c>0$, by conjugation with
$D^{-1/2}$. Thus $\mathcal A_{j,k}\ge\ee^{taL_{j,k}-o(t)}\Pi$.
The same projection
works for every band, including operators that mix excitation sectors.

To pass to the logarithm we also need a positive lower bound on
the complementary subspace. On the joint symmetric space
$F_M=F_{AB}\le F_A+F_B$, so $\mathcal A_{j,k}\ge 2b_t I$
for a common $b_t$ with $|\log b_t|=O_{\rm fix}(\log(t+2))$.
Averaging the two lower bounds and using monotonicity of the
geometric mean on each band gives
\begin{align*}
 \mathcal A_{j,k}
 &\ge b_t(I-\Pi)+\left(b_t+\tfrac12\ee^{taL_{j,k}-o(t)}\right)\Pi,
 \qquad
 \mathcal M_k\ge b_t(I-\Pi)+\ee^{\ell_k}\Pi,\\
 \ell_k
 &=\sum_j\pi_j\log\!\left(b_t+\tfrac12\ee^{taL_{j,k}-o(t)}\right)
 \ge ta\sum_j\pi_j L_{j,k}-o(t),\qquad
 0\le\ell_k-\log b_t\le ta\max_j(L_{j,k})_++o(t).
\end{align*}
Here the scalar mean on each subspace follows because every
comparison operator is a function of $\Pi$. We can now estimate the
same logarithm as in the Bell projection argument, this time in
$\ket{v_t}$. Since $\mathcal N_t^2\bra{v_t}\mathcal M^{2s}
\ket{v_t}=\norm{\ket{\chi_t}}^2\le1$, Jensen's inequality,
operator monotonicity of the logarithm and Eq.~\eqref{eq:comp-energy}
give
\begin{align*}
 \mathcal L_t
 &=\frac1t\log\frac{\bra{v_t}\mathcal M^{2s}\ket{v_t}}{\norm{\ket{\chi_t}}^2}
 \ge\frac1t\log\bra{v_t}\mathcal M^{2s}\ket{v_t}
 \ge\frac{2s}t\sum_{k=1}^K\bra{v_t}\log\mathcal M_k\ket{v_t}\\
 &\ge\frac{2s}t\sum_{k=1}^K
 \bra{v_t}\big[(\log b_t)(I-\Pi)+\ell_k\Pi\big]\ket{v_t}
 =\frac{2s}t\sum_{k=1}^K
  \left[\ell_k-(\ell_k-\log b_t)\bra{v_t}(I-\Pi)\ket{v_t}\right]\\
 &\ge 2sa\sum_{k=1}^K\left[\sum_j\pi_j L_{j,k}
            -\frac E\tau\max_j(L_{j,k})_+\right]-o_t(1)\\
 &\ge 2sW\left[\av{L_{j,k}}-\frac E\tau
           \left(2S'+\max_{j,k}G_1(j,k)\right)\right]-o_t(1)\\
 &\ge 2sW\left[2S'+(1-\tau)\av{I(XU:R)}
   -C\left(\tau\log d_*+\frac{h_2(\tau)}a+a\mathcal B\right)
   -\frac E\tau\left(2S'+\max_{j,k}G_1(j,k)\right)\right]-o_t(1).
\end{align*}
In the last line we inserted Eq.~\eqref{eq:comp-inverse} and used
$(L_{j,k})_+\le 2S'+G_1(j,k)$. Its coarse version with
$(L_{j,k})_+\le 2S'$ gives the lower bound in Eq.~\eqref{eq:comp-rough}.
All remainders are uniform in the interpolation parameter since we
can take the maximum over the finite set of partitions before
averaging with the weights $\pi_j$.
\end{proof}

\Needspace{15\baselineskip}
\subsection{Energy and mutual information across a boundary}
\label{sec:energy-boundary}

The Bell projection compares $I(XU:R)$ and $I(U:XR)$ at the
expense of the excitation energy $E$ of $\ket{v_t}$. To make this
cost small, we follow $\mathcal L_t$ as the boundaries advance.
For a local interaction split by a cut, moving the cut past the
interaction increases the mutual information between its two sides.
The same conditional mutual information bounds the energy
contributed by the interaction. Summing the increases will select
a round and an interpolation parameter at which we can use
both estimates in Eq.~\eqref{eq:comp-sharp} with the same
distribution of cuts. Throughout this section we work on the
full symmetric subspace of the complete copies.

\begin{figure}[!htbp]
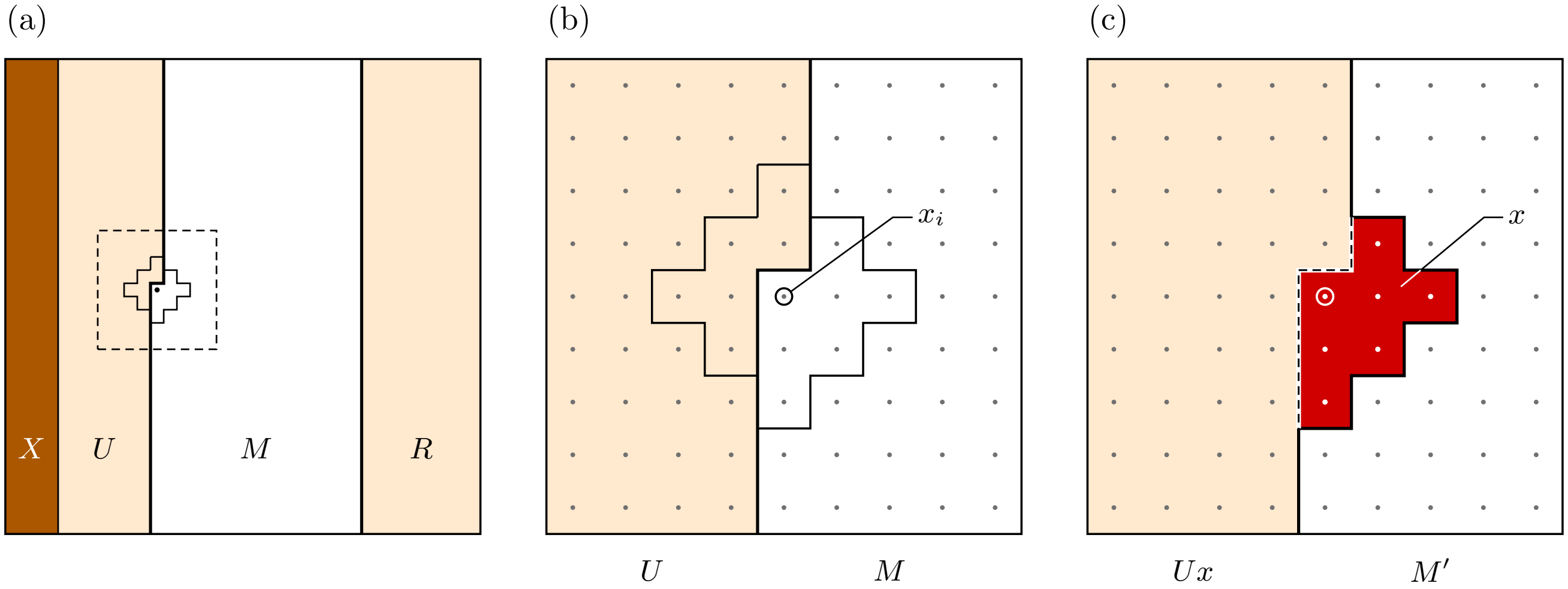

\centering
\SMDrawingMove
\caption{\textbf{Moving the boundary past a local interaction.}
(a) The near side $XU$ has advanced partway into a layer of $M$ while the far side $R$ stays fixed.
Dark orange marks $X$, pale orange marks $U$ and $R$, and $M$ is unshaded.
(b) In the enlarged window, six of the thirteen sites in the graph ball of radius two about $x_i$ already lie in $U$.
(c) The seven white dots in the red region form $x$, the intersection of the ball with $M$.
Moving them into $U$ leaves $M'=M\setminus x$. The dashed line marks the old cut.
Including the auxiliary systems $C$ and $C'$ (not shown) gives $A=CXU$ and $B=C'R$.
The mutual information increases by $I_\theta(x:B\mid A)$ [Eq.~\eqref{eq:met-eta}].}
\label{fig:boundary-move}
\end{figure}

Consider the move in Fig.~\ref{fig:boundary-move}, with $A=CXU$ and $B=C'R$.
Moving $x$ from $M$ to $A$ leaves $M'=M\setminus x$
between $Ax$ and $B$. For a pure state $\ket\theta$ on $AxM'B$,
the entropy combination in the weight of a cut is the mutual
information between its two sides. Its increase is
\begin{align}
 I_\theta(Ax:B)-I_\theta(A:B)
 &=S_\theta(Ax)-S_\theta(A)+S_\theta(xM')-S_\theta(M')\nonumber\\
 &=S_\theta(x\mid A)+S_\theta(x\mid M')
 =I_\theta(x:B\mid A)=I_\theta(x:B\mid M')=:\eta_\theta .
 \label{eq:met-eta}
\end{align}
We show that this same increase controls the change of weight and
the effect of conjugating a local interaction across the cut.
The two conditional entropies will enter on opposite boundaries of
a strip, while the last expression for $\eta_\theta$ will enter as
a loss of relative entropy under the partial trace over $B$.

On $t$ copies we must allow for states entangled among the copies.
Write $\Pi_t$ for the symmetric projector, $D_t=\Tr\Pi_t$ and
$P_{\theta,t}=\ket{\theta^{\otimes t}}\bra{\theta^{\otimes t}}$.
For a density operator $\sigma$ supported on this subspace,
$d\mu_\sigma(\theta)=D_t\Tr(\sigma P_{\theta,t})\,d\theta$ is a
probability measure associated with the coherent states
$\ket{\theta}^{\otimes t}$ by the identity
$D_t\int P_{\theta,t}\,d\theta=\Pi_t$~\cite{CKR,Harrow}.
Here $d\theta$ is Haar probability on the unit sphere of one
complete copy, including the auxiliary systems. The vectors
$\ket\theta$ range over all pure states of this system. A bound
uniform in these vectors will allow us to use the distribution
induced by the derivative of the geometric mean, even when the
weighted state correlates the copies.

\Needspace{18\baselineskip}
\begin{lemma}\label{lem:met}
Write $\mathcal A=\mathcal A(A,xM',B)$,
$\mathcal A'=\mathcal A(Ax,M',B)$ and
$C_x=\mathcal A^{-1/2}\mathcal A'\mathcal A^{-1/2}$.
If $\beta_0\ge\log(\ee\dim\HH_x)$ and $a\beta_0$ is sufficiently small, then
for every unit vector $\ket\theta$ on $AxM'B$,
\begin{align}
 C_x &\ge \frac{1}{\operatorname{poly}(t)}
       \exp\!\left[ta\big(\eta_\theta-Ca^{1/4}\beta_0^2\big)\right]
       P_{\theta,t}.
 \label{eq:met-m1}
\end{align}
Suppose $0\le h\le I$ acts on $A_0x$ with $A_0\subseteq A$ and
$\log(\ee\dim\HH_{A_0x})\le\beta_0$.
Put $\bar h=t^{-1}\sum_{i=1}^t h^{(i)}$ and
$O=\mathcal A^{-1/2}\bar h\,\mathcal A^{1/2}$ on the symmetric subspace.
Conjugation can destroy positivity. In the polar decomposition
$O=V_O|O|$, the resulting deviation is measured by
$(I-V_O)|O|(I-V_O)^\dagger=|O|+|O^\dagger|-O-O^\dagger$,
which vanishes for $O\ge0$. For every density operator $\sigma$
on that space,
\begin{align}
 \Tr\!\left[\sigma\big(|O|+|O^\dagger|-O-O^\dagger\big)\right]
 &\le Ca^2\beta_0^4\int \eta_\theta^{1/8}\,d\mu_\sigma(\theta)+o_t(1).
 \label{eq:met-m2}
\end{align}
The polynomial is uniform in $\theta$ and the remainder uniform in
$\sigma$ at fixed single-copy data and $a$. The constant $C$ is
universal. Interchanging $A$ and $B$ gives the bounds for a displacement
towards $B$.
\end{lemma}

\begin{proof}
There are two different uses of the weights in Eq.~\eqref{eq:central-w}.
A positive integral representation allows us to compare the two
partitions on $\ket{\theta}^{\otimes t}$. For a local interaction
we will single out the copy on which it acts, so that only ratios
of successive weights occur.

Write $\rho_Q$ for the marginal of $\ket\theta$ on $Q$,
$\widehat\rho_Q=\rho_Q+\Pi_{\ker\rho_Q}$, and set $\alpha=a/2$.
Powers of a density operator without a hat are taken on its support
and set to zero on the kernel, also for exponent zero. For
subnormalized density operators $\sigma_{Ax},\tau_{xM'}$ we first show
\begin{align}
 \norm{\sigma_{Ax}^{\alpha}\widehat\rho_A^{-\alpha}
             \tau_{xM'}^{\alpha}\widehat\rho_{M'}^{-\alpha}\ket\theta}
 &\le\exp\!\left[-a\eta_\theta/2+Ca^{5/4}\beta_0^2\right].
 \label{eq:met-m0}
\end{align}
The two positive powers overlap on $x$. To recover the two conditional
entropies in Eq.~\eqref{eq:met-eta}, we separate the powers on the
two boundaries of a complex strip.

Let $\rho=\rho_{xM'}$, $Q=I_x\otimes\widehat\rho_{M'}$ and
$d_x=\dim\HH_x$. In their respective eigenbases, give
$L=\log p_i-\log q_j$ probability $p_i|\langle i|j'\rangle|^2$,
where $p_i>0$ and $q_j>0$ are the corresponding eigenvalues.
Positivity in $x$ blocks gives
$\langle v|\rho|v\rangle\le
(\sum_i\sqrt{\langle v_i|\rho_{ii}|v_i\rangle})^2
\le d_x\sum_i\langle v_i|\rho_{M'}|v_i\rangle$
for $\ket v=\sum_i\ket i_x\ket{v_i}$. Thus
$\rho\le d_x I_x\otimes\rho_{M'}$, giving both the support inclusion
and $\rho^{1/2}Q^{-1}\rho^{1/2}\le d_x I$. It follows that
\begin{align*}
 \E L&=\Tr\rho(\log\rho-\log Q)=-S_\theta(x\mid M'),&
 \E\ee^L&=\Tr\rho^2Q^{-1}\le d_x,&
 \E\ee^{-L}&=\Tr\Pi_{\supp\rho}Q\le d_x .
\end{align*}
Integrating $\Pr(|L|>v)\le 2d_x\ee^{-v}$ above $2\beta_0$ gives
$\E[L^2\ee^{|uL|}]\le C\beta_0^2$ for $|u|\beta_0\le c$.
For $K=Q^{-a}\rho Q^{-a}$ and $r'=(1-2a)^{-1}$, Schatten
interpolation of $\rho^{z/2}Q^{-az}$ between the operator norm
at $\operatorname{Re}z=0$ and the Hilbert--Schmidt norm at
$\operatorname{Re}z=r'$ now yields
\begin{align}
 \log\norm K_{r'}
 &=2\log\norm{\rho^{1/2}Q^{-a}}_{2r'}
 \le \frac{1}{r'}\log\Tr(\rho^{r'}Q^{-2ar'})
 = \frac{1}{r'}\log\E\ee^{(r'-1)L}\nonumber\\
 &\le \frac{r'-1}{r'}\E L+C(r'-1)^2\beta_0^2
 \le -2aS_\theta(x\mid M')+Ca^2\beta_0^2 .
 \label{eq:met-schatten}
\end{align}
Here $r'-1=2ar'$ and we used Taylor's bound with the above second moment.

Initially take $\sigma=\sigma_{Ax}$ and $\tau=\tau_{xM'}$ faithful
and normalized. For $0\le\operatorname{Re}z\le1$ interpolate
between the two orders of taking conditional entropies. Write
$\tau_u=Q^{-\ii au}\tau Q^{\ii au}$ for real $u$. Unitarity of
the first two factors at $z=\ii u$ and H\"older's inequality give
\begin{align*}
 G(z)&=\sigma^{az}\widehat\rho_A^{-az}\tau^{a(1-z)}Q^{-a(1-z)}\ket\theta,\\
 \norm{G(\ii u)}^2
 &=\norm{\tau_u^a Q^{-a}\ket\theta}^2
 =\Tr(\tau_u^{2a}K)\le\norm K_{r'}
 \le\exp[-2aS_\theta(x\mid M')+2C_0a^2\beta_0^2].
\end{align*}
The difference $\lambda(u)=-aS_\theta(x\mid M')+C_0a^2\beta_0^2
-\log\norm{G(\ii u)}\ge0$ controls the change in the input vector
on the opposite boundary. Indeed, for $\xi=K^{r'}/\Tr K^{r'}$,
\begin{align*}
 \Tr\tau_u^{2a}\xi^{1-2a}
 &=\norm{G(\ii u)}^2/\norm K_{r'}\ge\ee^{-2\lambda(u)},\\
 \Tr\rho^{2a}\xi^{1-2a}
 &=\norm{\rho^aQ^{-a}\ket\theta}^2/\norm K_{r'}
 \ge\frac{|\Tr\rho^{1+a}Q^{-a}|^2}{\norm K_{r'}}
 =\frac{(\E\ee^{aL})^2}{\norm K_{r'}}\ge\ee^{-2C_0a^2\beta_0^2}.
\end{align*}
Expansion in the two eigenbases and H\"older's inequality show that
$1-\Tr\rho^v\xi^{1-v}$ is concave and nonnegative on $[0,1]$.
Using $2a\le1/2$ therefore gives
$\norm{\sqrt\rho-\sqrt\xi}_2^2
\le (1-\Tr\rho^{2a}\xi^{1-2a})/(2a)\le Ca\beta_0^2$.

The input to the $Ax$ factors at $1+\ii u$ is
$\ket{\theta_u}=\tau^{-\ii au}Q^{\ii au}\ket\theta
=Q^{\ii au}\tau_u^{-\ii au}\ket\theta$.
To control the phases with no spectral lower bound, take
$J=\log(q/p)$ with probability $p|\langle p|q\rangle|^2$ in
eigenbases of $\xi$ and $\tau_u$, respectively. Then
$\E\ee^J\le1$ and $\E\ee^{2aJ}\ge\ee^{-2\lambda(u)}$.
On $J>0$ we use $\ee^{2aJ}-1\le2a(\ee^J-1)$, whence
\begin{align*}
 \E\big[(1-\ee^{2aJ})\mathbf1_{J\le0}\big]
 &\le1-\ee^{-2\lambda(u)}+\E\big[(\ee^{2aJ}-1)\mathbf1_{J>0}\big]
 \le 2\lambda(u)+2a,\\
 \norm{(\tau_u^{-\ii au}-\widehat\xi^{-\ii au})\sqrt\xi}_2^2
 &=\E|1-\ee^{-\ii auJ}|^2
 \le C(1+u^2)\E\big[(1-\ee^{2aJ})\mathbf1_{J\le0}\big]
       +Ca^2u^2\E\ee^J .
\end{align*}
To compare the phases of $\xi$ and $\rho$, we use
$|v^{\ii w}-1|\le C(1+|w|)|\sqrt v-1|$ for $v>0$
and the bound two at a zero eigenvalue. Expanding in the respective
eigenbases, we obtain
\begin{align}
 &\norm{\ket{\theta_u}-\ket\theta}
 =\norm{(\tau_u^{-\ii au}-Q^{-\ii au})\sqrt\rho}_2\nonumber\\
 &\quad\le \norm{(\tau_u^{-\ii au}-\widehat\xi^{-\ii au})\sqrt\xi}_2
       +2\norm{\sqrt\xi-\sqrt\rho}_2
       +\norm{(\widehat\xi^{-\ii au}-\widehat\rho^{-\ii au})\sqrt\rho}_2
       +a|u|\sqrt{\E L^2}\nonumber\\
 &\quad\le C(1+|u|)\big(\sqrt{\lambda(u)}+\sqrt a\,\beta_0\big).
 \label{eq:met-input}
\end{align}
On the opposite boundary the unitary acting on $xM'$ leaves the
$A$ marginal unchanged. With $\sigma_u=\widehat\rho_A^{\ii au}
\sigma\widehat\rho_A^{-\ii au}$, moving the $A$ phase to the left
and applying Eq.~\eqref{eq:met-schatten} on $Ax$ gives
\begin{align*}
 \norm{G(1+\ii u)}^2
 &=\norm{\sigma_u^a\widehat\rho_A^{-a}\ket{\theta_u}}^2
 =\Tr\!\left[\sigma_u^{2a}\widehat\rho_A^{-a}
                    (\theta_u)_{Ax}\widehat\rho_A^{-a}\right]\\
 &\le\norm{\sigma_u^{2a}}_{1/(2a)}
     \norm{\widehat\rho_A^{-a}(\theta_u)_{Ax}\widehat\rho_A^{-a}}_{r'}
 =\norm{\widehat\rho_A^{-a}(\theta_u)_{Ax}\widehat\rho_A^{-a}}_{r'}\\
 &\le\left[\Tr\!\left((\theta_u)_{Ax}^{r'}\widehat\rho_A^{-2ar'}\right)\right]^{1/r'}
 \le\exp\!\left[-2aS_{\theta_u}(x\mid A)+Ca^2\beta_0^2\right].
\end{align*}
At $\epsilon=\dt((\theta_u)_{Ax},\rho_{Ax})\le
\norm{\ket{\theta_u}-\ket\theta}$, Winter's continuity bound~\cite{Winter}
gives $|S_{\theta_u}(x\mid A)-S_\theta(x\mid A)|
\le2\epsilon\log d_x+(1+\epsilon)h_2(\epsilon/(1+\epsilon))
\le C\beta_0\sqrt\epsilon$.
Combining the two boundaries at equal $u$ gives
\begin{align*}
 &\log\norm{G(\ii u)}+\log\norm{G(1+\ii u)}\\
 &\quad\le -a\eta_\theta+Ca^2\beta_0^2-\lambda(u)
       +Ca\beta_0\sqrt{1+|u|}\big[\lambda(u)^{1/4}
                                 +a^{1/4}\sqrt{\beta_0}\big]\\
 &\quad\le -a\eta_\theta+Ca^2\beta_0^2
          +C\big(a\beta_0\sqrt{1+|u|}\big)^{4/3}
          +Ca^{5/4}\beta_0^{3/2}\sqrt{1+|u|}.
\end{align*}
The last line follows by maximizing over $\lambda(u)\ge0$.
At the midpoint of the strip both boundaries carry the same
harmonic measure, of mass $1/2$. Since $G$ is bounded and analytic
in the open strip and continuous up to the boundary, the
Stein--Hirschman interpolation inequality~\cite{SBT} gives
\begin{align*}
 \log\norm{G(1/2)}
 &\le\int_{\mathbb R}
 \frac{\log\norm{G(\ii u)}+\log\norm{G(1+\ii u)}}{2\cosh(\pi u)}\,du
 \le -\tfrac a2\eta_\theta+Ca^{5/4}\beta_0^2 .
\end{align*}
This is Eq.~\eqref{eq:met-m0} since $\alpha=a/2$.
Continuity of the positive powers and
homogeneity extend the result to all subnormalized states.

To apply Eq.~\eqref{eq:met-m0} on $t$ copies we derive the positive
integral for $W_{Q,t}$. In this calculation let $m_0=d_{\rm tot}$,
$l_i=\lambda_i+m_0-i$, $c_\alpha=m_0+(1+\alpha)\binom{m_0}{2}$
and $\Delta(s)=\prod_{i<j}(s_i-s_j)$. Choose a density operator
$\zeta$ in dimension $m_0$ with Haar distributed eigenbasis and
eigenvalues $s$ of density proportional to
$\Delta(s)\Delta(s^\alpha)$ on the unit simplex. The density is
nonnegative since raising to $\alpha$ preserves the ordering.
In dimension one take the point mass at $1$.
The average of $(\zeta^\alpha)^{\otimes t}$ commutes with all
permutations and every tensor power of a unitary. Its eigenvalue in the $\lambda$
block is the average of the Weyl character $\chi_\lambda(s^\alpha)$
divided by the dimension $\chi_\lambda(1,\ldots,1)$.
The denominator of the character cancels one Vandermonde determinant.
Expanding the remaining two determinants and applying the Dirichlet
integral gives
\begin{align}
 &\int\chi_\lambda(s^\alpha)\Delta(s)\Delta(s^\alpha)\,ds
 =\int\det[s_i^{m_0-j}]_{ij}\det[s_i^{\alpha l_j}]_{ij}\,ds\nonumber\\
 &\quad=\frac{m_0!}{\Gamma(c_\alpha+\alpha t)}
                 \det[\Gamma(1+\alpha l_i+m_0-j)]_{ij}
 =\frac{m_0!\,\alpha^{\binom{m_0}{2}}\Delta(l)}
              {\Gamma(c_\alpha+\alpha t)}\prod_{i=1}^{m_0}\Gamma(1+\alpha l_i).
 \label{eq:met-int}
\end{align}
After extracting $\Gamma(1+\alpha l_i)$ from row $i$, column $j$
is a monic polynomial of degree $m_0-j$ in $\alpha l_i$.
Dividing by $\prod_{i<j}(l_i-l_j)/(j-i)$ and normalizing with the
empty diagram gives the weight in Eq.~\eqref{eq:central-w}.
For an isometry $E_Q:\HH_Q\to\mathbb C^{m_0}$, compression by
$E_Q^{\otimes t}$ preserves every permutation, hence the same
central function of the label. By the min--max principle
$\sigma=(E_Q^\dagger\zeta^\alpha E_Q)^{1/\alpha}$ has trace at
most one. With its distribution $d\nu_Q$ this proves
$W_{Q,t}=\int(\sigma^\alpha)^{\otimes t}\,d\nu_Q(\sigma)$.

Suppress $t$ on the weights. For $Q=A,M'$ the operator
$T_Q=W_Q^{-1}(\rho_Q^\alpha)^{\otimes t}$ has norm at most
$\operatorname{poly}(t)$, uniformly in $\ket\theta$.
Indeed, on label $\lambda$ each eigenvalue of $\rho_Q^{\otimes t}$
is repeated at least $d_\lambda$ times and hence is at most
$d_\lambda^{-1}$, cancelling the factor $d_\lambda^\alpha$
of $W_Q^{-1}$ up to polynomial accuracy.
Both $T_A$ and $T_{M'}$ commute with $W_{Ax}$ and $W_{xM'}$ by nesting
or disjointness, since the identical tensor powers also commute with
simultaneous permutations on the larger subsystem. In the inverse
quadratic form the factor on $B$ cancels. Keeping the order of the
two overlapping weights and using the support projections on $A,M'$,
we find
\begin{align}
 \bra{\theta^{\otimes t}} C_x^{-1}\ket{\theta^{\otimes t}}
 &=\norm{(\mathcal A')^{-1/2}\mathcal A^{1/2}\ket{\theta^{\otimes t}}}^2
 =\norm{W_{Ax}W_{xM'}W_A^{-1}W_{M'}^{-1}\ket{\theta^{\otimes t}}}^2\nonumber\\
 &=\norm{T_AT_{M'}W_{Ax}W_{xM'}
        (\widehat\rho_A^{-\alpha}\widehat\rho_{M'}^{-\alpha})^{\otimes t}
        \ket{\theta^{\otimes t}}}^2\nonumber\\
 &\le\operatorname{poly}(t)\left[\iint
    \norm{(\sigma_{Ax}^\alpha\widehat\rho_A^{-\alpha}
           \tau_{xM'}^\alpha\widehat\rho_{M'}^{-\alpha}\ket\theta)^{\otimes t}}
                 d\nu_{Ax}(\sigma)\,d\nu_{xM'}(\tau)\right]^2\nonumber\\
 &\le\operatorname{poly}(t)\sup_{\sigma,\tau}
   \norm{\sigma_{Ax}^\alpha\widehat\rho_A^{-\alpha}
          \tau_{xM'}^\alpha\widehat\rho_{M'}^{-\alpha}\ket\theta}^{2t}
 \le\operatorname{poly}(t)\,\ee^{-ta\eta_\theta+Cta^{5/4}\beta_0^2}.
 \label{eq:met-inv}
\end{align}
We have used the triangle inequality inside the two integrals and
Eq.~\eqref{eq:met-m0}. By the same compression argument as after
Eq.~\eqref{eq:comp-inverse}, the reciprocal of this quadratic form is
the largest $b$ for which $C_x\ge bP_{\theta,t}$. This proves
Eq.~\eqref{eq:met-m1}.

For the local interaction, distinguish the copy carrying $h$ from
the other $t-1$ copies. The ratios of the two weights on $t$ and
$t-1$ copies will supply powers of the marginals on $A$ and $M$.
The polar decomposition before Eq.~\eqref{eq:met-m2} suggests the
scalar quantity $|f|-\operatorname{Re}f$. We shall prove that
\begin{align*}
 \Tr\!\left[\sigma\big(|O|+|O^\dagger|-O-O^\dagger\big)\right]
 &=2\int\!\big[|f_\theta(\alpha)|-\operatorname{Re}f_\theta(\alpha)\big]\,
                  d\mu_\sigma(\theta)+o_t(1),
\end{align*}
uniformly in $\sigma$. We first estimate the integrand on one copy,
\begin{align}
 f_\theta(z)&=\bra\theta\rho_A^z\rho_M^{-z} h
                         \rho_A^{-z}\rho_M^z\ket\theta,
 & |f_\theta(\alpha)|-\operatorname{Re}f_\theta(\alpha)
 &\le Ca^2\beta_0^4\eta_\theta^{1/8}.
 \label{eq:met-skew}
\end{align}
We will then derive the integral from the moments of $O,O^\dagger$.

For the scalar estimate, let $\rho=\rho_{xM'B}$,
$\omega=(I_x/d_x)\otimes\rho_{M'B}$, $\rho'=\Tr_B\rho$ and
$\omega'=\Tr_B\omega$. The last equality of Eq.~\eqref{eq:met-eta}
identifies $\eta_\theta$ with $D(\rho\Vert\omega)-D(\rho'\Vert\omega')$.
We first bound the change of phase for an arbitrary faithful state
$\rho$ of $xM'B$, with $\omega,\rho',\omega'$ defined as above.
Write $\eta=D(\rho\Vert\omega)-D(\rho'\Vert\omega')$ and use the
relative modular operator
$\Delta_{\omega,\rho}(X)=\omega X\rho^{-1}$ on Hilbert--Schmidt
space~\cite{CV}. The isometry
$\mathcal V(X\sqrt{\rho'})=(X\otimes I_B)\sqrt\rho$ satisfies
$\mathcal V^\dagger\Delta_{\omega,\rho}\mathcal V
=\Delta_{\omega',\rho'}$ by partial trace.
For $v>0$ put $\delta_v=(\Delta_{\omega,\rho}+v)^{-1}\sqrt\rho
-\mathcal V(\Delta_{\omega',\rho'}+v)^{-1}\sqrt{\rho'}$.
Expanding the square and integrating the resolvents gives
\begin{align}
 H(v)&:=\norm{(\Delta_{\omega,\rho}+v)^{1/2}\delta_v}_2^2
 =\langle\sqrt\rho,(\Delta_{\omega,\rho}+v)^{-1}\sqrt\rho\rangle
 -\langle\sqrt{\rho'},(\Delta_{\omega',\rho'}+v)^{-1}\sqrt{\rho'}\rangle,\nonumber\\
 \int_0^\infty H(v)\,dv
 &=-\langle\sqrt\rho,(\log\Delta_{\omega,\rho})\sqrt\rho\rangle
   +\langle\sqrt{\rho'},(\log\Delta_{\omega',\rho'})\sqrt{\rho'}\rangle\nonumber\\
 &=D(\rho\Vert\omega)-D(\rho'\Vert\omega')
 =S_\rho(x\mid M')-S_\rho(x\mid M'B)=\eta .
 \label{eq:met-res}
\end{align}
The block estimate preceding Eq.~\eqref{eq:met-schatten} gives
$\rho\le d_x^2\omega$, hence $H(v)\le\Tr\rho^2\omega^{-1}\le d_x^2$.
Also $H(v)\le v^{-2}$ by
$(\Delta_{\omega',\rho'}+v)^{-1}\ge v^{-1}I-v^{-2}\Delta_{\omega',\rho'}$
and $\langle\sqrt{\rho'},\Delta_{\omega',\rho'}\sqrt{\rho'}\rangle=1$.
Thus $\norm{\delta_v}_2\le\sqrt{H(v)/v}$.
For $-1<\operatorname{Re}z<0$, spectral calculus gives
\begin{align*}
 \Delta_{\omega,\rho}^z\sqrt\rho-\mathcal V\Delta_{\omega',\rho'}^z\sqrt{\rho'}
   &=-\frac{\sin\pi z}{\pi}\int_0^\infty v^z\delta_v\,dv .
\end{align*}
The bounds at zero and infinity allow passage to $z=-\ii u$ from
$\operatorname{Re}z\ge-1/4$. The common phase $d_x^{\ii u}$ cancels
in norm. For $\eta>0$ put $y=\min(1,\eta)$ and split
the integral at $y/d_x^2$ and $1/y$. We obtain
\begin{align}
 &\norm{(\widehat\rho_{M'}^{-\ii u}\widehat\rho_{xM'}^{\ii u}
       -\widehat\rho_{M'B}^{-\ii u}\widehat\rho_{xM'B}^{\ii u})\sqrt\rho}_2
 =\norm{\Delta_{\omega,\rho}^{-\ii u}\sqrt\rho
          -\mathcal V\Delta_{\omega',\rho'}^{-\ii u}\sqrt{\rho'}}_2\nonumber\\
 &\quad\le\frac{|\sinh\pi u|}{\pi}
 \left[d_x\int_0^{y/d_x^2}\frac{dv}{\sqrt v}
       +\left(\int_0^\infty H(v)\,dv\int_{y/d_x^2}^{1/y}\frac{dv}{v}\right)^{1/2}
       +\int_{1/y}^\infty\frac{dv}{v^{3/2}}\right]\nonumber\\
 &\quad\le C|\sinh\pi u|\,R_\eta,\qquad
 R_\eta=\sqrt y+\sqrt{\eta\log(\ee d_x/y)} .
 \label{eq:met-phase}
\end{align}
When $\eta=0$, Eq.~\eqref{eq:met-res} gives $H(v)=0$
for all $v>0$ and we set $R_\eta=0$.

Return to $\rho=\rho_{xM'B}$ of $\ket\theta$. For singular $\rho$
apply this Hilbert--Schmidt estimate to
$\rho_\epsilon=(1-\epsilon)\rho+\epsilon I/\dim\HH_{xM'B}$
and its marginals. The component of $\sqrt{\rho_\epsilon}$ outside
$\supp\rho$ vanishes in norm as $\epsilon\to0$. Each regularized
marginal commutes with its limit, so its phases converge on the
limiting support. In the first product the inner phase preserves
$\supp\rho_{xM'}\otimes\HH_B$, which lies in
$\HH_x\otimes\supp\rho_{M'}\otimes\HH_B$. Likewise
$\supp\rho_{xM'B}\subseteq\HH_x\otimes\supp\rho_{M'B}$ for the
second product. Both outer phases therefore converge on the respective
outputs. Since $\norm{T\ket\theta}=\norm{T\sqrt\rho}_2$ for $T$ on
$xM'B$, entropy continuity gives the bound in Eq.~\eqref{eq:met-phase}
for the original vector with $\eta=\eta_\theta$.

The imaginary axis of $f_\theta$ measures precisely the phase
change in Eq.~\eqref{eq:met-phase}. In fact the Schmidt decomposition
across $A:MB$ gives $\widehat\rho_A^{-\ii u}\ket\theta
=\widehat\rho_{MB}^{-\ii u}\ket\theta$. With
$\ket{w_u}=\widehat\rho_M^{\ii u}\widehat\rho_{MB}^{-\ii u}\ket\theta$
and $\ket{w_u^0}=\widehat\rho_{M'}^{\ii u}\widehat\rho_{M'B}^{-\ii u}\ket\theta$
we have $f_\theta(\ii u)=\bra{w_u}h\ket{w_u}$, whereas
$\bra{w_u^0}h\ket{w_u^0}=f_\theta(0)=:p_0$ since $h$ is disjoint
from $M'B$. Applying $\widehat\rho_{M'}^{-\ii u}\widehat\rho_A^{\ii u}$
to both vectors and using the same Schmidt decomposition gives
\begin{align*}
 \norm{\ket{w_u}-\ket{w_u^0}}
 &=\norm{(\widehat\rho_{M'}^{-\ii u}\widehat\rho_M^{\ii u}
     -\widehat\rho_{M'B}^{-\ii u}\widehat\rho_{MB}^{\ii u})\ket\theta}
 \le C|\sinh\pi u|R_\eta ,\\
 |f_\theta(\ii u)-p_0|
 &\le 2\sqrt{p_0}\norm{\ket{w_u}-\ket{w_u^0}}
               +\norm{\ket{w_u}-\ket{w_u^0}}^2 .
\end{align*}
Positivity of $h$ in the last line ensures
$|f_\theta'(0)|\le C\sqrt{p_0}R_\eta$, even at $p_0=0$.
Also $f_\theta'(0)$ is imaginary since
$f_\theta(-\bar z)=\overline{f_\theta(z)}$.

To return to real powers, expand $h$ in matrix units on $A_0$
as a sum of at most $(\dim\HH_{A_0x})^2$ terms $c_A\otimes e_M$
with both factors contractions. For $0\le\operatorname{Re}z\le1/4$
their contributions are inner products of
$\rho_M^{\bar z}e_M^\dagger\rho_M^{-\bar z}\ket\theta$
with $\rho_A^z c_A\rho_A^{-z}\ket\theta$. Their moduli are at most
one by the Schatten inequality
$\norm{\rho^z c_A\rho^{1/2-z}}_2\le\op{c_A}$ for $\rho=\rho_A$
and its counterpart on $M$. Thus $|f_\theta|\le\ee^{2\beta_0}$
on $|\operatorname{Re}z|\le1/4$ by reflection, and
$|f_\theta|\le1$ on the imaginary axis. Three-lines interpolation
bounds $|f_\theta|$ by a constant for
$|\operatorname{Re}z|\le c_0/\beta_0$.
On the imaginary axis $(f_\theta(z)-p_0)\ee^{z^2}$ is bounded
by $C\min(1,R_\eta)$ by the two preceding estimates on $w_u$.
A second interpolation, followed by Cauchy's estimates on the circle
of radius $c_0/(2\beta_0)$, yields for $\alpha\beta_0\le c_0/8$
\begin{align*}
 |f_\theta(\alpha)-p_0-\alpha f_\theta'(0)|
 &\le C\alpha^2\beta_0^2\min(1,R_\eta)^{1/2},\\
 |f_\theta(\alpha)|-\operatorname{Re}f_\theta(\alpha)
 &\le \sqrt{p_0^2+\alpha^2|f_\theta'(0)|^2}-p_0
            +C\alpha^2\beta_0^2\min(1,R_\eta)^{1/2}\\
 &\le C\alpha^2\big[R_\eta^2+\beta_0^2\min(1,R_\eta)^{1/2}\big]
 \le Ca^2\beta_0^4\eta_\theta^{1/8}.
\end{align*}
For $p_0>0$ the square root exceeds $p_0$ by at most
$\alpha^2|f_\theta'(0)|^2/p_0$, and the excess vanishes at $p_0=0$.
The final inequality follows from $\eta_\theta\le2\log d_x$ for
$\eta_\theta\ge1$ and
$R_\eta\le C\sqrt{\eta_\theta(\beta_0+|\log\eta_\theta|)}$
for $0<\eta_\theta\le1$. This proves Eq.~\eqref{eq:met-skew}.

It remains to pass from the scalar $f_\theta(\alpha)$ to the two
absolute values in Eq.~\eqref{eq:met-m2}. For this purpose we keep
the last copy distinct until after conjugating $h$. Define
$R_Q=W_{Q,t}W_{Q,t-1}^{-1}$, extending the second factor by the
identity on copy $t$, and let $J_Q=t^{-1}\sum_{j<t}S_{jt}^{Q}$,
where $S_{jt}^{Q}$ swaps just the $Q$ registers of copies $j,t$.
Thus $tJ_Q$ is the last Jucys--Murphy element. By Young's branching
rule the restriction of $[\lambda]$ to $t-1$ copies has one summand
$[\lambda-e_i]$ for each removable box $(i,\lambda_i)$. On that
summand, the content of this box and the ratio of weights give
\begin{align}
 J_Q&=\frac{\lambda_i-i}{t}=\frac{l_i-m_0}{t},&
 R_Q&=\frac{\Gamma(c_\alpha+\alpha(t-1))}{\Gamma(c_\alpha+\alpha t)}
       \frac{\Gamma(1+\alpha l_i)}{\Gamma(1+\alpha(l_i-1))}
       \asymp_{m_0,\alpha}\left(\frac{l_i+1}{t}\right)^\alpha.
 \label{eq:met-ratio}
\end{align}
Indeed $tJ_Q$ is the difference of the two sums over transpositions
on $t$ and $t-1$ copies. The eigenvalue of the former sum is
$\frac12\sum_j\lambda_j(\lambda_j+1-2j)$. To see this, put
$E_{ij}=\sum_{r=1}^t (\ket i\bra j)_Q^{(r)}$. Then
$\sum_{ij}E_{ij}E_{ji}=t\dim\HH_Q\,I+2\sum_{j<r}S_{jr}^Q$.
On a highest weight vector the left side gives
$\sum_i\lambda_i^2+\sum_{i<j}(\lambda_i-\lambda_j)$ by the
matrix unit commutators. Taking the difference gives Eq.~\eqref{eq:met-ratio}.

The gamma ratios converge uniformly to $(l_i/t)^\alpha$ in the
sense of vanishing absolute error whenever $l_i/t$ stays bounded
away from zero. For smaller $l_i/t$ the upper bound in
Eq.~\eqref{eq:met-ratio} gives
$\op{R_Q-(J_Q)_+^\alpha}\to0$ by reducing the cutoff after $t\to\infty$.
For the inverse, a symmetric vector has permutation invariant
$Q$ marginal. Conditional on $\lambda$ the Specht factor is maximally
mixed, so the probability of the branch is
\begin{align*}
 \frac{d_{\lambda-e_i}}{d_\lambda}
 &=\frac{l_i}{t}\prod_{j<i}\frac{l_j-l_i+1}{l_j-l_i}
                   \prod_{j>i}\frac{l_i-l_j-1}{l_i-l_j}
 \le 2^{m_0}\frac{l_i}{t}.
\end{align*}
Summing these probabilities times the squared inverse gives a uniform
bound on $\op{R_Q^{-1}\Pi_t}$, since $2\alpha<1$.
For $J_Q<\epsilon$ we have $l_i/t<\epsilon+m_0/t$.
The corresponding sum for $R_Q^{-1}$ is at most
$C_{m_0,\alpha}(\epsilon+m_0/t)^{1-2\alpha}$, and for
$\max(J_Q,\epsilon)^{-\alpha}$ it is at most
$C_{m_0}(\epsilon+m_0/t)\epsilon^{-2\alpha}$.
Above the cutoff the inverse converges in operator norm. Hence
\begin{align}
 \limsup_{t\to\infty}
 \op{\big[R_Q^{-1}-\max(J_Q,\epsilon)^{-\alpha}\big]\Pi_t}
 &\le C_{m_0,\alpha}\epsilon^{(1-2\alpha)/2}.
 \label{eq:met-cutoff}
\end{align}

Between symmetric vectors, $\bar h$ may be replaced by $h^{(t)}$.
All $B$ factors and all weights on the first $t-1$ copies cancel.
For a symmetric unit vector $\ket v$, the resulting expression is
\begin{align}
 \bra v O\ket v
 &=\bra v W_{A,t}W_{M,t}^{-1}h^{(t)}W_{A,t}^{-1}W_{M,t}\ket v
 =\bra v R_A R_M^{-1}h^{(t)}R_A^{-1}R_M\ket v\nonumber\\
 &=\sum_{c,e}
 \left\langle R_M(e_M^{(t)})^\dagger R_M^{-1}v,\,
              R_A c_A^{(t)} R_A^{-1}v\right\rangle ,
 \label{eq:met-mark}
\end{align}
using the product expansion of $h$ above. The placement of both
inverse factors next to $v$ allows us to apply Eq.~\eqref{eq:met-cutoff}
even though individual register swaps can take $v$ out of the symmetric
subspace. By polarization, $\op O$ is uniformly bounded at fixed
single-copy data and $a$.

For $0<\epsilon<1$, choose real polynomials $P_\epsilon^+$ and
$P_\epsilon^-$ approximating $(u_+)^\alpha$ and
$\max(u,\epsilon)^{-\alpha}$, respectively, to within $\epsilon$
on $[-1,1]$. In the last line of Eq.~\eqref{eq:met-mark} replace
$R_Q^{\pm1}$ by $P_\epsilon^\pm(J_Q)$ to define the compression
$O_{t,\epsilon}$ by its quadratic form. Make the same substitutions
$\rho_Q^{\pm\alpha}\mapsto P_\epsilon^\pm(\rho_Q)$ in
$f_\theta(\alpha)$ to obtain $f_{\theta,\epsilon}$. On one copy
the contribution of eigenvalues $0<p_j<\epsilon$ to the squared
norm of $\rho_Q^{-\alpha}\ket\theta$ is at most
$\sum_{0<p_j<\epsilon}p_j^{1-2\alpha}\le m_0\epsilon^{1-2\alpha}$.
Consequently, by Eq.~\eqref{eq:met-cutoff} and the uniform bounds
on $\op{R_Q^{-1}\Pi_t}$ and $\norm{\rho_Q^{-\alpha}\ket\theta}$,
\begin{align*}
 \limsup_{t\to\infty}\op{O-O_{t,\epsilon}}
 +\sup_\theta|f_\theta(\alpha)-f_{\theta,\epsilon}|
 &\le C_{\rm fix}\epsilon^{1/2-\alpha}.
\end{align*}

To multiply the compressed operators, average each of them separately
over simultaneous permutations of all copies before restricting to
the symmetric subspace. This leaves the compression unchanged and each
average now preserves the subspace. In a monomial containing $m-1$
factors $J_Q$, the terms with any repeated swap partner of the last
copy have total coefficient $O_m(t^{-1})$. For the other terms the
permutation average is the uniform average $\mathcal T_{t,m}(G)$
over ordered injections of an $m$-copy operator $G$ into $t$ copies,
with coefficient $\prod_{j=1}^{m-1}(1-j/t)=1+O_m(t^{-1})$.
Two independent injections of sizes $m,m'$ intersect with probability
at most $mm'/t$. Conditioning on disjoint images gives
\begin{align*}
 \op{\mathcal T_{t,m}(G)\mathcal T_{t,m'}(G')
             -\mathcal T_{t,m+m'}(G\otimes G')}
 &\le \frac{2mm'}{t}\op G\op{G'} .
\end{align*}
On $\ket{\theta}^{\otimes m}$ a partner $j$ used only once contributes
$\Tr_j[(\ket\theta\bra\theta)_j S_{jm}^Q]=(\rho_Q)_m$ on the
distinguished copy. Thus the remaining factors occur in their
original order, and disjoint placements multiply their scalar
expectations.

For any $\sigma$ supported on the symmetric subspace the same
injection averages are recovered by integrating over $\mu_\sigma$.
In fact, writing $\sigma^{(m)}$ for its marginal on $m$ copies,
\begin{align}
 \int\Tr(GP_{\theta,m})\,d\mu_\sigma(\theta)
 &=D_t\int\Tr\!\left[(\sigma\otimes G)P_{\theta,t+m}\right]d\theta
 =\frac{D_t}{D_{t+m}}\Tr\!\left[(\sigma\otimes G)\Pi_{t+m}\right]\nonumber\\
 &=\Tr(\sigma^{(m)}G)+O_{m,m_0}(t^{-1})\op G
 =\Tr\!\left[\sigma\mathcal T_{t,m}(G)\right]+O_{m,m_0}(t^{-1})\op G .
 \label{eq:met-coherent}
\end{align}
To check the second line, $D_t=\binom{m_0+t-1}{t}$ gives
$D_t/D_{t+m}=1+O_{m,m_0}(t^{-1})$. In the permutation expansion
of $\Pi_{t+m}$ all but a fraction $O_m(t^{-1})$ map the last $m$
indices into the first $t$. Permuting the first $t$ indices independently
on the left and right reduces any such permutation to $m$ disjoint
swaps, by matching the images and preimages of the last $m$ indices
and cancelling the residual permutation. Both extra permutations act
as the identity on the support of $\sigma$. The swaps give
$\Tr(\sigma^{(m)}G)$, and each remaining trace is bounded by
$m_0^m\op G$.

We can now take moments of the conjugated interaction. For any
fixed noncommutative polynomial $p$, telescoping each product and
using Eq.~\eqref{eq:met-coherent} on the disjoint placements gives,
uniformly in $\sigma$,
\begin{align*}
 &\left|\Tr[\sigma p(O,O^\dagger)]-
 \int p\big(f_\theta(\alpha),\overline{f_\theta(\alpha)}\big)\,d\mu_\sigma(\theta)\right|\\
 &\quad\le
 \left|\Tr[\sigma p(O_{t,\epsilon},O_{t,\epsilon}^\dagger)]-
 \int p(f_{\theta,\epsilon},\overline{f_{\theta,\epsilon}})\,d\mu_\sigma(\theta)\right|
 +C_{p,\rm fix}\left(\op{O-O_{t,\epsilon}}+
     \sup_\theta|f_\theta(\alpha)-f_{\theta,\epsilon}|\right)\\
 &\quad\le O_{p,\epsilon,\rm fix}(t^{-1})+
 C_{p,\rm fix}\epsilon^{1/2-\alpha}+o_{t;\epsilon}(1).
\end{align*}
Taking $t\to\infty$ at fixed $\epsilon$ and then sending $\epsilon$
to zero gives
\begin{align*}
 \lim_{t\to\infty}\sup_\sigma
 \left|\Tr\!\left[\sigma p(O,O^\dagger)\right]
 -\int p\!\left(f_\theta(\alpha),\overline{f_\theta(\alpha)}\right)
           \,d\mu_\sigma(\theta)\right|=0 .
\end{align*}
To recover the two absolute values, choose a
polynomial $p_\epsilon$ approximating $\sqrt u$ to within $\epsilon$
on a common compact interval containing the spectra of $O^\dagger O$,
$OO^\dagger$ and the values $|f_\theta(\alpha)|^2$. Applying the
moment formula in both orders gives
\begin{align*}
 &\Tr[\sigma(|O|+|O^\dagger|-O-O^\dagger)]\\
 &\quad=\Tr\!\left[\sigma\big(p_\epsilon(O^\dagger O)+p_\epsilon(OO^\dagger)
                    -O-O^\dagger\big)\right]+O(\epsilon)\\
 &\quad=2\int\!\left[p_\epsilon(|f_\theta(\alpha)|^2)
                   -\operatorname{Re}f_\theta(\alpha)\right]d\mu_\sigma(\theta)
             +O(\epsilon)+o_{t;\epsilon}(1)\\
 &\quad=2\int\!\left[|f_\theta(\alpha)|-\operatorname{Re}f_\theta(\alpha)\right]
                 d\mu_\sigma(\theta)+O(\epsilon)+o_{t;\epsilon}(1).
\end{align*}
Taking the limits in the same order and inserting
Eq.~\eqref{eq:met-skew} proves Eq.~\eqref{eq:met-m2}.
\end{proof}

To use Lemma~\ref{lem:met} we need the distribution of the
single-copy vectors $\ket\theta$ at a moving cut. We obtain this
distribution by differentiating $\mathcal L_t$ and then use it
again to bound the energy of $\ket{v_t}$.

Consider one of the means
in Eq.~\eqref{eq:mean-branch} at fixed weights. If $D$ is an input
of weight $\omega>0$ at a vertex with output $G$, define
$\Phi_D(Z)=\omega^{-1}G^{-1/2}\partial_D G[D^{1/2}ZD^{1/2}]G^{-1/2}$,
where the derivative is taken with the other input fixed.
Homogeneity gives $\partial_D G[D]=\omega G$. Moreover, for $0<\omega<1$
and $J>0$, the resolvent formula gives
\begin{align*}
 \partial_J(J^\omega)[Z]
 &=\frac{\sin\pi\omega}{\pi}\int_0^\infty
     \lambda^{\omega-1}\partial_J\big[I-\lambda(J+\lambda I)^{-1}\big][Z]\,d\lambda
 =\frac{\sin\pi\omega}{\pi}\int_0^\infty
     \lambda^\omega(J+\lambda I)^{-1}Z(J+\lambda I)^{-1}\,d\lambda .
\end{align*}
Thus $\Phi_D$ is unital and completely positive, by placing $D$ in
the second argument of the mean and composing the integral with
congruences. For block diagonal inputs the map preserves each matrix
block, and on each diagonal block it is determined by the inputs
in that block alone. These properties pass to the composition $\Phi_j$
of the maps along the path from leaf $j$ to the root. With
$\mathcal A_j$ the product of the band operators at this leaf and
$\pi_j$ its probability, the chain rule gives
\begin{align}
 \mathcal M^{-1/2}\partial_{\mathcal A_j}\mathcal M
       [\mathcal A_j^{1/2}Z\mathcal A_j^{1/2}]\mathcal M^{-1/2}
 &=\pi_j\Phi_j(Z).
 \label{eq:joint-chain}
\end{align}

For a history $h$ of probability $w_h$ write the interpolating mean as
$\mathcal A_h\#_p\mathcal B_h$, where $\mathcal B_h$ combines the
possible next choices $c$ with probabilities $q_{c\mid h}$.
Put $C_h=\mathcal A_h^{-1/2}\mathcal B_h\mathcal A_h^{-1/2}$ and denote
the leaf that retains the old partition by $j_h$. To differentiate in
$p$, observe that a perturbation of the old input in the direction
$\mathcal A_h^{1/2}(\log C_h)\mathcal A_h^{1/2}$ becomes a commuting
perturbation after congruence. In fact,
\begin{align*}
 \left.\frac{d}{du}\big[(I+u\log C_h)\#_p C_h\big]\right|_{u=0}
 &=\left.\frac{d}{du}\big[(I+u\log C_h)^{1-p}C_h^p\big]\right|_{u=0}
  =(1-p)\partial_p C_h^p .
\end{align*}
Thus $1-p$ cancels against the factor in $\pi_{j_h}=(1-p)w_h$.
For $0<p<1$ Eq.~\eqref{eq:joint-chain} gives
\begin{align}
 \mathcal M^{-1/2}(\partial_p\mathcal M)\mathcal M^{-1/2}
 &=\sum_h w_h\Phi_{j_h}(\log C_h).
 \label{eq:joint-root}
\end{align}

Substituting $\ket{\chi_t}=\mathcal N_t\mathcal M^s\ket{v_t}$
in the derivative of $-\log\bra{\chi_t}\mathcal M^{-2s}\ket{\chi_t}$
gives the following multiplier on the $x,y$ spectral blocks
of Eq.~\eqref{eq:joint-root},
\begin{align*}
 -(xy)^{s+1/2}\frac{x^{-2s}-y^{-2s}}{x-y}
 &=g_s(\log x-\log y),\qquad
 g_s(z)=\frac{\sinh(sz)}{\sinh(z/2)},\\
 g_s(z)&=\int_{\mathbb R}\ee^{\ii uz}m_s(u)\,du,\qquad
 m_s(u)=\frac{\sin(2\pi s)}{\cosh(2\pi u)+\cos(2\pi s)} .
\end{align*}
For $0<s<1/2$, the Fourier formula follows by shifting the contour up
by $\ii$. The poles at $\ii(1/2\mp s)$ have residues
$\pm1/(2\pi\ii)$ for $m_s$, and periodicity gives
$(1-\ee^{-z})\int\ee^{\ii uz}m_s(u)\,du
=\ee^{-(1/2-s)z}-\ee^{-(1/2+s)z}$. In particular $g_s(0)=2s$,
including the case of coincident eigenvalues.

With $s=1/4$ as in Eq.~\eqref{eq:comp-norm}, define the density operators
$\sigma_{j,u}=\Phi_j^*(\mathcal M^{-\ii u}\ket{v_t}\!\bra{v_t}
\mathcal M^{\ii u})$, where the adjoint is taken in the trace pairing.
The corresponding measures on single-copy vectors are
$d\mu_j(\theta)=\int_{\mathbb R}m_s(u)\,d\mu_{\sigma_{j,u}}(\theta)\,du$,
of mass $2s$. Moving the maps to the state in Eq.~\eqref{eq:joint-root}
now yields
\begin{align}
 t\,\partial_p\mathcal L_t
 &=\int_{\mathbb R}m_s(u)\bra{v_t}\mathcal M^{\ii u}
    \left(\sum_h w_h\Phi_{j_h}(\log C_h)\right)
         \mathcal M^{-\ii u}\ket{v_t}\,du
 =\sum_h w_h\int_{\mathbb R}m_s(u)
     \Tr\big(\sigma_{j_h,u}\log C_h\big)\,du .
 \label{eq:joint-derivative}
\end{align}

Write $\eta_{h,c,k}(\theta)$ for the conditional mutual information of
the move in band $k$ at choice $c$, interchanging $A$ and $B$ for a
move to $B$, and setting $\eta_{h,c,k}=0$ if nothing moves.
The factors $C_{h,k}$ of $C_h$ in distinct bands commute. In each
band, congruence covariance expresses $C_{h,k}$ as the mean of the
relative operators in Eq.~\eqref{eq:met-m1}. Applying the common
projector bound to $P_{\theta,t}$, and writing
$\bar\eta_{h,k}=\sum_c q_{c\mid h}\eta_{h,c,k}$, gives
\begin{align*}
 C_{h,k}
 &\ge \kappa_t\exp\!\left[ta\big(\bar\eta_{h,k}(\theta)
                  -Ca^{1/4}\beta_0^2\big)\right]P_{\theta,t},
 \qquad -\log \kappa_t=O_{\rm fix}(\log(t+2)).
\end{align*}
Here we take $\beta_0$ large enough to bound the logarithmic dimensions
in Eqs.~\eqref{eq:met-m1} and \eqref{eq:met-m2} for every move and every
interaction cut by a partition. The radius of the local supports gives
$\beta_0=O((1+\log r)^4)$, and we require $a\beta_0$ sufficiently small.

To use this bound in Eq.~\eqref{eq:joint-derivative}, we integrate
over $\theta$ before taking the logarithm. The map
$\mathcal Q_t(f)=D_t\int f(\theta)P_{\theta,t}\,d\theta$ is unital.
For $f>0$ continuous and $\lambda>0$ we have
\begin{align*}
 0&\le D_t\int
 \begin{pmatrix} f(\theta)+\lambda & 1 \\ 1 & (f(\theta)+\lambda)^{-1}\end{pmatrix}
 \otimes P_{\theta,t}\,d\theta
 =\begin{pmatrix}
   \mathcal Q_t(f)+\lambda I & I\\ I & \mathcal Q_t((f+\lambda)^{-1})
 \end{pmatrix}.
\end{align*}
Taking the Schur complement of the upper left block and integrating
over $\lambda$ gives
\begin{align*}
 \log\mathcal Q_t(f)-\mathcal Q_t(\log f)
 &=\int_0^\infty\!\left[
 \mathcal Q_t((f+\lambda)^{-1})-(\mathcal Q_t(f)+\lambda I)^{-1}
 \right]d\lambda\ge0 .
\end{align*}
Thus by operator monotonicity of the logarithm,
\begin{align*}
 \log C_{h,k}
 &\ge \log\!\left[\frac{\kappa_t}{D_t}\mathcal Q_t\!\left(
       \exp\!\left[ta(\bar\eta_{h,k}-Ca^{1/4}\beta_0^2)\right]\right)\right]
 \ge ta\,\mathcal Q_t(\bar\eta_{h,k})
       -Cta^{5/4}\beta_0^2 I+\log(\kappa_t/D_t)I .
\end{align*}
Since $\log C_h=\sum_k\log C_{h,k}$ and $D_t$ is polynomial in $t$
at fixed dimension, the last term contributes $o_t(1)$ to the derivative.
Inserting the bound in Eq.~\eqref{eq:joint-derivative} yields
\begin{align}
 \partial_p\mathcal L_t
 &=\frac1t\sum_h w_h\sum_{k=1}^K\int_{\mathbb R}m_s(u)
                 \Tr(\sigma_{j_h,u}\log C_{h,k})\,du\nonumber\\
 &\ge a\sum_h w_h\sum_{k=1}^K\int_{\mathbb R}m_s(u)
       \Tr\!\left[\sigma_{j_h,u}\mathcal Q_t(\bar\eta_{h,k})\right]du
              -CKa^{5/4}\beta_0^2-o_t(1)\nonumber\\
 &\ge a\sum_h w_h\int\sum_c q_{c\mid h}\sum_{k=1}^K
       \eta_{h,c,k}(\theta)\,d\mu_{j_h}(\theta)
       -CKa^{5/4}(1+\log r)^C-o_t(1).
 \label{eq:joint-gain}
\end{align}

For a term $0\le h_i\le I$ of $\widetilde H$, let $\mathcal J_i$
be the set of leaves at which its support is split. In
$O_{ij}=\mathcal A_j^{-1/2}\bar h_i\mathcal A_j^{1/2}$ every band
containing the support in a single part drops out, by permutation
invariance of the sum over copies. Thus $O_{ij}=\bar h_i$ for
$j\notin\mathcal J_i$. Otherwise a unique band remains, and
Eq.~\eqref{eq:met-m2} applies with $\eta_{i,j}$ given by moving
the intersection of the support with $M$ to the side it meets.
To pass the positive operator in that estimate through the mean
we express it as a square on a larger space.

On the symmetric subspace let $T$ act by $\sqrt{h_i}$ on the last
copy, with codomain its range. The matrix elements of all single-copy
positions agree between symmetric vectors, so $T^\dagger T=\bar h_i$.
Omit the case $T=0$. We enlarge each $\mathcal A_j$ by a second
block $B_{ij}$ on the range of $T$. Suppressing $i,j$ for the
moment, put $S=T\mathcal A_j^{-1/2}$ and $O=O_{ij}$. Since $S$ is
onto and $\operatorname{ran}O=\operatorname{ran}S^\dagger$, we may
take
\begin{align*}
 B_{ij}&=(SS^\dagger)^{-1}S|O^\dagger|S^\dagger(SS^\dagger)^{-1}>0,
 &Y&=B_{ij}^{1/2}T\mathcal A_j^{-1/2},
 &Z&=B_{ij}^{-1/2}T\mathcal A_j^{1/2}.
\end{align*}
Indeed, $S^\dagger(SS^\dagger)^{-1}S$ is the support projection
of $|O^\dagger|$, and $Y$ too is onto. With $+$ denoting the
inverse on the support extended by zero, we have
\begin{align}
 Y^\dagger Y&=S^\dagger B_{ij} S=|O^\dagger|,\qquad
 Y^\dagger Z=\mathcal A_j^{-1/2}T^\dagger T\mathcal A_j^{1/2}=O,\nonumber\\
 Z^\dagger Z&=Z^\dagger Y(Y^\dagger Y)^+Y^\dagger Z
     =O^\dagger|O^\dagger|^+O=|O|,\nonumber\\
 (Y-Z)^\dagger(Y-Z)&=|O_{ij}^\dagger|+|O_{ij}|-O_{ij}-O_{ij}^\dagger
                          =:\mathcal D_{ij}.
 \label{eq:joint-square}
\end{align}
The second line follows from the singular value decomposition.
For $O=V_O|O|$, the last line expresses the same operator
$(I-V_O)|O|(I-V_O)^\dagger$ as in Eq.~\eqref{eq:met-m2}, now as the
square of a difference of two maps with common range.
For $j\notin\mathcal J_i$, $O_{ij}=\bar h_i\ge0$ and hence $Y=Z$,
irrespective of the size of the support of $h_i$.

Evaluate the same means on $\mathbb M_{ij}=\mathcal A_j\oplus B_{ij}$
and denote the result by $\mathbb M_i=\mathcal M\oplus\mathcal B_i'$.
The normalized maps $\widehat\Phi_{ij}$ still act by $\Phi_j$ on the
first diagonal block. We conjugate every $\mathbb M_{ij}$ by
$\exp(\ii u L_i)$ with
$L_i=\left(\begin{smallmatrix}0&T^\dagger\\ T&0\end{smallmatrix}\right)$.
By covariance this conjugates $\mathbb M_i$ by the same unitary.
Differentiating at zero, cancelling $-\ii$ and using
Eq.~\eqref{eq:joint-chain}, we find, with
$\operatorname{ad}_D(Z)=[D,Z]$,
\begin{align}
 2\sinh\!\left(\tfrac12\operatorname{ad}_{\log\mathbb M_i}\right)L_i
 &=\mathbb M_i^{-1/2}[\mathbb M_i,L_i]\mathbb M_i^{-1/2}
   =\sum_{j\in\mathcal J_i}\pi_j\widehat\Phi_{ij}(K_{ij}),\nonumber\\
 K_{ij}
 &=\mathbb M_{ij}^{-1/2}[\mathbb M_{ij},L_i]\mathbb M_{ij}^{-1/2}
   =\begin{pmatrix}0&-(Y-Z)^\dagger\\Y-Z&0\end{pmatrix}.
 \label{eq:joint-rotation}
\end{align}

To compare the two powers entering the energy expectation, we use
$\big(\ee^{\pm sz}-1\big)/(2\sinh(z/2))=\pm\ee^{\pm sz/2}g_{s/2}(z)$.
Shifting the Fourier contour for $g_{s/2}$ by $\pm\ii s/2$ crosses no
pole. At $s=1/4$ the two densities satisfy
\begin{align*}
 q_\pm(u)&=\pm m_{s/2}(u\pm\ii s/2)
   =\frac{\pm1}{1+\cosh(2\pi u)\pm\ii\sinh(2\pi u)},&
 \frac{|q_\pm(u)|^2}{m_s(u)^2}
 &=\frac{\cosh(2\pi u)}{2[1+\cosh(2\pi u)]}\le\tfrac12 .
\end{align*}
Applying the two multipliers to Eq.~\eqref{eq:joint-rotation} gives
$E_{i,\pm}=(\mathcal B_i')^{\pm s}T\mathcal M^{\mp s}-T$ in the
lower left block. Let $b_i=\sum_{j\in\mathcal J_i}\pi_j$ be the
probability of splitting $i$. Acting on $\ket{v_t}\oplus0$ and
using Cauchy--Schwarz in the measure $\pi_j|q_\pm(u)|\,du$ yields
\begin{align}
 \binom{0}{E_{i,\pm}\ket{v_t}}
 &=\sum_{j\in\mathcal J_i}\pi_j\int_{\mathbb R}q_\pm(u)
    \mathbb M_i^{\ii u}\widehat\Phi_{ij}(K_{ij})
    \binom{\mathcal M^{-\ii u}\ket{v_t}}{0}\,du,\nonumber\\
 \norm{E_{i,\pm}\ket{v_t}}^2
 &\le b_i\!\left(\int_{\mathbb R}|q_\pm(u)|\,du\right)
     \sum_{j\in\mathcal J_i}\pi_j\int_{\mathbb R}|q_\pm(u)|
     \norm{\widehat\Phi_{ij}(K_{ij})
        \binom{\mathcal M^{-\ii u}\ket{v_t}}{0}}^2du\nonumber\\
 &\le \frac{b_i}{4}\sum_{j\in\mathcal J_i}\pi_j\int_{\mathbb R}m_s(u)
   \bra{v_t}\mathcal M^{\ii u}\Phi_j(\mathcal D_{ij})
                    \mathcal M^{-\ii u}\ket{v_t}\,du\nonumber\\
 &=\frac{b_i}{4}\sum_{j\in\mathcal J_i}\pi_j\int_{\mathbb R}m_s(u)
                     \Tr(\sigma_{j,u}\mathcal D_{ij})\,du
 \le Ca^2\beta_0^4 b_i\sum_{j\in\mathcal J_i}\pi_j
                      \int\eta_{i,j}^{1/8}\,d\mu_j+o_t(1).
 \label{eq:joint-probability}
\end{align}
Here we used the Schwarz inequality for the unital completely
positive map $\widehat\Phi_{ij}$. The first block of
$\widehat\Phi_{ij}(K_{ij}^\dagger K_{ij})$ is
$\Phi_j(\mathcal D_{ij})$ by Eq.~\eqref{eq:joint-square}.
The factor $1/4$ follows from $|q_\pm|\le m_s/\sqrt2$ and
$\int m_s=1/2$. At fixed system size there are finitely many
interactions and partitions, and the remainder in
Eq.~\eqref{eq:met-m2} is uniform in $\sigma_{j,u}$.

The two signs in Eq.~\eqref{eq:joint-probability} allow us to
eliminate $\mathcal B_i'$ from the energy. Indeed, the factors
$(\mathcal B_i')^s$ and $(\mathcal B_i')^{-s}$ cancel in the scalar
product, giving
\begin{align*}
 \operatorname{Re}\bra{v_t}\mathcal M^{-s}\bar h_i\mathcal M^s\ket{v_t}
 &=\operatorname{Re}\bra{v_t}(T+E_{i,+})^\dagger(T+E_{i,-})\ket{v_t}\\
 &\ge \norm{T\ket{v_t}}^2
       -\norm{T\ket{v_t}}\sum_\pm\norm{E_{i,\pm}\ket{v_t}}
       -\norm{E_{i,+}\ket{v_t}}\norm{E_{i,-}\ket{v_t}}\\
 &\ge \tfrac12\bra{v_t}\bar h_i\ket{v_t}
       -\tfrac32\sum_\pm\norm{E_{i,\pm}\ket{v_t}}^2 .
\end{align*}
Upon summing over $i$, the vector $\mathcal M^s\ket{v_t}
=\ket{\chi_t}/\mathcal N_t$ on the right of $\overline{\widetilde H}$
is a ground state up to normalization. Hence
\begin{align}
 \bra{v_t}\overline{\widetilde H}\ket{v_t}
 &\le 2\operatorname{Re}
     \bra{v_t}\mathcal M^{-s}\overline{\widetilde H}\mathcal M^s\ket{v_t}
      +3\sum_{i,\pm}\norm{E_{i,\pm}\ket{v_t}}^2\nonumber\\
 &=2\widetilde E_0+3\sum_{i,\pm}\norm{E_{i,\pm}\ket{v_t}}^2\nonumber\\
 &\le 2\widetilde E_0+
      Ca^2(1+\log r)^C\sum_i b_i\sum_{j\in\mathcal J_i}\pi_j
                    \int\eta_{i,j}^{1/8}\,d\mu_j+o_t(1).
 \label{eq:joint-physical}
\end{align}
A split enters twice in this estimate. The probability $b_i$ is
small by Eq.~\eqref{eq:geom-prob}. To bound the sum over leaves
$j\in\mathcal J_i$, we now identify the corresponding moves in
Eq.~\eqref{eq:joint-gain}.

Fix a good history $h$ immediately before the $\ell$th sampling
round and a vector $\ket\theta$. For $j_h\in\mathcal J_i$, let
$k_h(i)$ be the unique band splitting $i$, and let $c_h(i)$ denote
the side and the labeled list position of $i$ in that band.
In the joint choice $c=(c_1,\ldots,c_K)$ every outcome with
$c_{k_h(i)}=c_h(i)$ transfers exactly the part of the support of
$h_i$ in $M$ to the side already meeting that support. Its gain
in this band is $\eta_{i,j_h}(\theta)$. Distinct positions in a
given band give disjoint events, and gains in different bands add.
In particular $\sum_{c:\,c_{k_h(i)}=c_h(i)}q_{c\mid h}
=1/(2N_{\rm list})$ after summing over the other bands.

All these moves start at the same leaf $j_h$. Thus the measure
$d\mu_{j_h}$ in Eq.~\eqref{eq:joint-gain} is common to the entire
sum over $c$. Keeping only the indicated moves by strong
subadditivity gives
\begin{align*}
 &\partial_p\mathcal L_t+CKa^{5/4}(1+\log r)^C+o_t(1)\\
 &\quad\ge a\sum_h w_h\int\sum_c q_{c\mid h}\sum_{k=1}^K
               \eta_{h,c,k}(\theta)\,d\mu_{j_h}(\theta)\\
 &\quad\ge a\sum_{h\ {\rm good}}w_h\int
            \sum_{i:\,j_h\in\mathcal J_i}\,
            \sum_{c:\,c_{k_h(i)}=c_h(i)}
              q_{c\mid h}\eta_{h,c,k_h(i)}(\theta)\,d\mu_{j_h}(\theta)\\
 &\quad= a\sum_{h\ {\rm good}}w_h\sum_{i:\,j_h\in\mathcal J_i}
            \left(\sum_{c:\,c_{k_h(i)}=c_h(i)}q_{c\mid h}\right)
               \int\eta_{i,j_h}(\theta)\,d\mu_{j_h}(\theta)\\
 &\quad=\frac{a}{2N_{\rm list}}
       \sum_{h\ {\rm good}}w_h\sum_{i:\,j_h\in\mathcal J_i}
             \int\eta_{i,j_h}\,d\mu_{j_h}
 =:\frac{a}{2N_{\rm list}}Q_\ell(p)
 \ge\frac{ca}{rD_0}Q_\ell(p).
\end{align*}
The first two lines also give a nonnegative lower bound in the
intervening rounds of scheduled advances.

The endpoint values of $\mathcal L_t$ follow from the norm bounds.
Initially $\mathcal L_t\ge-o_t(1)$ since $F_M\le F_A+F_B$ makes
each leaf, and hence the mean, at least an inverse polynomial in
$t$ times the identity, and $\norm{\ket{\chi_t}}\le1$. At the last
endpoint Eq.~\eqref{eq:comp-rough} gives
$\mathcal L_t\le2\log d_*-\log z+C_e W(rb^e+rD_0+r)+o_t(1)
\le C'_e W r^{1+e}+o_t(1)$ for $D_0=O(r^e)$.

Put $\epsilon=r^{-\nu}$ with $\nu=100\delta$. Integrate over each
round, keeping the gain on $[\epsilon/2,\epsilon]$. The endpoint
values match between rounds by continuity of the means. Summing
over all $2rm$ rounds and using $aK=W$ gives
\begin{align}
 \frac{ca}{rD_0}\sum_{\ell=1}^{rm}\int_{\epsilon/2}^\epsilon Q_\ell(p)\,dp
 &\le \mathcal L_t^{\rm final}-\mathcal L_t^{\rm initial}
    +C rm W a^{1/4}(1+\log r)^C+o_t(1),\nonumber\\
 \frac1{rm}\sum_{\ell=1}^{rm}\int_{\epsilon/2}^\epsilon
          \frac{Q_\ell(p)}{KrD_0}\,dp
 &\le C_e\left(\frac{r^e}{m}+a^{1/4}(1+\log r)^C\right)+o_t(1).
 \label{eq:joint-integral}
\end{align}
Thus for some round $\ell_t$ and some $p_t\in[\epsilon/2,\epsilon]$,
\begin{align}
 \frac{Q_{\ell_t}(p_t)}{KrD_0}
 &\le \xi_r+o_t(1),\qquad
 \xi_r=C_e r^\nu\big[r^{e-\mu}+a^{1/4}(1+\log r)^C\big],
 \label{eq:joint-choice}
\end{align}
where we used $m=\lfloor r^\mu\rfloor$ and absorbed the factor two
from the length of the interval.

We evaluate the energy at this same $(\ell_t,p_t)$. For an old
leaf $j_h$ the measure in Eq.~\eqref{eq:joint-physical} is exactly
$\mu_{j_h}$ in $Q_{\ell_t}(p_t)$, while its weight is now
$\pi_{j_h}=(1-p_t)w_h$. Each leaf has at most $CKrD_0$ split
interactions and $\int d\mu_j=2s$. Thus the good histories contribute
at most $2sCKrD_0$ to the total mass in H\"older's inequality
over $h,i,\theta$. The remaining old leaves have total weight
at most $r^{-100}$ by Eq.~\eqref{eq:geom-good} and the new ones have
weight $p_t\le\epsilon$. On these leaves we use $\eta_{i,j}\le2\beta_0$.

Inserting the splitting probability $b_i\le CD_0/m$ from
Eq.~\eqref{eq:geom-prob} into Eq.~\eqref{eq:joint-physical} and
using the uniform gap in Eq.~\eqref{eq:positive-local}, we find
\begin{align}
 E
 &=\frac{\bra{v_t}\overline{\widetilde H}\ket{v_t}-\widetilde E_0}
              {\widetilde\Delta}
 \le Cr^{-1000}+Ca^2(1+\log r)^C\sum_i b_i
      \sum_{j\in\mathcal J_i}\pi_j\int\eta_{i,j}^{1/8}\,d\mu_j+o_t(1)\nonumber\\
 &\le Cr^{-1000}+Ca^2\frac{D_0}{m}(1+\log r)^C
       \sum_j\pi_j\sum_{i:\,j\in\mathcal J_i}
              \int\eta_{i,j}^{1/8}\,d\mu_j+o_t(1)\nonumber\\
 &\le Cr^{-1000}+Ca^2\frac{D_0}{m}(1+\log r)^C
       \left[(1-p_t)\sum_{h\ {\rm good}}w_h
         \sum_{i:\,j_h\in\mathcal J_i}\int\eta_{i,j_h}^{1/8}\,d\mu_{j_h}
         +CKrD_0(2\beta_0)^{1/8}(p_t+r^{-100})\right]+o_t(1)\nonumber\\
 &\le Cr^{-1000}+Ca^2\frac{D_0}{m}(1+\log r)^C
       \left[(2sCKrD_0)^{7/8}Q_{\ell_t}(p_t)^{1/8}
         +CKrD_0(2\beta_0)^{1/8}(p_t+r^{-100})\right]+o_t(1)\nonumber\\
 &\le Cr^{-1000}+Ca^2\frac{D_0}{m}KrD_0(1+\log r)^C
        \big(\xi_r^{1/8}+\epsilon+r^{-100}\big)+o_t(1)\nonumber\\
 &\le Cr^{-1000}+C\frac{W^2rD_0^2}{mK}(1+\log r)^C
        \big(\xi_r^{1/8}+r^{-\nu}+r^{-100}\big)+o_t(1)\nonumber\\
 &\le Cr^{-1000}+Cr^\delta D_0^2 W^2(1+\log r)^C
        \big(\xi_r^{1/8}+r^{-\nu}+r^{-100}\big)+o_t(1).
 \label{eq:joint-energy-final}
\end{align}
The fourth line uses H\"older's inequality and the fifth uses
Eq.~\eqref{eq:joint-choice}. The small splitting probability is
essential here. Together with $a=W/K$ it leaves the ratio
$r/(mK)=\Theta(r^\delta)$ since $mK=\Theta(b)$.
By uniformity in the leaf probabilities, the two norm bounds hold
at this point as $t\to\infty$.

\begin{proof}[Proof of Lemma~\ref{lem:sublinear}]
We first use Eq.~\eqref{eq:comp-rough} at fixed weight to improve
the entropy bound for rectangles. Increasing the weight in
Eq.~\eqref{eq:comp-sharp} will then isolate the difference
in Eq.~\eqref{eq:entropy-difference} with the same buffer width.
With $e_0$ from Eq.~\eqref{eq:box-initial}, set
\begin{align}
 \delta=\frac{1-e_0}{10^4},\qquad b=\lfloor r^{1-\delta}\rfloor,\qquad
 D_0=\lceil r^\delta\rceil,\qquad \nu=100\delta,\qquad
 \tau=r^{-25\delta},\qquad w=r^{3/5}.
 \label{eq:parameters}
\end{align}
Since $K=\lfloor b/(8m)\rfloor=\Theta(r^{1-\delta-\mu})$,
the weight per band satisfies $a=\Theta(Wr^{\mu+\delta-1})$.
For $2\delta<e\le e_0$ take $\mu=(1+e_0)/2$ and $W=4$, so
$\mu-e\ge5000\delta$ and $a=\Theta(r^{-4999\delta})$.
For $e=2\delta$ take $\mu=1/4$ and $W=r^{5\delta}$, giving
$a=\Theta(r^{-3/4+6\delta})$. Both choices satisfy
$\delta<\mu<1-\delta$ and $a\beta_0=o(1)$.
For all sufficiently large $r$, Eqs.~\eqref{eq:joint-choice}
and \eqref{eq:joint-energy-final} therefore give
\begin{align}
 \xi_r
 &\le C_e r^{100\delta}
       \left[r^{-5000\delta}+r^{-4999\delta/4}(1+\log r)^C\right]
 \le r^{-900\delta} \quad\text{in the first case},\nonumber\\
 \xi_r
 &\le C_e r^{100\delta}
       \left[r^{-1/4+2\delta}+r^{-3/16+3\delta/2}(1+\log r)^C\right]
 \le r^{-900\delta} \quad\text{in the second case},\nonumber\\
 E&\le C r^{13\delta}(1+\log r)^C
       \big(r^{-900\delta/8}+r^{-100\delta}+r^{-100}\big)+Cr^{-1000}+o_t(1)
 \le C' r^{-50\delta}+o_t(1).
 \label{eq:energy-small}
\end{align}
We take $t\to\infty$ at fixed $r$ and fixed system. For each choice
of weights, Eq.~\eqref{eq:energy-small} gives
$\limsup_{t\to\infty} E/\tau\le C'r^{-25\delta}$
at the corresponding $(\ell_t,p_t)$.

At $W=4$ the coefficient of $S'$ in Eq.~\eqref{eq:comp-rough}
is $4sW=4$. Since $S',\log d_*=S_X+O(w+|\log z|)$, comparing
the two bounds and taking $t\to\infty$ gives
\begin{align}
 4 S_X&\le 2S_X+C_e\left[rb^e+rD_0+w+|\log z|
          +\frac{h_2(\tau)}a+r^{-25\delta}S_X\right],\nonumber\\
 S_X&\le C'_e\left[r^{1+(1-\delta)e}+r^{1+\delta}
             +r^{3/5}+r^{1-\delta-\mu}\right]
 \le C''_e r^{1+(1-\delta)e}.
 \label{eq:exponent-improvement}
\end{align}
We absorbed the term proportional to $r^{-25\delta}S_X$, used
$z\ge1-r^{-100}$ and $\delta<(1-\delta)e$, and bounded the
binary entropy by a constant. By Eq.~\eqref{eq:positive-local}
the same estimate holds in the original state $g$.

Iterate on concentric windows of successively halved radii, using
the entropy bound for $g$ and reconstructing $\widetilde H$ on each
scale. For a rectangle of maximal side $v'$ in the smaller window,
$r=\lceil C_2v'\rceil$ gives $b+2r_0=o(v')$, which fits in the margin
of width at least $v'/2$ up to rounding. Bounded sides are covered
by dimension. Thus $e$ decreases to $(1-\delta)e$ on the smaller
window. After a fixed number of iterations from $e_0$ we may take
$e=2\delta$. The innermost window contains $X$ and its padding,
and all windows fit in a square $Q$ of side a fixed multiple of $v$,
so $|Q|=O(v^2)<d$ for large $d$ as required in \eqref{eq:exact}.
For bounded $v$ we use $I_g(X:\overline{S_0}F)\le2v^2\log q$.

Now $a\sqrt{\mathcal B}\le C r^{-1/4+13\delta/2}(1+\log r)^C=o(1)$,
so Eq.~\eqref{eq:comp-sharp} applies. For each partition,
$0\le G_1=I(XU:R)\le 2S(XU)\le C r^{1+2\delta}$ by
Eq.~\eqref{eq:prefix-shell} and the prefix mismatch bound.
We now compare the two ways of grouping $X$ in
Eq.~\eqref{eq:entropy-difference}. For every leaf $R$ contains
$\overline{S_0}F$, so the same mutual information is bounded in all
partitions. Average this identity and compare the lower and upper
bounds on $\mathcal L_t$ in Eq.~\eqref{eq:comp-sharp} at the point
selected for $W=r^{5\delta}$. Dividing by $2sW$ gives
\begin{align}
 &2I_{\widetilde\Omega}(X:\overline{S_0}F)
 \le \av{2I(X:R)+I(X:M\mid R)}
 =2S_X+\av{I(XU:R)-I(U:XR)}\nonumber\\
 &\quad=2(S_X-S')+\tau\av{G_1}
          +\big[2S'+(1-\tau)\av{G_1}\big]-\av{G_2}\nonumber\\
 &\quad\le \frac{2\log d_*-\log z}{2sW}+2(S_X-S')+\tau\av{G_1}
   +C\left[\tau\log d_*+\frac{h_2(\tau)}a+a\mathcal B
     +\frac{|\log z|}a+\frac E\tau(S'+\max G_1)\right]+o_t(1)\nonumber\\
 &\quad\le C'\left[r^{1-3\delta}+r^{3/5}+r^{1-23\delta}
       +r^{3/4-31\delta}\log r+r^{1/4+7\delta}(1+\log r)^C
       +r^{-100+3/4-6\delta}\right]+o_t(1).
 \label{eq:sublinear-finish}
\end{align}
In the last line the projection cost is $O(r^{1+2\delta}/W)$.
The two terms with $\tau$ and the energy correction are bounded by
$Cr^{1+2\delta-25\delta}+o_t(1)$ by Eq.~\eqref{eq:energy-small}.
Also $h_2(\tau)/a=O(r^{3/4-31\delta}\log r)$ and
$a\mathcal B\le Cr^{1/4+7\delta}(1+\log r)^C$. The left side is independent of $t$ and of this
point. Take $t\to\infty$. Every power of $r$ is below $1-\delta$.
By Eq.~\eqref{eq:positive-local}, returning to $g$ in $S(X)$ and
$S(X\mid\overline{S_0}F)$ costs $O(r^{-490})$, proving Eq.~\eqref{eq:sublinear}.
\end{proof}

\begin{proof}[Conclusion of the proof of Lemma~\ref{lem:cell}]
Take $\beta=1-\delta/2$ and $\gamma=1-\delta/4$ in
Sec.~\ref{sec:cell-reduction}. Insert the two families
$\mathcal T_0,\mathcal T_1$ and the remaining sites $J$ in the order
given after Eq.~\eqref{eq:separated}. For the last family use purity
to condition on the systems still to be added. With $Z_T,Z'_T$
defined in Sec.~\ref{sec:cell-reduction}, the chain rule and
Eq.~\eqref{eq:two-orders} give
\begin{align}
 I_g(G:Y\mid B)
 &\le \sum_{T\in\mathcal T_0} I_g(T:Y\mid Z_T)
       +2|J|\log q+\sum_{T\in\mathcal T_1} I_g(T:Y\mid Z'_T)\nonumber\\
 &\le \sum_{T\in\mathcal T_0} I_g(T:YZ_T)
       +2|J|\log q
       +\sum_{T\in\mathcal T_1} I_g(T:YZ_T')\nonumber\\
 &\le C\big(|\mathcal T_0|+|\mathcal T_1|\big)+2|J|\log q
 \le C_1(1+\log l)^{K_1}.
 \label{eq:cell-conclusion}
\end{align}
The constants are independent of $\sigma$ and $Y$, which may
contain $F$. This proves \eqref{eq:cell} for every choice of the neighboring squares,
including the conditioning systems at the seams in Sec.~\ref{sec:strips}
and at the corners in \eqref{eq:corner-coarse}.
\end{proof}

\Needspace{10\baselineskip}
\section{Space and time requirements for quantum memories}
\label{sec:memory-resources}

By Lemma~\ref{lem:square} we can erase a square of side proportional to the code
distance $d$ and still recover the encoded state. The area of such a
square sets the scale for the number of sites per logical qubit in
Theorem~\ref{thm:storage}. Its side length will give a lower bound on the time
needed to write a qubit into the memory.

Consider an asymptotically good family of quantum low-density
parity-check codes of block length $m$~\cite{PK}.
Both the number of logical qubits and the distance
grow linearly with $m$. The wire codes of Baspin and Williamson~\cite{BW}
retain these scalings with $O(m^2)$ qubits and local gauge checks in two
dimensions, with distance defined for the protected subsystem.
Can the same quadratic space suffice if the \emph{entire ground space}
of a uniformly gapped two-dimensional Hamiltonian must retain both scalings?
As in Sec.~\ref{sec:erasure} we fix the site dimension $q$, interaction range $\rho$
and interaction strength bound $J$. We count all $n=L^2$ sites,
including any auxiliary sites. We write $P$ for the ground space
projector, $k=\log_2\operatorname{rank}P$ for the storage in qubits
and $d$ for the physical distance in \eqref{eq:distance}.

\Needspace{9\baselineskip}
\begin{corollary}[Cubic space requirement]\label{cor:cubic}
For a uniformly gapped family satisfying \eqref{eq:gap}, storing $k=\Omega(m)$
logical qubits with distance $d=\Omega(m)$ requires $n=\Omega(m^3)$ sites, even
if both the encoding and the Hamiltonian are redesigned for each $m$.
\end{corollary}

\begin{proof}
For $k\ge c_1m$ and $d\ge c_2m$, Eq.~\eqref{eq:storage} gives
$n\ge kd^2/C\ge(c_1c_2^2/C)m^3$. In fact, if $q,\rho,J$ are fixed and
$n=o(m^3)$, the spectral gap must tend to zero. Otherwise a subsequence
with a uniform positive gap would satisfy the same cubic lower bound.
In particular, a constant gap is impossible on $O(m^2)$ sites.
\end{proof}

To measure the time needed to write into the memory, we count
layers of local quantum channels acting on disjoint sets of
registers, with gate diameter bounded by a constant $b\ge1$. Ancillas
may be initialized locally in a product state and discarded. Measurement
records propagate through the same local gates as the quantum inputs.
The circuit is trace preserving, and a depth $T$ allows propagation
by at most $bT$ lattice spacings. On the torus of Sec.~\ref{sec:strips} we have
$N=L$ for periodic boundaries and $N=10L$ for open boundaries.
In the latter case the circuit leaves the added sites in their fixed
product state, preserving the probability of occupying the ground space.

For encoding we take $D=\operatorname{rank}P=2^k$ with $k$ a positive
integer. The $k$ input qubits each occupy a single site, and their
locations may be chosen independently. For every input
state $\sigma$ its output must be within trace distance
$\epsilon<1/2$ of $V\sigma V^\dagger$, where $V$ is the encoding
isometry of Sec.~\ref{sec:erasure} and $\dt(\alpha,\beta)=\tfrac12\norm{\alpha-\beta}_1$.
We keep $\epsilon$ fixed as $d$ grows.

\begin{corollary}[Optimal space and encoding depth]\label{cor:write}
For a memory satisfying \eqref{eq:gap} with $k$ logical qubits, the space and
the depth of a local encoder obey
\begin{align}
 n=\Omega(kd^2),\qquad T_{\rm enc}=\Omega(d).
 \label{eq:resource-bounds}
\end{align}
Planar surface codes attain both bounds simultaneously up to constant factors.
\end{corollary}

\begin{proof}
The space bound is \eqref{eq:storage}. For the depth bound we use the light cone
argument of K\"onig and Pastawski~\cite{KP} with the correctable
squares of Lemma~\ref{lem:square}. Fix all but one input qubit, and let
$\sigma_0,\sigma_1$ and $\omega_0,\omega_1$ be the inputs and outputs
when this qubit is in $\ket0$ or $\ket1$, respectively. Center a square
$Q$ of side $r=\Theta(d)$ at its site. Choose $r$ in the range
of \eqref{eq:square}, so that the same decoder on $\bar Q$ recovers both inputs.
Writing $\N_Q(\sigma)=\Tr_Q(V\sigma V^\dagger)$ and using contractivity, we obtain
\begin{align}
 1=\dt(\sigma_0,\sigma_1)
 &\le \dt\big((\D_Q\circ\N_Q)(\sigma_0),(\D_Q\circ\N_Q)(\sigma_1)\big)
       +\norm{\D_Q\circ\N_Q-\id_{\LogS}}_\diamond \nonumber\\
 &\le \dt\big(\N_Q(\sigma_0),\N_Q(\sigma_1)\big)+Cr^{-30}
 \le \dt\big(\Tr_Q\omega_0,\Tr_Q\omega_1\big)+2\epsilon+Cr^{-30}.
 \label{eq:write-outside}
\end{align}
If $bT_{\rm enc}<\lfloor(r-1)/2\rfloor$, every observable on $\bar Q$
pulls back to an observable acting trivially on the input qubit. Hence
$\Tr_Q\omega_0=\Tr_Q\omega_1$, contradicting Eq.~\eqref{eq:write-outside}
for large $d$.

To attain both bounds in Eq.~\eqref{eq:resource-bounds}, arrange $k$ independent planar surface codes of
distance $d$ in a square array with $\lceil\sqrt k\rceil$ positions
on each side. Each patch occupies $\Theta(d^2)$ sites, so
$n=\Theta(\lceil\sqrt{k}\rceil^2d^2)=\Theta(kd^2)$. Sum the
commuting projectors onto violated checks and fix unused sites by
single-site projectors. The gap is at least one. The ground space
has distance $d$ since every operator of weight less than $d$ is a
sum of products with scalar compression on each patch, and one
patch supports a logical string of weight $d$. With one input per
patch, we run the local circuit of Higgott~\emph{et~al.}~\cite{Higgott}
on all patches in parallel. This takes $2d$ time steps even for
inputs entangled across patches.
\end{proof}

For $k,d=\Theta(m)$ this construction realizes the cubic space
requirement of Corollary~\ref{cor:cubic} with linear encoding depth.
In Eq.~\eqref{eq:write-outside} the time is needed to carry information
about an unknown input beyond $Q$. For state preparation~\cite{KP,Yi}
there need be no such input. We allow the circuit to prepare
\emph{any} state in the ground space, including an arbitrary mixture,
and require only a high probability of finding the system there.

\begin{corollary}[Circuit depth for ground-space preparation]\label{cor:prepare}
Let $H$ satisfy \eqref{eq:gap}, with $\operatorname{rank}P\ge2$ and
$d/\log n\to\infty$. Any geometrically local circuit preparing
a state $\omega_{\rm out}$ from a product state with
$\Tr(P\omega_{\rm out})\ge1-\epsilon$ for fixed $0\le\epsilon<1/4$
has depth $\Omega(d)$.
\end{corollary}

\begin{proof}
Running a unitary preparation circuit backwards and checking the
product input singles out exactly one vector. We will split this
test into four commuting projections. If the circuit is shallow,
each projection separately has nearly the same expectation in two
orthogonal vectors, only one of which overlaps the prepared state.

\Needspace{11\baselineskip}
To apply this argument to a mixed output, purify the input at each
site and use a Stinespring dilation of each gate, extending it to a
unitary on the same sites with fresh local ancillas. Retain all
discarded registers, including copies of measurement records, in
an environment $E$. Write $\ket\Omega=U\ket0$ for the resulting
pure state, where $\ket0$ includes all auxiliary inputs, and put
$p=\Tr(P\omega_{\rm out})$ with $\omega_{\rm out}=\Tr_E\ket\Omega\!\bra\Omega$.
For $p>0$ let $\ket\Phi$ be the normalized projection of $\ket\Omega$
onto the ground space. Complete its physical Schmidt vectors to a basis
of that space and shift them cyclically to obtain $\ket\Psi$,
\begin{align}
 \ket\Phi
 &=\frac{(P\otimes I_E)\ket\Omega}{\sqrt p}
   =\sum_{a=1}^s\sqrt{\lambda_a}\ket{a}_\Lambda\ket{e_a}_E,
 &\ket\Psi&=\sum_{a=1}^s\sqrt{\lambda_a}\ket{a+1}_\Lambda\ket{e_a}_E .
 \label{eq:shift-pair}
\end{align}
Here $s\le D=\operatorname{rank}P$ is the Schmidt rank of $\ket\Phi$
and $\ket{D+1}_\Lambda=\ket1_\Lambda$. The shift preserves the
environment marginal, $\Phi_E=\Psi_E$. Since $D\ge2$, we have
$\langle\Omega|\Psi\rangle=\sqrt p\,\langle\Phi|\Psi\rangle=0$,
whereas $|\langle\Omega|\Phi\rangle|^2=p$.

To construct the four tests, let $r=\lfloor\alpha d\rfloor$.
By Lemma~\ref{lem:square} we can fix $\alpha>0$ small enough that $r\le d$,
$100r\le N$ and \eqref{eq:square} applies to every square of side $20r$.
Suppose $bT\le\lfloor r/16\rfloor$. Divide each axis into
$2\lceil 2N/(3r)\rceil$ intervals of lengths differing by at most
one and color the resulting rectangles by the two parities of their
row and column indices. The mean length lies between
$3r/(4+6r/N)$ and $3r/4$, so after rounding all lengths lie in
$[2r/3,5r/6]$ for large $r$. The even number of intervals ensures that distinct
rectangles of the same color have at least one intervening interval
in some coordinate, also across the periodic boundary. Enlarge each
rectangle by $\lfloor r/16\rfloor$ in the maximum norm to contain its
forward light cone. The enlarged rectangles have sides at most
$5r/6+r/8<r$ and separation within each color at least
$2r/3-r/8>r/2$.

For color $j$ let $Y_j$ be the union of these enlarged rectangles
and $\Pi_j$ the projector onto the initial state of all input
registers of this color, tensored with the identity elsewhere.
Each ancilla in the dilation is tested with the color of its input site.
The four projections $Q_j=U\Pi_jU^\dagger$ satisfy
\begin{align}
 \supp Q_j\subseteq Y_j E,\qquad
 [Q_i,Q_j]=0,\qquad
 \prod_{j=1}^4 Q_j=U\ket0\!\bra0 U^\dagger=\ket\Omega\!\bra\Omega
 \le Q_j .
 \label{eq:four-tests}
\end{align}
Thus $\bra\Phi Q_j\ket\Phi\ge p$. To transfer this inequality to
$\ket\Psi$ we must control the \emph{joint} state on $Y_j E$,
including the environment shared by all four tests.

Consider any purification $\ket g$ of a state in the ground space
with reference $F$. The estimates of Sec.~\ref{sec:boundary} apply to arbitrary
$F$ by restricting to its Schmidt support of dimension at most $D$.
For an enlarged rectangle $X$ set $A=X^{+\lfloor r/8\rfloor}$,
$\widehat Y=\overline{A^{+v}}F$ and $Y=\overline{X^{+\lfloor r/2\rfloor}}F$,
with $v=\lceil C_{\rm rec}\log^2 r\rceil$. Center the square of side
$20r$ at $X$. Its recovery error in \eqref{eq:square} is below $1/4$ for large
$r$, and $A$ fits in the central square of side $2r$.
Hence \eqref{eq:rect} gives $I_\omega(A:\widehat Y)\le r^{-100}$ for the auxiliary
ground state in \eqref{eq:pinned}. In the exchange across $A$ the retained
regions $X,Y$ are both a distance $\Omega(r)$ from the intervening
layer and the terms crossing the cut. The sum in \eqref{eq:margins} is at most
$C' r^2\ee^{-c r}$, and $Y$ contains the rim and the entire exterior.
Taking $u=r$ in \eqref{eq:swapbound} gives
\begin{align}
 \dt(g_{XY},g_X\otimes g_Y)
 &\le \dt(g_{XY},\omega_{XY})
    +\dt(\omega_{XY},\omega_X\otimes\omega_Y)
    +\dt(\omega_X,g_X)+\dt(\omega_Y,g_Y)\nonumber\\
 &\le 3\dt(g,\omega)+C\exp\!\big[2 I_\omega(A:\widehat Y)-cr\big]
 \le C'\ee^{-cr}+C\exp\!\big[2r^{-100}-cr\big]\le C''\ee^{-c'r}.
 \label{eq:prep-separation}
\end{align}

\Needspace{12\baselineskip}
The exponential accuracy of Eq.~\eqref{eq:prep-separation} allows us
to treat all rectangles of a color together. Write $Y_j=X_1\cdots X_M$.
There are $M=O(N^2/r^2)=O(n/d^2)$ rectangles, and the distant system
$Y$ for $X_i$ contains $X_{i+1}\cdots X_M F$. We can therefore separate
each rectangle from all those that follow it while retaining $F$.
With $\tau_j=\bigotimes_{i=1}^M g_{X_i}$ the triangle inequality gives
\begin{align}
 \dt(g_{Y_j F},\tau_j\otimes g_F)
 &\le \sum_{i=1}^M
 \dt\!\left(\bigotimes_{a<i}g_{X_a}\otimes g_{X_i\cdots X_M F},
            \bigotimes_{a\le i}g_{X_a}\otimes g_{X_{i+1}\cdots X_M F}\right)
 \nonumber\\
 &=\sum_{i=1}^M
 \dt\big(g_{X_i\cdots X_M F},g_{X_i}\otimes g_{X_{i+1}\cdots X_M F}\big)
 \le C M\ee^{-cr}\le C'\frac{n}{d^2}\ee^{-c'd}.
 \label{eq:color-joint}
\end{align}

\Needspace{15\baselineskip}
To compare the two states in Eq.~\eqref{eq:shift-pair} with the
\emph{same} product of marginals, take
$\ket g=(\ket0_R\ket\Phi+\ket1_R\ket\Psi)/\sqrt2$ and $F=RE$.
Let $\mathcal Z_R$ dephase $R$ in this basis, leaving the other
registers unchanged. Since $\Phi_E=\Psi_E$, the reference state after
dephasing is $\mathcal Z_R(g_F)=\tfrac12 I_R\otimes\Phi_E$.
In the two diagonal blocks of $R$ the comparison reads
\begin{align}
 \dt(g_{Y_j F},\tau_j\otimes g_F)
 &\ge\dt\big(\mathcal Z_R(g_{Y_j F}),\tau_j\otimes\mathcal Z_R(g_F)\big)
 \nonumber\\
 &=\frac14\left\lVert
 \begin{pmatrix}
 \Phi_{Y_j E}-\tau_j\otimes\Phi_E & 0\\
 0 & \Psi_{Y_j E}-\tau_j\otimes\Phi_E
 \end{pmatrix}\right\rVert_1\nonumber\\
 &=\tfrac12\big[\dt(\Phi_{Y_j E},\tau_j\otimes\Phi_E)
              +\dt(\Psi_{Y_j E},\tau_j\otimes\Phi_E)\big]
 \ge\tfrac12\dt(\Phi_{Y_j E},\Psi_{Y_j E}).
 \label{eq:prep-pair}
\end{align}
Consequently each test accepts $\ket\Psi$ with probability at least
$p-O((n/d^2)\ee^{-cd})$. Yet the joint test rejects it with certainty.
Since the $Q_j$ commute, a rejection of the joint test requires
at least one individual rejection. By Eqs.~\eqref{eq:four-tests}--\eqref{eq:prep-pair},
\begin{align}
 1
 &=1-|\langle\Omega|\Psi\rangle|^2
   =\bra\Psi\Big(I-\prod_{j=1}^4 Q_j\Big)\ket\Psi
 \le\sum_{j=1}^4\big(1-\bra\Psi Q_j\ket\Psi\big)\nonumber\\
 &\le\sum_{j=1}^4\big[1-\bra\Phi Q_j\ket\Phi+
              \dt(\Phi_{Y_j E},\Psi_{Y_j E})\big]
 \le 4(1-p)+C\frac{n}{d^2}\ee^{-cd}.
 \label{eq:joint-rejection}
\end{align}
Taking $c_0=\alpha/(32b)$ ensures $bT\le\lfloor r/16\rfloor$
for $T\le c_0d$ and all sufficiently large $d$. We obtain
\begin{align}
 T\le c_0d
 \quad\Longrightarrow\quad
 \Tr(P\omega_{\rm out})\le \frac34+C\frac{n}{d^2}\ee^{-cd}.
 \label{eq:prep-overlap}
\end{align}
For $d/\log n\to\infty$ the correction in Eq.~\eqref{eq:prep-overlap}
vanishes, whereas $1-\epsilon>3/4$ by a fixed amount.
\end{proof}

By \eqref{eq:gap}, $\Tr(H\omega_{\rm out})-E_0\ge\Delta[1-\Tr(P\omega_{\rm out})]$.
Under the assumptions of Corollary~\ref{cor:prepare}, a local circuit
starting from a product state therefore needs depth $\Omega(d)$ to
bring the mean energy down to $E_0+\epsilon\Delta$ or below.

\clearpage
\renewcommand{\encodingdefault}{T1}\normalfont
\renewcommand{\bibfont}{\linespread{1}\fontsize{10}{12}\selectfont}
\setlength{\bibsep}{3pt}
\bibliographystyle{apsrev4-2-compact}
\bibliography{supp}